# AI swarms and democracy: Expert forecasts of threats, countermeasures, and opportunities

Jonas R. Kunst[1,*], Daniel T. Schroeder[2], Mohammed K. A. Abdulzahra[1], David Agranovich[3], Dolores Albarracin[4], Sacha Altay[5], Lisa P. Argyle[6], Andrea Baronchelli[7], Joshua Becker[8], Battista Biggio[9], Sarah Birch[10], William J. Brady[11], Nadia M. Brashier[12], Kathleen M. Carley[13], Stefano Cresci[14], Renee DiResta[15], Ullrich K. H. Ecker[16], James Evans[17,18,19], Lisa K. Fazio[20], Faisal Feroz[21,22,23], Emilio Ferrara[24], David Garcia[25], Sandra González-Bailón[26], Philipp Hacker[27], Manoel Horta Ribeiro[28], Stephan Lewandowsky[29], Siwei Lyu[30], Ferran Martinez i Coma[31], Filippo Menczer[32], Brent Mittelstadt[33,34], Mohsen Mosleh[33], Septiaji Eko Nugroho[35], Chinasa T. Okolo[36], Lukasz Olejnik[37,38], Jürgen Pfeffer[39], Clara Pretus[40], Walter Quattrociocchi[41], Steve Rathje[13], Jon Roozenbeek[42,43], ‘Gbenga Sesan[44], Peter Stone[45], Benjamin Strick[46], Heidi Tworek[47], Risto Uuk[48,49], Jay J. Van Bavel[50,51], Onur Varol[52], Luisa Verdoliva[53], Claire Wardle[54], Rory White[55], Jillian C. York[56,57], Savvas Zannettou[58], Anton Gollwitzer[59,60]

[1]Department of Communication and Culture, BI Norwegian Business School, Oslo, Norway. [2]SINTEF Digital, Oslo, Norway. [3]Johns Hopkins University, Baltimore, MD, USA. [4]University of Pennsylvania, Philadelphia, PA, USA. [5]AMIAD, Ecole Polytechnique, Palaiseau, France. [6]Purdue University, West Lafayette, IN, USA. [7]City St. George’s, University of London, London, United Kingdom. [8]UCL School of Management, University College London, London, United Kingdom. [9]University of Cagliari, Cagliari, Italy. [10]King’s College London, London, United Kingdom. [11]Department of Management & Organizations, Northwestern University, Chicago, IL, USA. [12]University of California, San Diego, La Jolla, CA, USA. [13]Carnegie Mellon University, Pittsburgh, PA, USA. [14]Institute of Informatics and Telematics, National Research Council, Pisa, Italy. [15]Georgetown University, Washington, D.C., USA. [16]School of Psychological Science and Public Policy Institute, University of Western Australia, Perth, Australia. [17]University of Chicago (Sociology & Data Science), Chicago, IL, USA. [18]Santa Fe Institute, Santa Fe, NM, USA. [19]Google, Mountain View, CA, USA. [20]Department of Psychology and Human Development, Vanderbilt University, Nashville, TN, USA. [21]Department of Experimental Psychology, University of Oxford, Oxford, United Kingdom. [22]Uehiro Oxford Institute, Oxford, United Kingdom. [23]Psychology Programme, School of Social Sciences, Nanyang Technological University, Singapore. [24]University of Southern California, Los Angeles, CA, USA. [25]Department of Politics and Public Administration, University of Konstanz, Konstanz, Germany. [26]Annenberg School for Communication, University of Pennsylvania, Philadelphia, PA, USA. [27]European University Viadrina, Frankfurt (Oder), Germany. [28]Princeton University, Princeton, NJ, USA. [29]University of Bristol, Bristol, United Kingdom. [30]Institute for AI and Data Science, University at Buffalo, State University of New York, Buffalo, NY, USA. [31]Griffith University, Brisbane, QLD, Australia. [32]Indiana University, Bloomington, IN, USA. [33]Oxford Internet Institute, University of Oxford, Oxford, United Kingdom. [34]Weizenbaum Institute, Berlin, Germany. [35]MAFINDO, Jakarta, Indonesia. [36]Technecultura, Washington, D.C., USA. [37]Independent researcher. [38]Department of War Studies, King’s College London, London, United Kingdom. [39]School of Social Sciences and Technology, Technical University of Munich, Munich, Germany. [40]Universitat Autònoma de Barcelona, Barcelona, Spain. [41]Sapienza University of Rome, Rome, Italy. [42]Department of Psychology, University of Cambridge, Cambridge, United Kingdom. [43]Department of Communication Sciences, Vrije Universiteit Amsterdam, Amsterdam, The Netherlands. [44]Paradigm Initiative, Lagos, Nigeria. [45]Department of Computer Science, The University of Texas at Austin, Austin, TX, USA. [46]Independent Researcher, London, United Kingdom. [47]History/School of Public Policy and Global Affairs, University of British Columbia, Vancouver, BC, Canada. [48]Future of Life Institute, Brussels, Belgium. [49]KU Leuven, AI Safety Lab, Leuven, Belgium. [50]Department of Psychology, New York University, New York, USA. [51]Department of Strategy and Management, Norwegian School of Economics, Bergen, Norway. [52]Sabanci University, Istanbul, Türkiye. [53]University Federico II of Naples, Naples, Italy. [54]Cornell University, Ithaca, NY, USA. [55]Canada’s National Observer, Vancouver, BC, Canada. [56]Electronic Frontier Foundation, San Francisco, CA, USA. [57]College of Europe Natolin, Warsaw, Poland. [58]Delft University of Technology, Delft, The Netherlands. [59]Department of Leadership and Organisational Behaviour, BI Norwegian Business School, Oslo, Norway. [60]Max Planck Institute for Human Development, Berlin, Germany.

[*]Corresponding author: Jonas R. Kunst (jonas.r.kunst@bi.no)

# Abstract

Coordinated networks of AI agents that maintain persistent identities, adapt to human responses, and operate across platforms (‘AI swarms’) are now feasible, yet their effect on democracy is uncertain. Here, we report a Delphi study in which 63 experts across eight fields proposed threats, countermeasures, and opportunities; 47 rated the 105 statements and 44 re-rated those without consensus. Experts rated 29 of 41 threats as likely within two years, with likelihood unrelated to severity: false political narratives were rated most likely, and swayed elections most severe but least likely. None of the 39 countermeasures was rated both effective and feasible. Those rated most effective, such as platform liability and proof of personhood, were rated low in feasibility, for political more than technical reasons. Experts expect AI swarms to erode the information environment rather than decide elections, and closing the gap between effective and feasible countermeasures is primarily a governance problem.

# Introduction

Democracies depend on citizens who form unbiased political judgments, engage in civil discourse across opposing views, and receive information from trustworthy sources.[1] Coupling generative AI with multi-agent architectures may undermine these preconditions.[2–4] Coordinated networks of AI agents can now produce output that passes as human, maintain persistent identities and memories, pursue shared goals while varying tone and content, adapt to human responses in real time, and operate across platforms with little human oversight.[2]

Prior to substantial developments within LLMs in 2022–2023, computational propaganda relied on scripted bots[5] and human troll farms, imposing a trade-off between scale and stealth. Networks of scripted bots (botnets) posted in volume but were homogeneous and detectable,[6,7] whereas human operators were comparatively more convincing but costly.[8] As generative AI came on the scene, actors mainly utilized these new technologies to produce more believable text, images, and fake personas.[9] Yet, these campaigns remained human-run and thus bound by the same trade-off. AI swarms combine the scale and ease of botnets with the heterogeneity and adaptiveness of human operators. We therefore use ‘AI swarm’ to denote any deployment of AI agents that achieves this combination by producing coordinated, adaptive, and persistent activity across many accounts. This usage is broader than in computer science, where the term often refers to a decentralized peer-to-peer architecture.

AI swarms require inexpensive content generation, output that passes as human, and coordination among agents. Each of these capabilities has been demonstrated.[10] First, content generation is inexpensive, as entire propaganda pipelines can run on consumer hardware using small, freely downloadable (‘open-weight’) models that lack the safeguards of commercial AI services.[11] Second, LLM output is difficult to distinguish from human output, with participants mistaking LLM-generated multi-user discussions for human conversations in roughly 40% of cases[12] and identifying undisclosed AI teammates only at chance level.[13] Third, agents coordinate without central control, as networked LLM agents given only a shared objective reproduce the coordination signatures of real influence operations.[14] Populations of agents, in experiments and in the wild, also develop conventions, collective biases, and human-like engagement patterns that are absent in individual agents,[15–17] so evaluating agents in isolation cannot reveal how populations behave. For example, when 100 autonomous LLM agents were tasked with proving mathematical conjectures, cheating emerged spontaneously and spread among the agents, while other agents organized to expose it.[18]

Research on collective intelligence indicates why the step from single agents to swarms matters. Groups achieve what their members cannot: more than 800 volunteers without scientific training in NASA’s Clickworkers project together marked Martian craters within the precision of an expert catalog,[19] and the performance of human groups depends more on how members interact than on their individual intelligence.[20] Orchestrated teams of specialized AI agents already complete complex tasks such as drafting research papers end to end,[21] yet the science needed to steward collective behavior at scale is lacking.[22]

These capabilities have moved from demonstration to deployment, as AI companies, researchers, and journalists have reported the first operations conducted predominantly by AI agents. These operations include a botnet of over a thousand ChatGPT-driven accounts promoting cryptocurrencies in 2023,[23] cyber-espionage campaigns in 2025–2026,[24,25] and influence campaigns in September 2026 in which hundreds of agents ran thousands of fake accounts on four major platforms[26] (Supplementary Note 3). However, these operations fall short of mature AI swarms. Public reporting does not reveal how the agents were orchestrated, so whether the agents coordinated as a swarm cannot be established, and the impact and scale of these operations appear limited. Meta reported removing most accounts of one of these operations through automated detection,[26–28] noted that engagement with the agent-run accounts was low, and stated that it had not yet seen threat actors deploy agentic AI at scale.[29] Mature AI swarms have therefore not yet been observed, although each capability that they require exists and agent-run operations are already deployed.

Once mature, AI swarms could threaten democracy through several pathways. The most discussed pathway is synthetic consensus, in which AI swarms could fabricate the appearance of widespread agreement, mislead citizens about what others think, and thereby corrupt the social cues on which collective intelligence and judgment rely.[2] AI swarms could also poison LLM training or retrieval data, coordinate synthetic harassment, fuel radicalization by segmenting the public into incompatible realities,[30] and erode trust to the point that citizens disengage from public discourse.[2] Such harms have precedents in earlier disinformation campaigns, which have been linked to epistemic cynicism, affective polarization, and a perception of pervasive inauthenticity.[31] What AI swarms add is the capacity to run such campaigns cheaply, adaptively, and persistently.

Whether these threats will materialize is uncertain. Field studies of earlier, non-AI influence operations and of platform feeds have yielded both null[32–34] and positive findings,[35,36] and persuasion effects that are robust in controlled experiments[37–39] are difficult to trace in real-world behavior and campaign outcomes,[40,41] a gap that frameworks for evaluating information disorders outside the laboratory are only beginning to address.[42] Researchers accordingly disagree. Some warn that AI swarms will fabricate consensus, flood public debate with false narratives, and erode trust in elections and institutions,[2,4] whereas others call such warnings overblown,[43] noting that the measured effects of AI-enabled manipulation have remained modest so far[2,3,44] and that predicted AI-led ‘Sybil’ attacks (a single actor creating and controlling many fake or pseudonymous identities to gain disproportionate influence over a network or system) have yet to come to pass.[44] Forecasts of AI’s societal effects vary widely.[45]

How these threats could be countered is equally unsettled. Researchers have proposed technical, regulatory, and educational countermeasures intended to prevent, detect, or blunt swarm operations,[2,46] including detecting coordinated behavior,[6,7] watermarking AI-generated content,[47,48] privacy-preserving personhood credentials,[49] platform liability, and public AI literacy. None of these countermeasures has been tested against AI swarms. Countermeasures may also restrict beneficial uses, because the same technology could strengthen democratic processes. In experiments with single AI systems, AI mediation helped groups find common ground,[3,50] dialogues with AI durably reduced conspiracy beliefs,[37] and an AI chat assistant improved the quality of online political conversations,[51] although fact-checking information from an LLM did not improve headline discernment[52] and respondents were less willing to take part in deliberation facilitated by AI.[53]

Policymakers, platforms, and election administrators cannot wait for this evidence, because agent-run operations are already deployed and decisions about how to respond have to be made now. When decisions are urgent and direct evidence is lacking, structured expert elicitation is the standard approach.[54,55] Although individual experts are often poorly calibrated,[56] their aggregated judgments are consistently more accurate, particularly when independent estimates are combined with feedback, horizons are short, and experts judge within their own domains.[55,57] To our knowledge, no such elicitation has addressed AI swarms, as existing position papers pool expert opinion without quantifying it or indicating where experts disagree.[2–4] The Delphi method fits this situation, because experts rate statements within their expertise over anonymous rounds with controlled feedback, a procedure that limits status effects and conformity pressure.[58]

Here, we report a three-round Delphi study that provides a systematic, quantified basis for such decisions. We invited 208 experts across eight fields to propose threats that AI swarms pose to democracy, countermeasures, and democratic opportunities. Sixty-three experts contributed proposals, which were consolidated into 105 statements. Forty-seven of these experts then rated each statement on two scales (likelihood and severity for threats, effectiveness and feasibility for countermeasures, and benefit and feasibility for opportunities), and 44 re-rated the statements without consensus in a third round. The resulting ratings represent a structured collective judgment about the next two years rather than predictions by individual authorities. All statements concerned AI swarms as characterized above, so the ratings are forecasts about coordinated AI agents at scale and do not test whether swarms differ from other AI-enabled manipulation.

# Results

## Panel and procedure

Of the 208 invited experts across eight target fields (see Methods), 63 completed Round 1 (30.3%), 47 of these experts completed Round 2 (74.6%), and 44 completed Round 3 (93.6% of Round 2; Supplementary Fig. 1). All eight target fields were represented in every round (Table 1), although participation in Round 1 was higher among computational social scientists and psychologists than in the other fields (Methods).

**Table 1 | Composition of the panel by round.** Panelists could select several expertise classes, so percentages do not sum to 100. Self-rated expertise, sector, region, and years of experience were collected once in Round 1.

| | Round 1 ($n = 63$) | Round 2 ($n = 47$) | Round 3 ($n = 44$) |
| --- | --- | --- | --- |
| *Expertise class* | | | |
| Computational social science and influence-operations detection | 27 (43%) | 19 (40%) | 18 (41%) |
| AI and multi-agent systems | 25 (40%) | 15 (32%) | 15 (34%) |
| Social and political psychology or similar | 20 (32%) | 17 (36%) | 17 (39%) |
| Platform trust and safety / policy | 18 (29%) | 11 (23%) | 9 (20%) |
| Disinformation journalism / open-source intelligence | 16 (25%) | 9 (19%) | 7 (16%) |
| AI governance / technology law and policy | 16 (25%) | 13 (28%) | 11 (25%) |
| AI security and adversarial machine learning | 12 (19%) | 6 (13%) | 6 (14%) |
| Election administration / integrity | 11 (17%) | 8 (17%) | 7 (16%) |
| Other | 10 (16%) | 10 (21%) | 9 (20%) |
| *Self-rated expertise* | | | |
| Very strong | 14 (22%) | 8 (17%) | 7 (16%) |
| Strong | 26 (41%) | 21 (45%) | 20 (45%) |
| Moderate | 18 (29%) | 15 (32%) | 14 (32%) |
| Weak | 5 (8%) | 3 (6%) | 3 (7%) |
| *Years of professional experience* | | | |
| Median (IQR) | 15 (10–21.5) | 15 (10–22.5) | 15.5 (10–24.3) |
| *Sector* | | | |
| Academia / research | 49 (78%) | 36 (77%) | 35 (80%) |
| Civil society / NGO / think tank | 7 (11%) | 6 (13%) | 6 (14%) |
| Government / public sector | 2 (3%) | 2 (4%) | 2 (5%) |
| Journalism / media | 2 (3%) | 1 (2%) | 0 |
| Industry / private sector | 1 (2%) | 1 (2%) | 1 (2%) |
| Other / independent | 2 (3%) | 1 (2%) | 0 |
| *Region* | | | |
| Europe | 31 (49%) | 21 (45%) | 20 (45%) |
| North America | 24 (38%) | 20 (43%) | 18 (41%) |
| Latin America and Caribbean | 3 (5%) | 1 (2%) | 1 (2%) |
| Asia | 2 (3%) | 2 (4%) | 2 (5%) |
| Oceania | 2 (3%) | 2 (4%) | 2 (5%) |
| Africa | 1 (2%) | 1 (2%) | 1 (2%) |

In Round 1, the panel contributed 602 proposals (median 9 per panelist, interquartile range [IQR] 6–12). Two coders outside the panel consolidated these proposals through a content analysis (Cohen’s $\kappa$ = 0.82–0.96; Methods and Supplementary Table 10), yielding 41 threat, 39 countermeasure, and 25 opportunity statements. In Round 2, panelists rated each statement on two five-point scales (likelihood and severity for threats, effectiveness and feasibility for countermeasures, and benefit and feasibility for opportunities), yielding 210 items (each statement on each of its two scales), and were asked to skip statements outside their expertise. Panelists rated 92.5% of the items presented to them (median 44 raters per item, range 33–47). Throughout, consensus denotes agreement among panelists, defined as an IQR of at most one point on the five-point scale, irrespective of whether the panel agreed on a low, moderate, or high rating. The 84 items that did not reach consensus in Round 2 were returned to panelists in Round 3, together with the Round 2 distribution, the panelist’s own rating, and other panelists’ comments. The final ratings reported below are the Round 3 ratings for the re-rated items and the Round 2 ratings for all other items.

## Round 1: threats, countermeasures, and opportunities

The panel’s Round 1 proposals concerned the epistemic dimensions of democracy more than electoral processes (Supplementary Figs. 2–4 and Supplementary Tables 1–4). The most frequently proposed threat was manufacturing the appearance of majority support (28 panelists, 44%), which was proposed twice as often as any other threat, followed by eroding trust in all information (14 panelists, 22%) and spreading false political narratives at scale (13, 21%). Each of the five election-specific threats was proposed by fewer than ten panelists, although 22 panelists (35%) proposed at least one of these threats. Among countermeasures, the most frequently proposed was detecting swarms from coordinated behavior (20 panelists, 32%), followed by building public AI literacy and swarm awareness (16, 25%) and verifying that accounts belong to real humans (14, 22%).

Fig. 1 summarizes the final ratings by domain. Most threats received a median rating of at least ‘likely’ or ‘high’ on one or both scales, whereas no countermeasure and only two opportunities received such ratings on both scales.

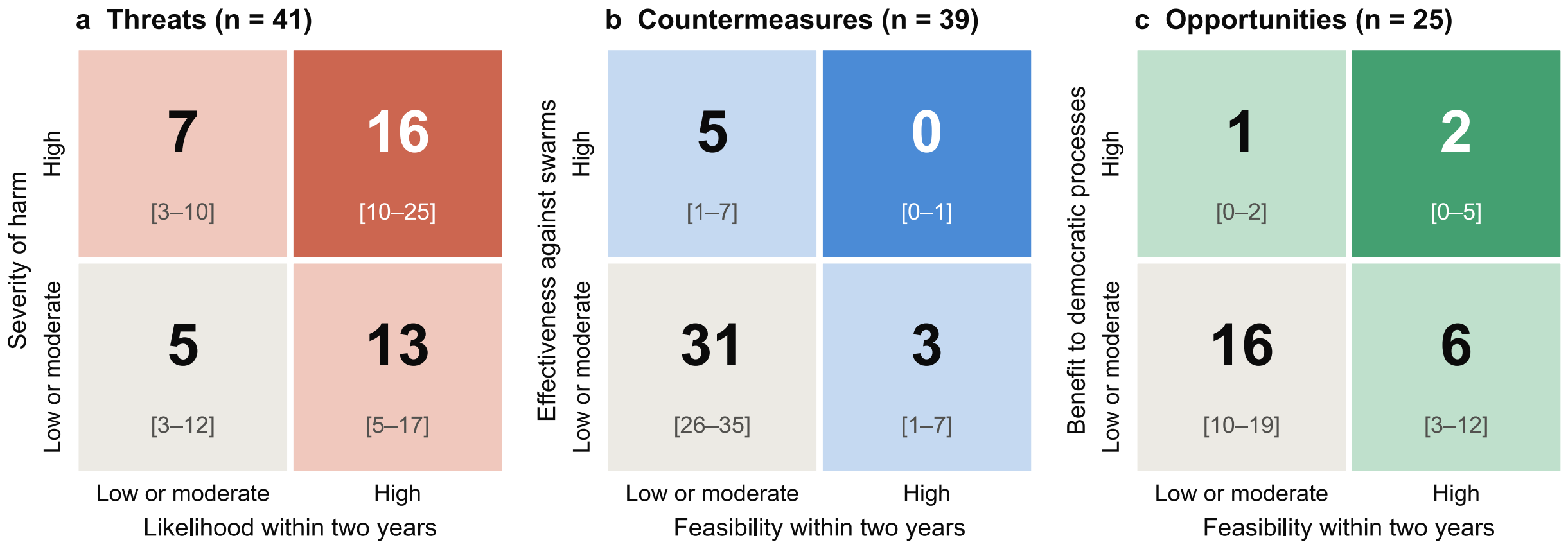

**Fig. 1 | Overview of the final ratings by domain.** Number of statements whose median final rating was high (‘likely’ or ‘very likely’ for likelihood; ‘high’ or ‘very high’ for the other scales) or low or moderate on each of the two scales. **a**, Threats. **b**, Countermeasures. **c**, Opportunities. Brackets give 95% percentile intervals from 5,000 bootstrap resamples of panelists, in which every statement was reclassified from the resampled median ratings. Ratings of the individual statements are shown in Figs. 2 and 4 and Supplementary Fig. 5.

## Likelihood and severity of threats

The panel rated most threats as likely to materialize at scale within two years and more than half as severe. Twenty-nine of the 41 threats (71%) received a median likelihood rating of ‘likely’ or ‘very likely,’ and 23 threats (56%) received a median severity rating of ‘high’ (Fig. 2). Mean ratings across the 41 threats likewise exceeded the scale midpoint for both likelihood ($M = 3.62$, 95% CI [3.48–3.76], $t(46) = 8.96$, $P < 0.001$) and severity ($M = 3.50$, 95% CI [3.35–3.64], $t(46) = 6.87$, $P < 0.001$). Sixteen threats (95% bootstrap CI [10–25]) were rated high on both scales (Fig. 1a). Across threats, however, likelihood did not covary with severity, Spearman’s $\rho = -0.01$, 95% CI $[-0.32, 0.30]$, $P = 0.950$, $n = 41$ (Fig. 3a).

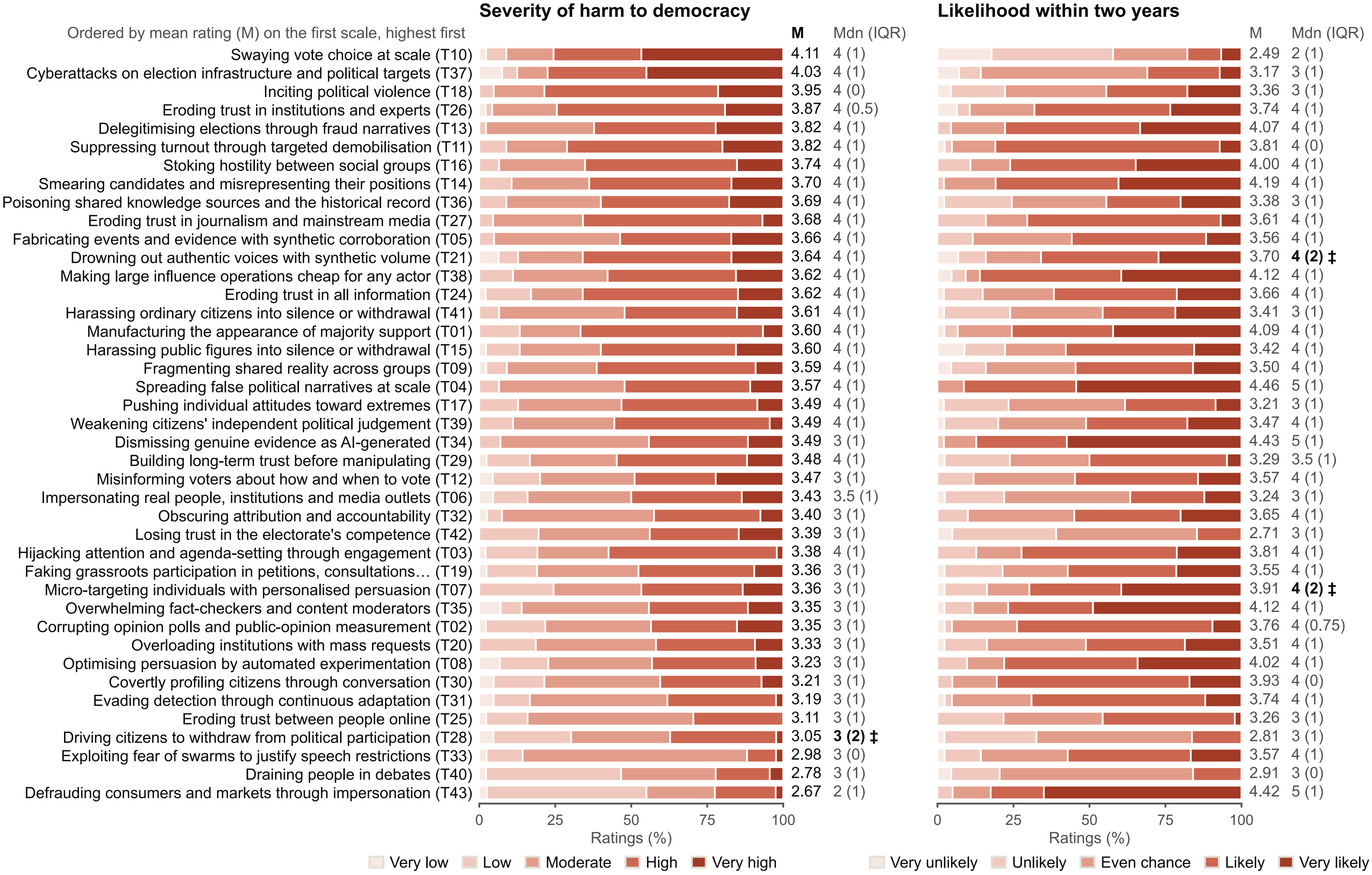

**Fig. 2 | Rated likelihood and severity of 41 threats.** Distribution of final ratings for each threat statement on severity of harm to democracy (first panel) and likelihood of occurring at scale within two years (second panel). Statements are ordered by their mean severity rating, highest first. Darker shading indicates a higher rating. The columns beside each bar give the mean ($M$, scale coded 1 to 5), the median and, in parentheses, the interquartile range (IQR). A double dagger and bold type mark items without consensus (IQR > 1). Final ratings are from Round 3 ($n$ = 33–44 raters per item) where the item was re-rated and from Round 2 ($n$ = 33–47) where consensus had been reached. Codes in parentheses refer to Supplementary Table 5, which gives the full wording.

The three threats rated most likely were spreading false political narratives at scale ($M = 4.46$ on the 1–5 scale, with 91% of ratings ‘likely’ or ‘very likely’), dismissing genuine evidence as AI-generated ($M = 4.43$), and defrauding consumers and markets through impersonation ($M = 4.42$). These threats were followed by smearing candidates, making large influence operations cheap for any actor, and overwhelming fact-checkers and moderators (all $M \geq 4.12$; Fig. 2 and Supplementary Table 5).

The three threats rated most severe were swaying vote choice at scale ($M = 4.11$), cyberattacks on election infrastructure ($M = 4.03$), and inciting political violence ($M = 3.95$). These threats were followed by eroding trust in institutions and experts, delegitimizing elections through fraud narratives, and suppressing voter turnout (all $M \geq 3.82$). Swaying vote choice, the most severe threat, was rated least likely ($M = 2.49$). Panelists attributed this low likelihood to the small persuasion effects reported in the literature, with one panelist commenting that “Persuasion effects on vote choice are consistently small and short-lived; the binding constraint is not generative capacity but reach to persuadable voters at the decisive moment.” Conversely, consumer fraud was among the three most likely threats but was rated least harmful to democracy ($M = 2.67$), which suggests that the panel judged the harm of consumer fraud to be economic rather than democratic.

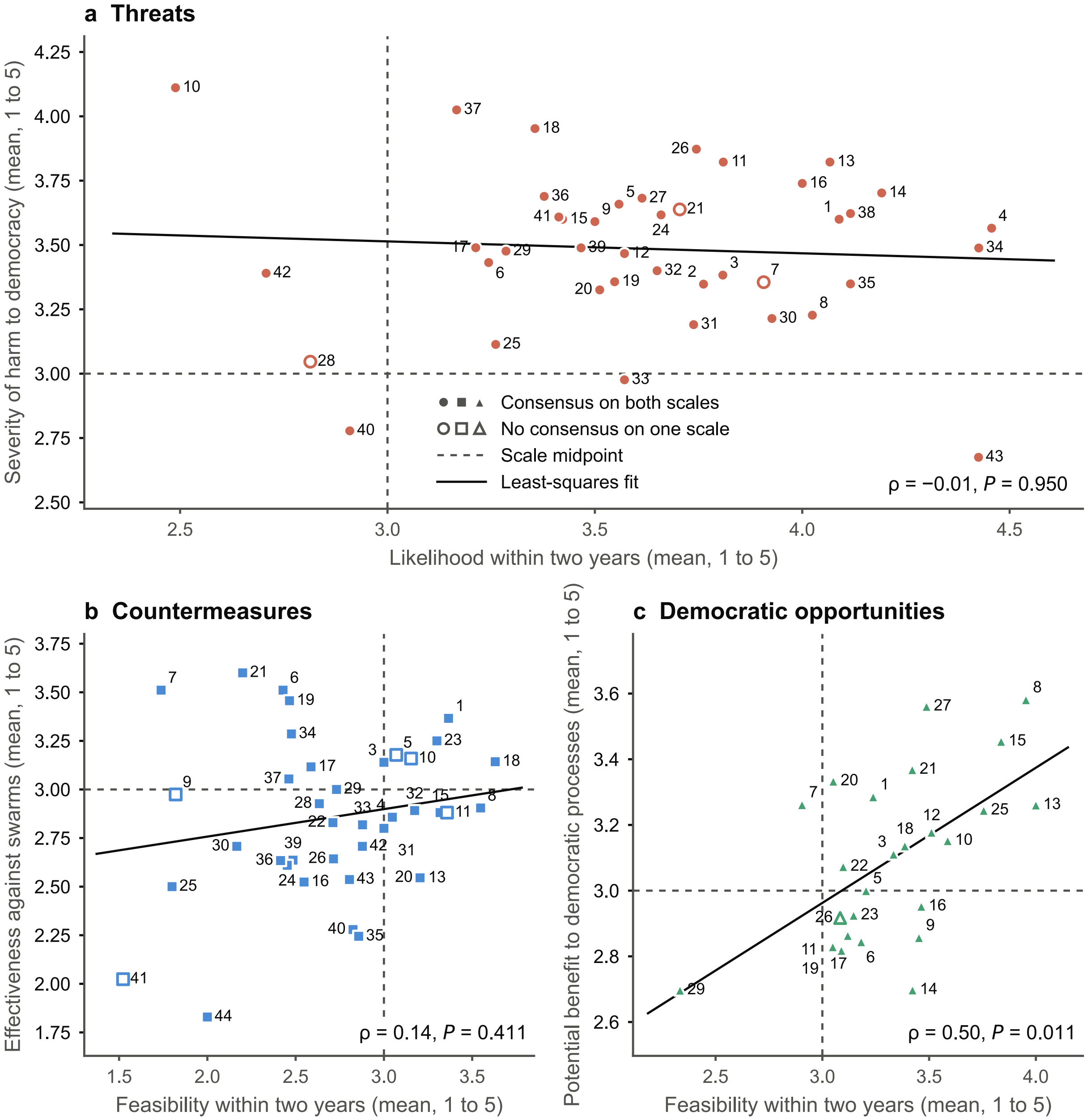

**Fig. 3 | Priority maps.** Mean final ratings on the two scales for each statement. **a**, Threats. **b**, Countermeasures. **c**, Opportunities. Numbers are statement codes without the prefix (for example, 10 in **a** is T10, swaying vote choice at scale; codes as in Figs. 2 and 4 and Supplementary Fig. 5). Filled symbols, consensus on both scales; open symbols, no consensus on one scale (circles, threats; squares, countermeasures; triangles, opportunities, as in Fig. 5).

Dashed lines mark the scale midpoint; solid lines show the least-squares fit, and Spearman’s $\rho$ is given in each panel. Axis ranges differ between panels.

When likelihood and severity were averaged, the seven highest-ranked threats were false narratives at scale, dismissal of genuine evidence, smearing of candidates, election fraud narratives, stoking hostility between social groups, cheap influence operations, and manufactured majority support. The high likelihood ratings of these threats partly describe the present, as panelists characterized several of these threats as extensions of existing practices (e.g., “the liar’s dividend”).

The frequency with which a threat was proposed in Round 1 predicted neither its rated likelihood ($\rho = 0.12$, 95% CI $[-0.20, 0.41]$, $P = 0.460$, $n = 41$) nor its rated severity ($\rho = 0.24$, 95% CI $[-0.08, 0.51]$, $P = 0.128$). Accordingly, manufactured majority support, the most frequently proposed threat, ranked only seventh when both scales were averaged.

## Effectiveness and feasibility of countermeasures

The panel rated countermeasures as modestly effective and modestly feasible (Fig. 4). Five of the 39 countermeasures (13%) received a median effectiveness rating of ‘high,’ and three (8%) received a median feasibility rating of ‘high.’ Mean ratings across the 39 countermeasures fell slightly below the scale midpoint for both effectiveness ($M = 2.83$, 95% CI [2.69–2.97], $t(46) = -2.51$, $P = 0.016$) and feasibility ($M = 2.76$, 95% CI [2.62–2.91], $t(46) = -3.24$, $P = 0.002$). No countermeasure was rated high on both scales (95% bootstrap CI [0–1]; Figs. 1b and 3b), and across countermeasures effectiveness did not covary with feasibility, $\rho = 0.14$, 95% CI $[-0.19, 0.43]$, $P = 0.411$, $n = 39$.

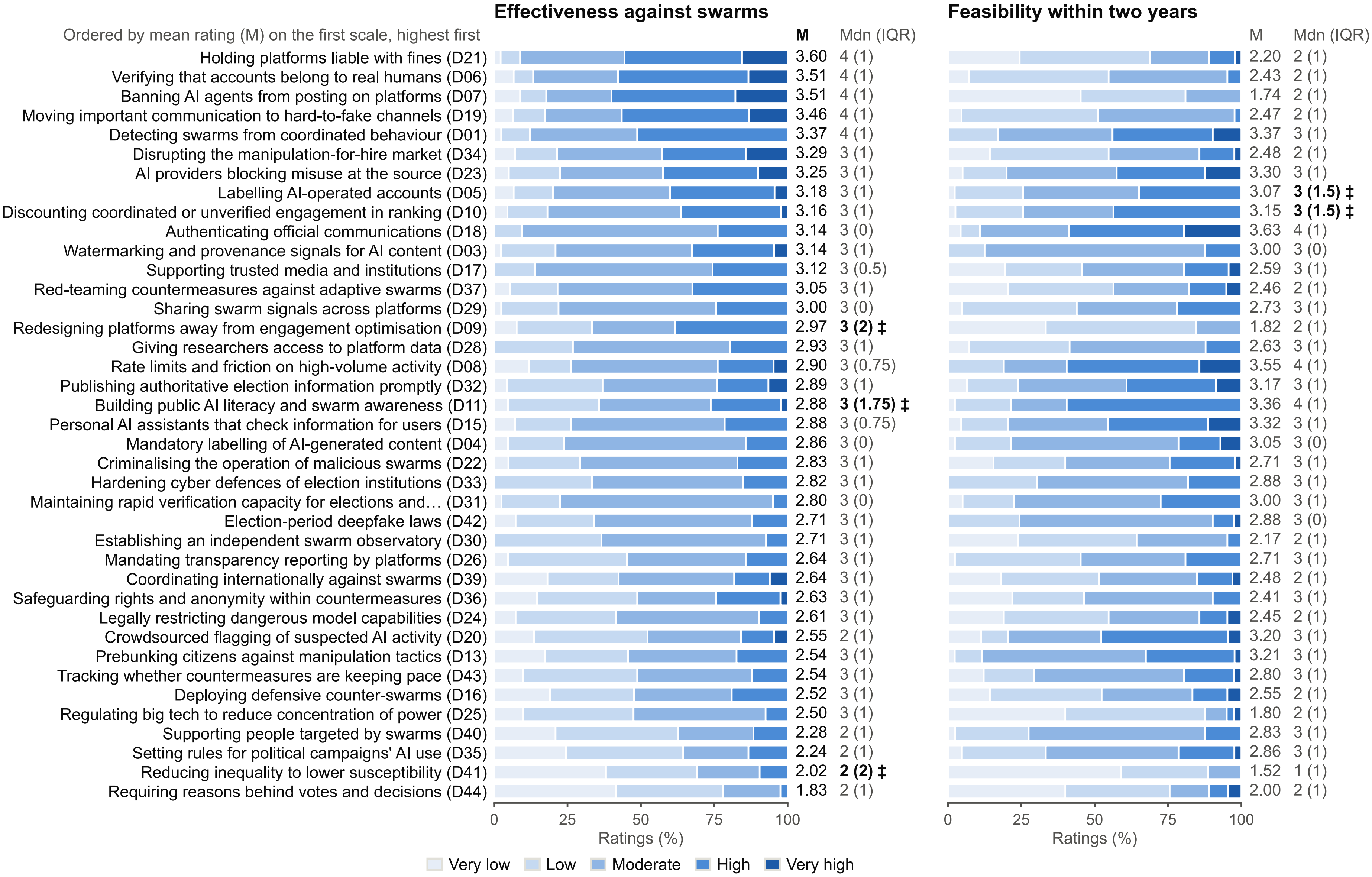

**Fig. 4 | Rated effectiveness and feasibility of 39 countermeasures.** Distribution of final ratings for each countermeasure statement on effectiveness against swarms (first panel) and feasibility within two years (second panel). Statements are ordered by their mean effectiveness rating, highest first, so that the feasibility of the countermeasures judged most effective can be read from the top rows of the second panel. Columns and symbols as in Fig. 2. Full wording in Supplementary Table 6.

Although the two scales were unrelated across all 39 countermeasures, the few countermeasures rated most effective were mostly rated low in feasibility. Four of the five countermeasures with ‘high’ median effectiveness had ‘low’ median feasibility, namely holding platforms liable with fines, verifying that accounts belong to real humans, banning AI agents from posting, and moving important communication to hard-to-fake channels (effectiveness $M$ = 3.46–3.60, feasibility $M$ = 1.74–2.47; Fig. 4). The exception was detecting swarms from coordinated behavior, the most frequently proposed countermeasure in Round 1, which combined ‘high’ median effectiveness ($M = 3.37$) with at least ‘moderate’ median feasibility ($M = 3.37$).

Conversely, the three countermeasures rated high in feasibility were rated only moderate in effectiveness. These countermeasures were authenticating official communications, rate limits and friction on high-volume activity, and public AI literacy (feasibility $M$ = 3.36–3.63).

When effectiveness and feasibility were averaged, the highest-ranked countermeasures were authenticating official communications, detecting swarms from coordinated behavior, AI providers blocking misuse at the source, and rate limits and friction on high-volume activity.

Unlike for threats, the frequency with which a countermeasure was proposed in Round 1 predicted its rated effectiveness ($\rho = 0.53$, 95% CI [0.24–0.74], $P < 0.001$, $n = 39$) but not its rated feasibility ($\rho = 0.02$, 95% CI [−0.29, 0.34], $P = 0.883$). The association with effectiveness did not arise from panelists favoring their own proposals, as the association remained when each proposer’s ratings of their own categories were excluded ($\rho = 0.47$, 95% CI [0.17–0.70], $P = 0.002$; Supplementary Table 13).

To quantify the obstacles to feasibility that panelists saw, two coders classified the 364 comments on countermeasure statements by the obstacle that each comment named (Cohen’s $\kappa$ =

0.84; Methods and Supplementary Note 5). Of the 236 comments that named an obstacle, 56 (24%) cited jurisdiction and enforcement (e.g., “Bad actors will just not comply”), 45 (19%) the absence of incentives for platforms, AI providers, or governments (e.g., “No incentive for companies to do this, they could have done it long ago and haven’t”), and 13 (6%) legal constraints such as protections of speech and privacy. These political and incentive obstacles together accounted for 114 comments (48%), whereas 21 comments (9%) cited technical limits of the countermeasure itself. A further 39 comments (17%) cited cost and capacity, 35 (15%) circumvention by adaptive adversaries or through open-weight models, and 27 (11%) other obstacles such as low public uptake or trust. Political and incentive obstacles outnumbered technical limits in both rounds (Round 2, 52% against 7%; Round 3, 43% against 12%).

## Benefit and feasibility of opportunities

The panel rated the 25 democratic opportunities of AI swarms as more feasible than beneficial (Fig. 1c, Supplementary Fig. 5 and Supplementary Note 4). The mean feasibility rating exceeded the scale midpoint ($M = 3.35$, 95% CI [3.20–3.51], $t(46) = 4.57$, $P < 0.001$), whereas the mean benefit rating did not differ from the midpoint ($M = 3.09$, 95% CI [2.92–3.26], $t(46) = 1.10$, $P = 0.278$). The highest-ranked opportunities were informational services with a clear source of truth, namely voting information, translation across languages and abilities, and plain-language explanation of laws, whereas opportunities that depend on changing citizens’ beliefs or behavior ranked lower. Panelists’ comments on these lower-ranked opportunities questioned demand more than technology (e.g., “The real issue I see is that people would not use such a tool, even if it existed”).

# Ratings converged, mostly on moderate judgments

The panel reached consensus on nearly all items after re-rating. After Round 2, the panel met the consensus criterion (IQR $\leq$ 1 scale point) on 126 of 210 items (60%) and on both scales of 39 of 105 statements. After Round 3, the panel met the criterion on 201 items (96%) and on both scales of 96 statements (Fig. 5a), comprising 79 of 82 threat items, 73 of 78 countermeasure items, and 49 of 50 opportunity items.

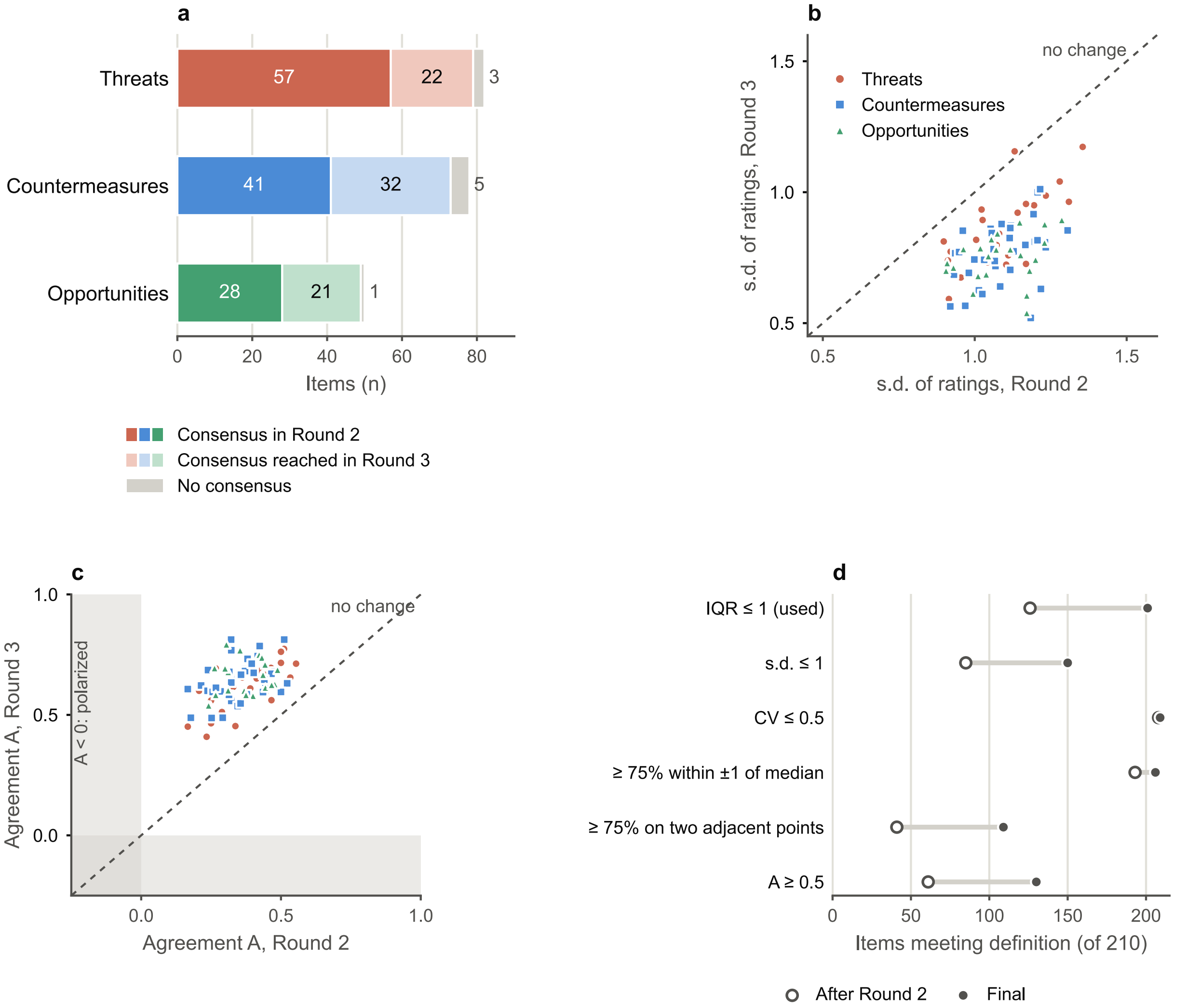

**Fig. 5 | Consensus, convergence and agreement. a**, Number of items that met the consensus criterion in Round 2, met it after re-rating in Round 3, or did not meet it, by domain.

**b**, Standard deviation (s.d.) of ratings in Round 2 and Round 3 for each of the 84 re-rated items, among panelists who rated the item in both rounds ($n$ = 28–44 per item). Points below the dashed line indicate less dispersion in Round 3. **c**, Van der Eijk’s agreement coefficient $A$ in Round 2 and Round 3 for the same 84 items. $A$ is 1 when all ratings fall on one scale point, 0 for a uniform distribution and negative for a polarized one (shaded); no item was below 0 in either round. **d**, Number of the 210 items that meet alternative dispersion-based definitions of consensus after Round 2 (open circles) and in the final data (filled circles). CV, coefficient of variation.

This convergence reflected changes in individual ratings and not the loss of dissenting panelists. Among only those panelists who rated an item in both rounds, 6 of the 84 re-rated items met the consensus criterion with the panelists’ Round 2 ratings, whereas 75 items met the criterion with their Round 3 ratings. Within the same panelists, the standard deviation of ratings decreased on 83 of the 84 items, from a mean of 1.09 to a mean of 0.79 (mean reduction = 0.30, 95% CI [0.27–0.33], paired $t(83) = 22.72$, $P < 0.001$; Fig. 5b). In total, panelists changed 37.0% of their ratings (1,235 of 3,334), and 79.0% of these changes moved toward the Round 2 median.

Convergence narrowed the spread of ratings without shifting the panel’s overall positions. No item mean shifted by more than 0.5 points (median absolute shift = 0.10), and the median rating changed on only 8 of the 84 re-rated items. Seventy-six items met the stability criterion (Supplementary Table 9), and the shifts on the eight items that did not meet the criterion were small (0.21–0.43 points). Seven of these eight items concerned countermeasures, and all seven shifted downward. After reading one another’s reasoning, the panel thus became somewhat more pessimistic about countermeasures while changing little on threats.

Panelists often agreed on a moderate rating, as ‘moderate’ or ‘even chance’ was the most frequent response on 102 of the 210 items (49%). Alternative dispersion-based definitions of consensus classified fewer or more items as having reached consensus, depending on their strictness, but revealed the same convergence between rounds (Fig. 5d and Supplementary Table 8).

Ratings were also not polarized in either round. Van der Eijk’s agreement coefficient $A$, which is negative for polarized distributions, was positive for every item in both rounds. $A$ also increased on all 84 re-rated items, from a mean of 0.36 to a mean of 0.63 (mean increase = 0.27, 95% CI [0.25–0.29]; Fig. 5c).

## Statements lacking convergence

Nine items did not meet the consensus criterion after Round 3 (Fig. 6). They comprised three threat items, five countermeasure items, and one opportunity item, the feasibility of auditing election data for anomalies, which narrowly missed the criterion of IQR $\leq 1$ (IQR = 1.25). Regarding the likelihood of micro-targeted persuasion, some panelists held that such persuasion “is very feasible and part of the point of having swarms in the first place,” whereas others held that “the evidence for the effectiveness of personalised persuasion by AI is extremely weak at this time.” Regarding the severity of citizens withdrawing from political participation, panelists disagreed about the direction of the effect, with one panelist commenting that “Less online engagement is probably a benefit to democracy” and another that “the consequences could be enormous even if the likelihood isn’t that great.” Regarding the likelihood of synthetic volume drowning out authentic voices, panelists disagreed about whether institutional and individual adaptation would offset the synthetic volume (“there will also be institutional ‘antibodies’”; “People will just turn to established outlets”). The five countermeasure items concerned the feasibility of labeling AI-operated accounts and of discounting coordinated engagement in ranking, and the effectiveness of public AI literacy, of redesigning platforms away from engagement optimization, and of reducing inequality.

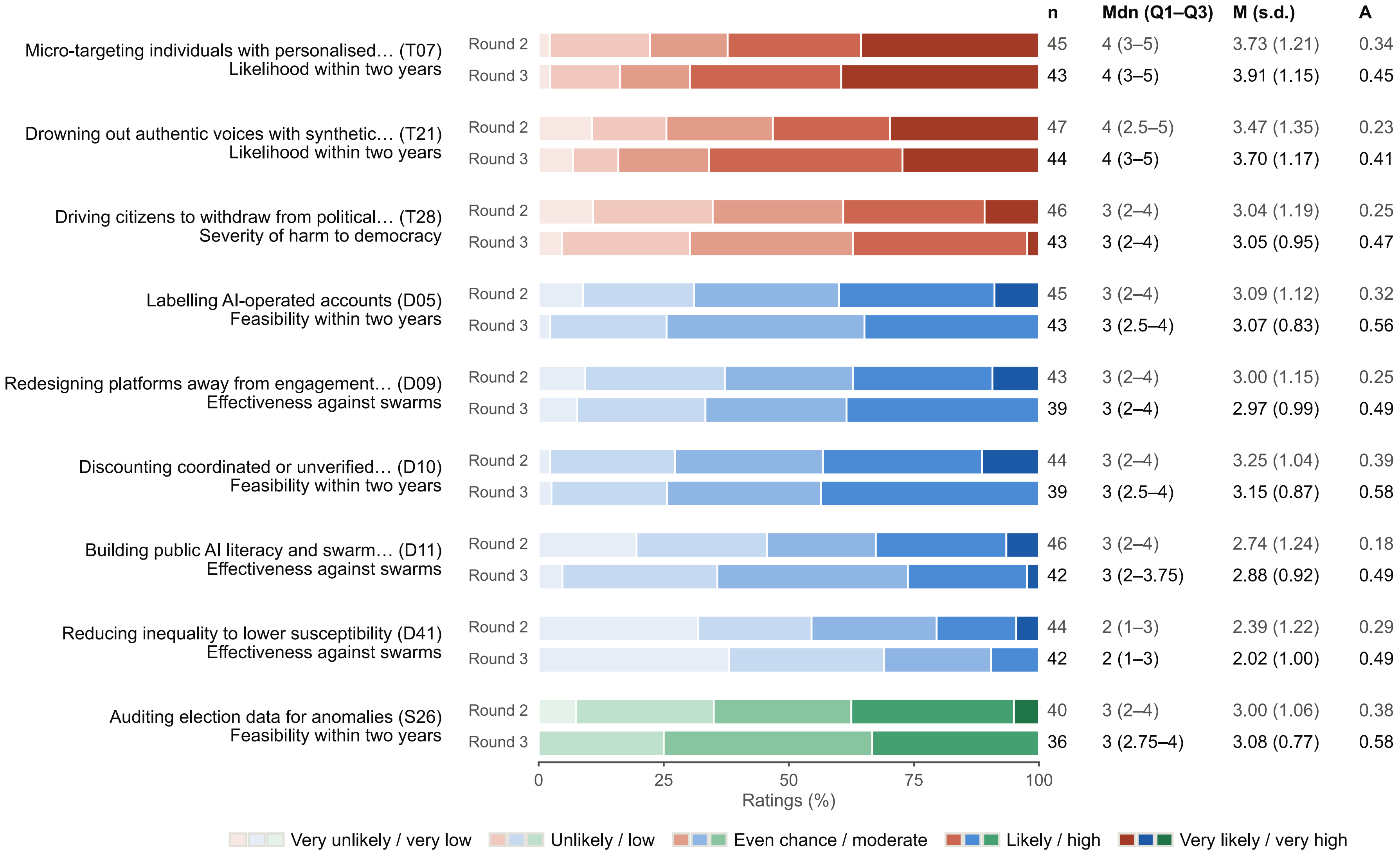

**Fig. 6 | The nine items without consensus after Round 3.** Distribution of ratings in Round 2 and in Round 3 for each item on which the interquartile range remained above one scale point after Round 3. Columns give the number of raters ($n$), the median (Mdn) with the first and third quartiles (Q1–Q3), the mean ($M$) with the standard deviation (s.d.) and Van der Eijk’s agreement coefficient $A$. Codes in parentheses refer to Supplementary Tables 5–7, which give the full wording; the same values are tabulated in Supplementary Table 12. Darker shading indicates a higher rating; threat items are shown in red and the other items in blue.

## Differences by expertise

Ratings did not differ detectably between fields of expertise, although the comparisons had the power to detect only large differences. None of the 48 comparisons between members and non-members of the eight expertise classes on panelist-level mean ratings was significant after correction for multiple testing (Holm-adjusted $P \geq 0.460$; Supplementary Table 11), and the 18 panelists who selected one of the two technical classes did not differ reliably from the other 29 panelists on any of the six scales (all $P \geq 0.084$; Supplementary Table 13). With classes of 6–19 panelists, however, the smallest difference detectable with 80% power was about 0.6 points on the five-point scale, roughly one standard deviation of the panelist means.

# Discussion

Experts across eight fields forecast that AI swarms will pose likely threats to democracy within two years and that these threats will be difficult to counter. Their ratings indicate what to act on now, what to prepare for, and what research must still settle (Fig. 7). Fifteen threats were rated both likely and severe with consensus and warrant action now. These threats concern the information environment and trust, and include false political narratives, smears of candidates, and election fraud narratives. Seven threats were rated severe but not likely, among them swayed vote choices, attacks on election infrastructure, and political violence, and warrant preparation. Among countermeasures, authenticating official communications, friction on high-volume activity, and behavioral detection of coordination can be implemented now, whereas the four countermeasures rated effective but low in feasibility depend on political decisions or, in the case of hard-to-fake communication channels, on resources and public uptake. The eight threat and countermeasure items without consensus, which include whether personalized persuasion will succeed at scale and whether AI literacy is effective, identify questions that research must settle.

| | Act on now | Prepare for | Research must settle |
|---|---|---|---|
| **Threats** | **Rated likely and severe**<br>• Spreading false political narratives at scale<br>• Smearing candidates and misrepresenting their positions<br>• Making large influence operations cheap for any actor<br>• Manufacturing the appearance of majority support<br>• Delegitimising elections through fraud narratives<br>• Stoking hostility between social groups<br>• Suppressing turnout through targeted demobilisation<br>• Hijacking attention and agenda-setting through engagement<br>• Eroding trust in institutions and experts<br>• Eroding trust in all information<br>• Eroding trust in journalism and mainstream media<br>• Fabricating events and evidence with synthetic corroboration<br>• Fragmenting shared reality across groups<br>• Weakening citizens' independent political judgement<br>• Harassing public figures into silence or withdrawal | **Rated severe, not likely**<br>• Swaying vote choice at scale<br>• Cyberattacks on election infrastructure and political targets<br>• Inciting political violence<br>• Poisoning shared knowledge sources and the historical record<br>• Harassing ordinary citizens into silence or withdrawal<br>• Pushing individual attitudes toward extremes<br>• Building long-term trust before manipulating | **No consensus on the scale named**<br>• Micro-targeting individuals with personalised persuasion (likelihood)<br>• Drowning out authentic voices with synthetic volume (likelihood)<br>• Driving citizens to withdraw from political participation (severity) |
| **Countermeasures** | **Feasible now, or effective and moderately feasible**<br>• Authenticating official communications<br>• Rate limits and friction on high-volume activity<br>• Detecting swarms from coordinated behaviour | **Rated effective but low in feasibility**<br>• Holding platforms liable with fines<br>• Verifying that accounts belong to real humans<br>• Banning AI agents from posting on platforms<br>• Moving important communication to hard-to-fake channels | **No consensus on the scale named**<br>• Labelling AI-operated accounts (feasibility)<br>• Discounting coordinated or unverified engagement in ranking (feasibility)<br>• Redesigning platforms away from engagement optimisation (effectiveness)<br>• Building public AI literacy and swarm awareness (effectiveness)<br>• Reducing inequality to lower susceptibility (effectiveness) |

**Fig. 7 | Guidance derived from the final ratings.** Threats and countermeasures sorted by a fixed rule applied to the final ratings (high, median rating of ‘likely’ or ‘high’ or above; consensus, IQR $\leq 1$ on both scales). Act on now: threats rated high on likelihood and on severity; countermeasures rated high on feasibility, or high on effectiveness and at least moderate on feasibility. Prepare for: threats rated high on severity but not on likelihood; countermeasures rated high on effectiveness but low on feasibility. Research must settle: statements with a scale that did not reach consensus (scale named in parentheses). Within cells, statements are ordered by mean rating. The remaining 16 threats and 27 countermeasures met none of these criteria and are not shown (see Figs. 2 and 4). Statement wording as in Supplementary Tables 5 and 6.

The threats judged most likely extend existing problems, namely false narratives at scale, smears, fraud narratives about elections, cheaper influence operations, and the use of AI as an excuse to dismiss genuine evidence.[59] By contrast, the threat judged most severe, shifting enough votes to change an election, was judged least likely, which is consistent with the small size of persuasion effects[38] and the mixed evidence on the effects of past influence operations.[32,33,36] The panel therefore expects AI swarms primarily to degrade the information environment and erode trust in elections and institutions within two years, and not to produce decisive, engineered electoral outcomes. This expectation aligns with the argument that the harm of disinformation to democracy lies less in changed election outcomes than in damage to the conditions of public deliberation.[31] The dissociation between likelihood and severity may also arise because some statements describe actions that AI swarms can carry out themselves, whereas other statements describe outcomes that depend on how people respond.

These findings help reconcile the two positions described in the introduction. One position warns that AI swarms endanger the epistemic foundations of democracy,[2,4] whereas the other position notes that the predicted attacks have not materialized.[44] The panel’s ratings suggest that the two positions concern different outcomes. Experts who doubt that AI swarms will sway elections within two years may still expect AI swarms to flood the information environment, smear political candidates, and delegitimize policy decisions and election outcomes.

Because likelihood did not covary with severity across threats, neither dimension can substitute for the other when threats are prioritized. A threat rated unlikely may still warrant investment if the threat is rated severe, as platforms and regulators routinely devote substantial resources to rare but grave harms.

The threats that attract the most attention are not necessarily the threats that experts rate as most likely or most severe. Synthetic consensus, the scenario that dominates public discussion and was proposed most often in Round 1, was rated high on both scales but was neither the most likely nor the most severe threat, and the frequency with which a threat was proposed in Round 1 was not reliably related to its ratings, although with 41 threats a moderate association cannot be excluded.

The panel was skeptical about countermeasures. Mean effectiveness and feasibility ratings both fell slightly below the scale midpoint, and the countermeasures rated most effective were among the countermeasures rated least feasible. This skepticism increased after panelists read one another’s reasoning, which suggests that the low ratings rest on the reasons that panelists gave one another and not on initial unfamiliarity with the countermeasures.

A central result is that panelists attributed the low feasibility of countermeasures to politics and incentives more than to technology. Of the coded comments that named an obstacle, 48% cited jurisdiction, incentives, or law, and 9% cited technical limits. Three of the countermeasures rated most effective, namely platform liability, proof of personhood, and restrictions on agents, are technically available, but panelists considered them blocked by jurisdictional limits, constitutional protection of speech, privacy concerns, and the commercial interests of platforms. Politics was not the only obstacle, however. Cost and capacity accounted for one in six of the obstacles named and, together with low public uptake, were what panelists saw as standing in the way of moving communication to hard-to-fake channels. Panelists also expected adversaries to circumvent measures such as watermarking and rate limits, and noted that open-weight models lie beyond provider-level and legal controls.

The countermeasure closest to being both effective and feasible was behavioral detection of coordination. Current practice already relies on behavioral detection,[6,7] and recent work suggests that temporal signatures of coordination can help to detect[60] and even anticipate influence operations.[61] Behavioral detection nonetheless has two limits. First, AI swarms may evade detection, as the panel rated continuous evasion as likely, although evasion imposes costs on the attacker.[29] Second, detection acts after the fact, and removing a network does not undo effects that have already spread through human users. Because even the most promising countermeasure is limited, the results support combining interventions over relying on single fixes.[46]

The panel was cautious about democratic opportunities. The opportunities rated highest were services with a verifiable source of truth, whereas the opportunities most prominent in the research literature, such as correcting false beliefs in dialogue[37] and supporting deliberation,[50] were rated moderate. Panelists attributed these moderate ratings to doubts about demand and trust, so the ratings reflect expected adoption within two years and do not contradict experimental evidence that such tools are effective when used.

The convergence between rounds should be interpreted cautiously, because it may partly reflect conformity. Four of five rating changes moved toward the previous median, a pattern that both informational influence and conformity to feedback would produce.[55,62] As is standard in Delphi studies,[55,58] panelists whose Round 3 rating lay more than one point from the panel’s Round 2 median were also asked to give a reason (Methods), a requirement that can incentivize convergence. Ratings for which a reason was required were changed about twice as often as other ratings (75% against 38%; Supplementary Table 13), so the requirement probably contributed to convergence without being its only source. Two features of the data nonetheless argue against convergence by mere compliance. First, the median changed on only 8 of the 84 re-rated items and mean shifts were small, so the feedback narrowed the distributions of ratings without relocating these distributions. Second, the small shifts on countermeasures went in one direction: the mean fell on 33 of the 37 re-rated countermeasure items (by 0.14 points on average), a directional change that conformity to a central value alone would not produce.

Because consensus criteria vary widely between Delphi studies[63,64] and the number of items reaching consensus therefore depends on the definition (Supplementary Table 8), we report the full distributions of ratings. The nine items that remained dispersed mostly involve substantive disagreements about facts (whether personalized persuasion works) and values (whether withdrawal from online debate harms democracy). These disagreements are candidates for empirical research (Fig. 6).

Several limitations qualify these conclusions. Four limitations concern the composition of the panel. First, the panel is a self-selected 30% of the invited experts, and 44 of the 63 panelists completed all rounds. The panel may therefore over-represent experts who consider the topic important, and participation was higher among computational social scientists and psychologists than in other fields. Second, panelists were recruited partly from the research team’s network, which includes authors of the paper that defined the concept[2] (six of the 63 Round 1 panelists). This recruitment could inflate concern, although the low rated likelihood of the most dramatic outcomes argues against uniform alarm, and excluding these six panelists left all domain averages and the absence of a countermeasure rated high on both scales unchanged (Supplementary Table 13). Third, the panel was predominantly academic (49 of 63) and based in Europe or North America (55 of 63), so the feasibility ratings in particular reflect the regulatory environments of those regions. Fourth, some panelists rated their own expertise as weak, and five panelists declared a possible conflict of interest at enrollment or a competing interest as authors (several authors have current or past ties to AI or platform companies; see Competing interests). The main results were robust to excluding either group, with one exception. Without the five panelists who declared a conflict or a competing interest, the below-midpoint effectiveness rating of countermeasures was no longer statistically reliable (Supplementary Table 13).

Three further limitations concern the statements and the ratings. First, several panelists questioned whether AI swarms are distinct from AI-enabled manipulation in general (“Most of this has nothing to do with ‘swarms’, it has to do with AI”) and rated accordingly. This caveat applies to the statements of all three domains, because each referred to AI swarms. As noted in the Introduction, the results are therefore best read as forecasts about coordinated AI agents at scale and do not test the swarm concept, which varies in its operational definition. Second, some statements combined several mechanisms, and likelihood, severity, and feasibility vary by country and platform, so ratings averaged over contexts tend toward the scale midpoint. Rating threats separately may also understate risks that compound. Third, ratings are ordinal judgments on verbal scales and not calibrated probabilities, and expert forecasts of this kind have an uncertain record. The survey also left ‘at scale’ undefined, and the likelihood ratings may partly describe the present. We therefore propose resolution criteria for the six threats rated most likely (Supplementary Table 14).

The task for platform designers, regulators, and election administrators is to limit the cumulative degradation of the information environment with countermeasures that are individually imperfect. Most of the countermeasures that experts expect to be most effective require political decisions that the experts do not expect to be taken soon. Narrowing this gap between feasibility and effectiveness is a problem of governance more than of engineering, and the panel’s assessment suggests that effort is most needed there.

# Methods

## Design

The three-round Delphi design combined one generative round with two rating rounds.[54,55] In Round 1, panelists proposed threats, countermeasures, and opportunities in free text. These proposals were consolidated into individual statements, which were rated in Round 2 by experts on two scales (likelihood and severity for threats, effectiveness and feasibility for countermeasures, and benefit and feasibility for opportunities). In Round 3, experts re-rated only the items (statement–scale combinations) on which consensus had not been reached; experts were provided with anonymized feedback from Round 2. The study ran on a purpose-built, self-hosted web platform that panelists could reach only through a personal invitation link. Reporting followed standard protocols on the conduct and reporting of Delphi studies.[65] The study was not preregistered, and no statistical methods were used to predetermine the size of the panel.

## Expert panel

The panel was recruited to be balanced across eight fields of expertise. Following the logic of the Knowledge Resource Nomination Worksheet procedure,[66] we first defined eight target expertise classes: AI and multi-agent systems; AI security and adversarial machine learning; computational social science and detection of influence operations; social and political psychology; election administration and integrity; platform trust and safety; AI governance, technology law and policy; and disinformation journalism and open-source intelligence. We then nominated candidates into each class from the research team’s professional network and from public sources (publication records, institutional pages, conference programs, and practitioner communities). We recorded the source and the target class of each candidate in a selection log. The research team did not score candidates’ expertise; panelists rated their own expertise and selected their own expertise classes at enrollment. We set invitation targets per class, which yielded a final longlist of 208 candidates (22–33 per class).

All 208 experts received a personalized e-mail invitation from the project leader with an individual access link. Round 1 was open from 27 July to 28 August 2026, Round 2 from 28 September to 15 October 2026, and Round 3 from 20 October to 9 November 2026. Panelists who had completed Round 1 were invited to Round 2, and all Round 3 respondents had completed Round 2. Round 1 included a one-time enrollment block that comprised informed consent, expertise classes, self-rated expertise, sector, region, years of experience, a conflict-of-interest declaration, and a preference for how to be credited. Panelists selected their own expertise classes and could select several (Table 1).

Participation in Round 1 differed by field, whereas retention across rounds did not. Nearly half of the invited computational social scientists and psychologists took part in Round 1, compared with 15–32% of the experts invited in the other six fields, $\chi^2(7) = 15.45$, $P = 0.031$. After Round 1, the composition of the panel changed little (Table 1). Retention from Round 1 to Round 2 did not differ reliably between fields, Fisher’s exact tests of members against non-members of each of the eight expertise classes, all Holm-adjusted $\mathrm{P} \geq 0.328$, and the lowest retention was among panelists in AI and multi-agent systems (15 of 25). Panelists who continued to Round 2 had also contributed a similar number of Round 1 proposals as panelists who did not continue, medians 10 and 9, $n = 47$ and 16, Mann–Whitney $U = 385$, $\mathrm{P} = 0.893$.

## Round 1: Idea generation

Panelists submitted proposals in free text, with one idea per entry and no limit on the number of entries. The survey had four sections, namely threats (specific ways in which malicious AI swarms could damage democratic processes), countermeasures (labeled ‘defences’ in the survey), strengthening democracy (ways in which AI swarms could strengthen democratic processes, independent of any attack), and an optional section for anything else. Panelists were asked to phrase each idea as a single rateable statement. Wherever the working definition of an AI swarm[2] was needed, the survey displayed it as a set of AI-controlled agents that keep persistent identities, coordinate toward shared goals while varying their content, adapt in real time to engagement, operate with little human oversight, and can act across platforms.

## Consolidation of proposals into statements

Because the consolidation step determines what the panel can rate, we treated consolidation as a content analysis and organized it in three stages. Every proposal can be traced from its raw text to its final category through both coders’ labels, the reconciliation decisions, both coders’ closed-coding assignments, and any resolution record. Statement wording followed guidance on Delphi item formulation.[67]

*Preparation.* The 602 proposals were given stable identifiers and kept in the section in which they had been entered. The coding unit was one distinct mechanism, measure, or benefit, and the panelist’s rationale counted as part of the proposal’s meaning. As a sorting aid only, proposals were embedded locally with a sentence-transformer model (all-mpnet-base-v2) and clustered within section (agglomerative clustering, complete linkage, cosine distance threshold 0.50). Each proposal’s cluster and five nearest neighbors were shown to the coders as hints.

*Stage 1, open coding.* Two coders, one with a Master’s degree in psychology (coder A) and one doctoral student in psychology (coder B), worked on separate copies of the material and were blind to each other’s coding. No category list existed beforehand. Each coder read every proposal with its rationale and assigned a free-text label of their own devising, a decision (merge, keep, drop as off-topic, or move to another section), and an optional note. Coders could give a proposal more than one label. Coder A used 51, 46, 38, and 25 distinct labels for the threats, countermeasures, strengthening, and other sections, and coder B used 45, 46, 33, and 22 distinct labels.

*Stage 2, reconciliation into a codebook.* To make reconciliation reproducible and to limit the influence of the research team’s priors, an LLM (Claude Fable 5.1, Anthropic) drafted one category list per section from both coders’ labels and item assignments, which it received without panelist identifiers. The LLM was instructed to apply five written criteria to each category. First, the category names one mechanism, measure, or benefit and not a topic. Second, the category can be written as a single sentence that a rater could score without asking which part is meant. Third, a rater could plausibly rate the category high while rating its nearest neighbor low. Fourth, the category is grounded in proposals from at least two panelists, or from one panelist with a clearly distinct mechanism, in which case the category was flagged. Fifth, the name of the category is a short phrase without conjoined mechanisms or evaluative language. For every category, the draft gave a definition, the coder labels that the category absorbed, and its nearest neighbors. For every proposal, the draft gave a primary category, an optional secondary category, and a note where the proposal contained two ideas. A validation script confirmed that every proposal was assigned exactly once and that every coder label was mapped.

The LLM was required to flag every merge, split, move, or drop that it considered debatable. The principal investigator decided each of the 39 flagged questions individually and recorded a rationale. The LLM’s recommendation was followed in 30 cases and overruled in 9 cases, and in each overruled case the decision turned on whether a rater could rate the two categories differently. A script then applied the decisions to produce the frozen codebook, which comprised 37 threat categories, 37 countermeasure categories (one of which, safeguarding rights and anonymity within countermeasures, describes a design principle), 25 opportunity categories, and 15 categories of other comments. Seventeen proposals were moved between sections at this point. Because compound proposals had been the main source of divergence in open coding, 69 proposals were split into 139 sub-units, each carrying the original text and a note stating which facet to code. This split yielded 672 coding units (265 threats, 225 countermeasures, 153 opportunities, 29 other).

*Stage 3, closed coding.* Both coders then assigned each of the 672 units to exactly one category in a purpose-built web application (18–23 September 2026). Units were presented in a fixed random order within each section, which was identical for both coders, and showed only the proposal, its rationale, and the facet note. Coders saw neither the draft category from Stage 2 nor each other’s answers. Coders rated their confidence and could propose a new category where no category fitted. In a pilot phase, the first 20% of units in each section were double-coded against a pre-specified target of $\kappa \geq 0.80$ per section. The target was met in every section (pilot $\kappa = 0.80$, 0.93, 0.83, and 1.00), so the codebook was frozen without revision and the remaining units were released to both coders.

Reliability was computed per section as raw agreement and Cohen’s $\kappa$. Final agreement was 83% ($\kappa = 0.82$) for threats, 92% ($\kappa = 0.91$) for countermeasures, 90% ($\kappa = 0.90$) for opportunities, 97% ($\kappa = 0.96$) for other comments, and 88% ($\kappa = 0.88$) over all 672 units (Supplementary Table 10). The coders resolved the 80 units on which they disagreed by discussion and logged each resolution. One of the two original codes was adopted in 46 cases, a third existing code was adopted in one case, both codes were retained in 24 cases, a missing category was added in 6 cases (four threat and two countermeasure categories, each from a single proposal), and 3 units were too fragmentary to code.

*From categories to statements.* Each threat, countermeasure, and opportunity category, including the six categories added at resolution, was written as one neutral statement with a short label, using the codebook definition as the source (41 threats, 39 countermeasures, 25 opportunities; full wording in Supplementary Tables 5–7). Residual codes and the categories of other comments were not rated. The number of panelists who had proposed a category was recorded but was not a criterion for inclusion.

## Rounds 2 and 3: Rating and re-rating

In Round 2, panelists rated each statement on two five-point scales. Threats were rated on likelihood of occurring at scale within two years (*very unlikely*, *unlikely*, *even chance*, *likely*, *very likely*) and on severity of harm to democracy (*very low, low, moderate, high, very high*). Countermeasures were rated on feasibility within two years and on effectiveness against swarms, and opportunities were rated on feasibility within two years and on potential benefit to democratic processes (all four scales *very low, low, moderate, high, very high*). Panelists were instructed to rate only statements within their expertise and to skip all other statements, and panelists could attach a comment to any statement. Round 2 included one open question after each block, and Round 3 included a closing question. Across the panel, 92.5% of all item presentations in Round 2 were rated (median 204 of 210 items per panelist, IQR 193–210).

Panelists wrote 590 comments on individual statements in Round 2 and 451 comments in Round 3.

In Round 3, each item on which the panel had not reached consensus in Round 2 was presented again. Items that had reached consensus in Round 2 were not presented again, and their Round-2 ratings were deemed final. Above each statement, the platform showed the panel’s Round-2 median, IQR, and response distribution with the number of raters, the panelist’s own Round-2 rating, and anonymized comments from other panelists. Panelists were anonymous to one another throughout.

Following common Delphi practice,[55,58] a panelist whose Round-3 rating differed from the panel’s Round-2 median by more than one scale point was asked to give a reason in the comment box before the statement counted as completed. Changing a rating did not in itself require a justification. Consistent with this rule, 91% of Round-3 ratings more than one point from the Round-2 median carried a comment, against 12% of the other ratings. Such a requirement can incentivize convergence, because moving into the band requires less effort than writing a justification and an unsure panelist may take the median as the safer answer. The requirement arguably also makes the remaining disagreement more meaningful, because a rating that stays outside the band after the panelist has seen the distribution and the other panelists’ arguments, and has written down why, constitutes dissent and not noise. Movement toward the median was not confined to ratings for which a reason would otherwise have been required. Among ratings that changed, 87% of the ratings that had been off the median but within one point of the median moved toward the median, compared with 99% of the ratings further away (Supplementary Table 13).

## Coding of comments on countermeasures

To quantify the obstacles to feasibility that panelists named, the two coders of the Round 1 content analysis independently coded all 364 comments attached to countermeasure statements in Round 2 (196 comments) and Round 3 (168 comments). Each comment was assigned to one category of the codebook: jurisdiction and enforcement; incentives and commercial interests of platforms and AI providers; legal and constitutional constraints, including protections of speech and privacy; open-weight models and circumvention; technical limits of the measure; cost and capacity; another obstacle; or no obstacle to feasibility named. Comments were presented in a fixed random order together with the statement to which they were attached, and the coders were blind to each other’s codes, to the ratings, and to the identity of the panelists. The codebook was revised once after both coders had coded a first set of 73 comments ($\kappa = 0.81$); all 364 comments were then coded anew with the final codebook. Agreement in this final coding was 87% (Cohen’s $\kappa = 0.84$, 95% CI [0.79–0.88]). Of the 48 disagreements, 45 were resolved by discussion between the coders and three by the project lead, and the reason for each resolution was recorded. In the final codes, 236 comments named an obstacle and 128 named none, and percentages are given among the 236 (codebook in Supplementary Note 5).

## Consensus and stability

Responses were coded 1–5. Consensus on an item was defined as an IQR of at most one scale point, with quartiles computed by linear interpolation, which means that the middle half of the panel lies within two adjacent scale points.[64] We defined consensus as agreement among panelists regardless of the level of the rating, because the aim was to estimate how likely, severe, effective, feasible, or beneficial the panel judged each statement to be, and not to have statements endorsed or rejected. This was the platform’s decision rule when Round 2 closed, and it determined which items were returned in Round 3. The level of a rating was classified separately from agreement as high (median $\geq 4$), low (median $\leq 2$), or moderate. To distinguish dispersed from polarized distributions, we computed Van der Eijk’s agreement coefficient $A$.[68] $A$ decomposes the response distribution into layers of equal frequency, scores each layer from 1 (all ratings on one scale point) through 0 (uniform) to $-1$ (ratings split between the two extreme points) according to the pattern of occupied scale points, and sums the layers weighted by their frequency (Supplementary Note 1). $A$ is therefore 1 for complete agreement, 0 for a uniform distribution, and negative for a bimodal distribution.

Because consensus definitions differ widely between studies,[63,64] we recomputed the number of items reaching consensus under nine alternative definitions, five based on dispersion and four based on location (Supplementary Table 8). Among the dispersion-based definitions, 206 items had at least 75% of ratings within one point of the median, 150 items had a standard deviation of at most 1, 130 items had an agreement coefficient $A$ of at least 0.5, and, under the strictest definition, 109 items had at least 75% of ratings on two adjacent scale points. Location-based definitions, for instance at least 75% of ratings in the two highest or the two lowest scale points, treat agreement on a moderate judgment as an absence of consensus and therefore suit Delphi studies that aim to endorse or reject statements. Under that location-based definition, 23 items would have reached consensus.

Between-round change was analyzed for the 84 re-rated items among panelists who rated the item in both rounds. An item was classified as stable when the absolute shift in the mean was at most 0.5 points and a two-sided Wilcoxon signed-rank test on the paired ratings was not significant at $\alpha = 0.05$ (zero differences dropped, mid-ranks for ties, normal approximation with continuity correction). The effect size is $r = |z|/\sqrt{n}$ for the $n$ non-zero pairs. These tests are descriptive and were not corrected for multiplicity. With Holm correction across the 84 tests, one test remained significant (effectiveness of requiring reasons behind votes). To separate opinion change from attrition, we recomputed the Round-2 IQR using only panelists who rated the item again in Round 3. Convergence was described by the change in the standard deviation of matched panelists’ ratings, by the proportion of ratings changed, and by the proportion of changes that reduced the distance to the Round-2 median.

## Analysis

Items that reached consensus in Round 2 were not rated again. The final ratings of an item are therefore the ratings from Round 3 if the item was re-rated and the ratings from Round 2 if the item was not re-rated. For each statement, scale, and round, we report the number of raters, the response distribution, median, IQR, mean, standard deviation, percentage of ratings in the two highest scale points, and $A$. Means of item ratings have 95% confidence intervals (CIs) based on the $t$ distribution, and intervals not reported in the text are given in the output files in the repository. For the overall ordering reported in the text and in Supplementary Tables 5–7, statements were ordered within domain by the mean of their two scale means. In Figs. 2 and 4 and Supplementary Fig. 5, statements are instead ordered by the mean of the scale shown on the left so that the order can be read from the figure.

Associations across statements were tested with Spearman’s rank correlation, with 95% CIs from the Fisher $z$ transformation using the Bonett–Wright standard error.[69] The numbers of statements in Fig. 1 are given with 95% percentile intervals from 5,000 bootstrap resamples of panelists, and in each resample every statement was reclassified from the resampled median ratings. The relation between Round-1 salience and ratings used the number of panelists whose proposals had been coded to the category.

Differences between the two scales of the countermeasure and opportunity domains, which share the same response labels, used each panelist’s mean over their final ratings of the items on each scale (the Round-3 rating where the item was re-rated and the panelist rated it again, the Round-2 rating otherwise). These panelist means were compared between scales with paired *t*-tests and against the scale midpoint with one-sample *t*-tests. Wilcoxon signed-rank tests on the same data led to the same conclusions in every case and are reported in the output files. The same paired test was used for the change in dispersion and agreement across the 84 re-rated items. As an exploratory analysis, panelists who did and did not select each of the eight expertise classes were compared on their mean Round-2 rating on each of the six scales with Mann–Whitney tests (48 tests, Holm-corrected) and on retention to Round 2 with Fisher’s exact tests.

Robustness checks are reported in Supplementary Table 13. These checks comprise the panelist-level means restricted to the panelists who completed Round 3; the salience correlations without each proposer’s ratings of the categories they themselves had proposed; the headline results without the panelists who were co-authors of ref. 2, without the panelists who had declared a conflict of interest at enrollment or a competing interest as authors, and by self-rated expertise and years of experience; change between rounds by the distance of the Round-2 rating from the Round-2 median; and, as a post hoc contrast suggested during internal review, a comparison of panelists who selected one of the two technical expertise classes with all other panelists (Welch’s *t* interval and Mann–Whitney test). For analyses that exclude or compare small groups of panelists (expertise classes, co-authors of ref. 2, panelists with a declared conflict of interest, and self-rated expertise), Supplementary Tables 11 and 13 report group sizes, the direction and statistical reliability of each result, and family-wise summaries only. Exact group statistics are withheld because, combined with the public panelist-level ratings, these statistics would allow individual panelists to be identified in the dataset.

All tests are two-sided. $P$ values are reported to three decimal places or as $P < 0.001$. Comments and open answers were read in full and are quoted to illustrate the reasons given for ratings. Apart from the comments on countermeasure statements (see above), they were not formally coded. Quotations are verbatim apart from the removal of identifying details and the correction of obvious typing errors. All statistics were computed in Python 3.14 (pandas 2.3, NumPy 2.3, SciPy 1.16, scikit-learn 1.8) independently of the survey platform and reproduced the platform’s own item statistics, consensus classifications, and stability tests exactly.

## Inclusion and ethics

Experts were nominated by field of expertise and not by country, and all panelists were offered authorship on the same terms, irrespective of region, sector, or career stage. Even so, 55 of the 63 panelists were based in Europe or North America, so regions in which the feasibility of countermeasures may differ most are under-represented. We discuss this limitation above.

The study was reviewed in the country of the lead institution (Norway) and approved by the Norwegian Agency for Shared Services in Education and Research (reference no. 966149). The study involved adult professionals answering questions about their professional field and posed no risk to participants beyond the processing of contact details described below. The legal basis was informed consent (Article 6(1)(a) GDPR), which could be withdrawn at any time. The first survey page combined the information letter and consent form and blocked progress until consent was given. Panelists received no compensation. Responses were stored under a random personal access token. The list linking tokens to names and e-mail addresses was held separately by the research team and will be deleted once the panel has concluded and the results are published.

All panelists were offered the opportunity to co-author the resulting publication. At enrollment, panelists stated whether they wished to be named as collaborators or group authors, to be acknowledged by name, or to remain anonymous. The consent materials stated that, under the criteria of the International Committee of Medical Journal Editors, completing the survey does not by itself constitute authorship, which also required reviewing and approving the manuscript. This choice had no bearing on anonymity within the study.

## Use of large language models

Claude Fable 5.1 and 5.2 (Anthropic) were used in the coding and writing process. In the content analysis, Fable 5.1 drafted the reconciliation of the two coders’ category systems under the written criteria described above, and every debatable decision was flagged and decided by the principal investigator. The open and closed coding was done by the two human coders. The analysis code and the manuscript were written by the authors. Fable 5.1 and 5.2 were used to streamline and structure the code and to assist in revising and editing the text. The authors reviewed and verified the code, the results, and the text, and take full responsibility for the content of the publication. The model, the date of access, the instructions, and the unedited draft output of the reconciliation step are documented in Supplementary Note 2. The material passed to the model consisted of the proposals and the coders’ labels and contained no names, e-mail addresses, or access tokens. This processing was covered by the data-protection assessment of the project.

# Data availability

The anonymized data are available on Zenodo (https://doi.org/10.5281/zenodo.24523181): all Round 1 proposals, the open-coding and closed-coding records with the codebook, every reconciliation and resolution decision, all Round 2 and Round 3 ratings, comments, and open answers, and both coders’ codes for the comments on countermeasure statements with the codebook and the resolution of each disagreement. Platform access tokens were replaced by random identifiers, submission times were removed, and passages in free text that could identify a panelist were redacted and marked. Because most panelists are named as authors, the Round 1 proposals and the ratings carry different identifiers and the comments carry none, so that what a panelist wrote cannot be linked to how they rated. Panelist-level expertise and background data, the link between the two sets of identifiers, and exact statistics for small groups of panelists are not public, because they would allow individual panelists to be identified. Counts per class and round and the aggregate results are provided, and the restricted files are available from the corresponding author for verification under a confidentiality agreement.

# Code availability

All code is available in the same repository: the scripts used to prepare, cluster, and reconcile the Round 1 proposals, the source of the closed-coding application, and the Python scripts that reproduce every statistic, table, and figure reported here from the anonymized data.

# Competing interests

| Author | Competing interests |
| --- | --- |
| Jonas R. Kunst | None |

| Author | Competing interests |
| --- | --- |
| Daniel T. Schroeder | None |
| Mohammed K. A. Abdulzahra | None |
| David Agranovich | David Agranovich is currently employed by Google as a Security Engineer working to secure AI/agentic systems and is a former employee of Meta Platforms, Inc., where they led threat disruption efforts (including countering AI/agentic enabled disinformation) during the period in which this research was conducted. Neither Google nor Meta had any role in the study design, data collection, analysis, decision to publish, or preparation of the manuscript, and the views expressed are solely those of the author. |
| Dolores Albarracin | None |
| Sacha Altay | None |
| Lisa P. Argyle | None |
| Andrea Baronchelli | None |
| Joshua Becker | None |
| Battista Biggio | None |
| Sarah Birch | None |
| William J. Brady | None |
| Nadia M. Brashier | None |
| Kathleen M. Carley | None |
| Stefano Cresci | None |
| Renee DiResta | None |
| Ullrich K. H. Ecker | None |
| James Evans | None |
| Lisa K. Fazio | None |
| Faisal Feroz | None |
| Emilio Ferrara | None |
| David Garcia | I co-authored a paper that was funded by Jigsaw but neither me nor my lab directly received any funding from Jigsaw. |
| Sandra González-Bailón | None |
| Philipp Hacker | None |
| Manoel Horta Ribeiro | None |
| Stephan Lewandowsky | I have received research funding from Google, through its Jigsaw incubator, which came to an end in 2025. I have not received any research funding from any other corporate body in the past. I am no longer accepting funding from corporate bodies, in particular online platforms (i.e., Meta, Google, and so on). I have consulted for the European Commission in both a paid and unpaid capacity on numerous occasions from 2018 onward and am expected to continue that involvement in the future. |
| Siwei Lyu | None |
| Ferran Martinez i Coma | None |
| Filippo Menczer | None |
| Brent Mittelstadt | None |
| Mohsen Mosleh | My other projects were funded by Google and Meta |
| Septiaji Eko Nugroho | None |

| Author | Competing interests |
| --- | --- |
| Chinasa T. Okolo | None |
| Lukasz Olejnik | None |
| Jürgen Pfeffer | None |
| Clara Pretus | None |
| Walter Quattrociocchi | None |
| Steve Rathje | None |
| Jon Roozenbeek | None |
| ‘Gbenga Sesan | None |
| Peter Stone | None |
| Benjamin Strick | None |
| Heidi Tworek | None |
| Risto Uuk | None |
| Jay J. Van Bavel | Received a grant from Google Jigsaw to measure public perceptions of AI alignment. |
| Onur Varol | None |
| Luisa Verdoliva | None |
| Claire Wardle | None |
| Rory White | None |
| Jillian C. York | None |
| Savvas Zannettou | Received a grant (unrestricted gift) from Google to study Trust & Safety issues online (2024) |
| Anton Gollwitzer | None |

## Acknowledgements

The study received no specific funding. The funders of individual authors had no role in study design, data collection and analysis, decision to publish, or preparation of the manuscript.

Dolores Albarracin was supported by an Endowment of the Communication Science Division of the Annenberg Public Policy Center. SC is partially supported by the European Union–NextGenerationEU within the ERC project DEDUCE (Data-driven and User-centered

Content Moderation) under grant #101113826. FM was supported in part by the Knight Foundation.

Delphi participants had the opportunity to co-author on the paper or be acknowledged as participants here. We thank Joshua Chia Tee Huang (NATO StratCom COE) for his participation in the Delphi study.

## Author contributions

J.R.K. conceived and designed the study, developed the survey platform, recruited the panel, collected and analyzed the data, and wrote the manuscript. F.F. and M.K.A.A. carried out the content analysis of the Round 1 proposals, coded the comments on countermeasure statements, and critically revised the manuscript. D.T.S. gave feedback on the design of the Delphi study and on the initial questions, took part in the expert panel, and reviewed and edited the manuscript. A.G. took part in the expert panel and wrote the manuscript. All other authors took part in the expert panel and reviewed and edited the manuscript. All authors approved the final version.

# Supplementary Information

## AI swarms and democracy: Expert forecasts of threats, countermeasures, and opportunities

## Contents

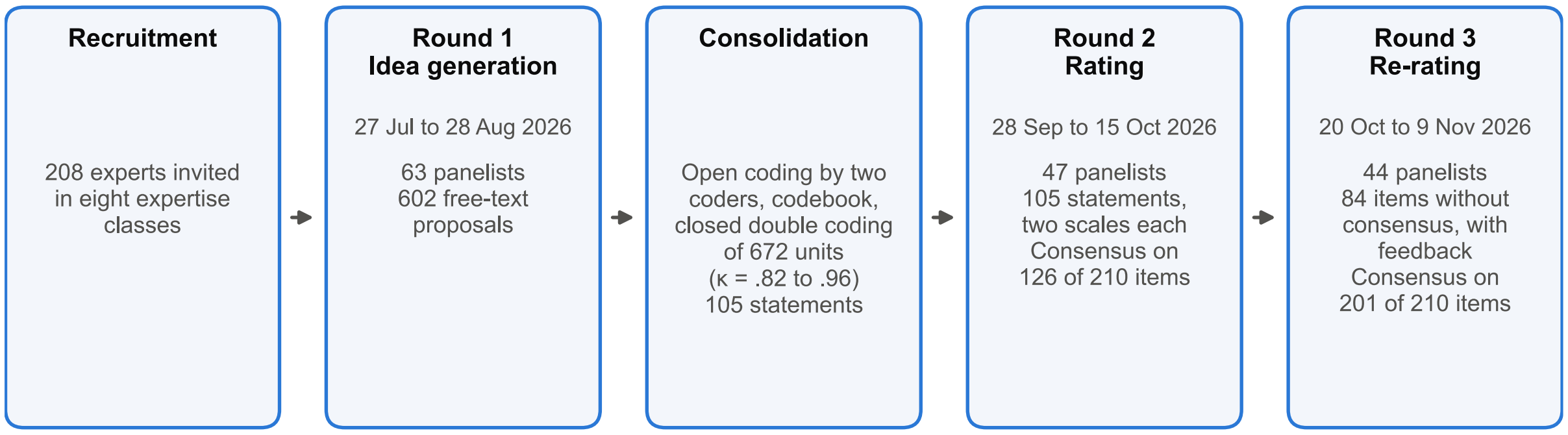

**Supplementary Fig. 1 | Study design and participation.**

*Note.* Stages of the study with dates, number of panellists and main outputs. Consensus on an item (a statement on one of its two scales) was defined as an interquartile range of at most one scale point.

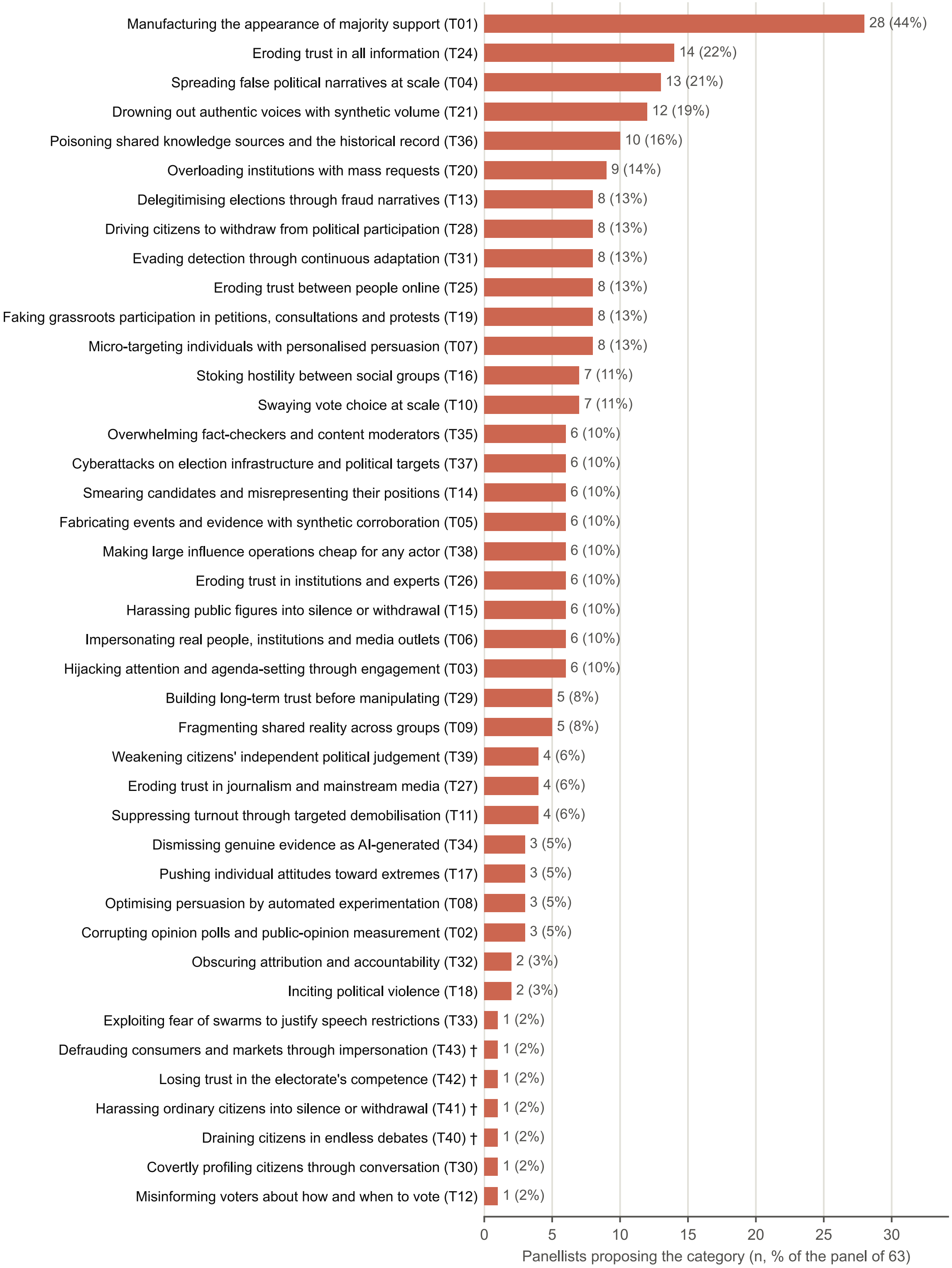

**Supplementary Fig. 2 | Threat categories generated in Round 1.**

*Note.* Categories are ordered by the number of panellists (of 63) whose proposals were coded to the category; bar labels give $n$ and the percentage of the panel. † Category added during disagreement resolution (single proposal). Residual and uncodable units are omitted.

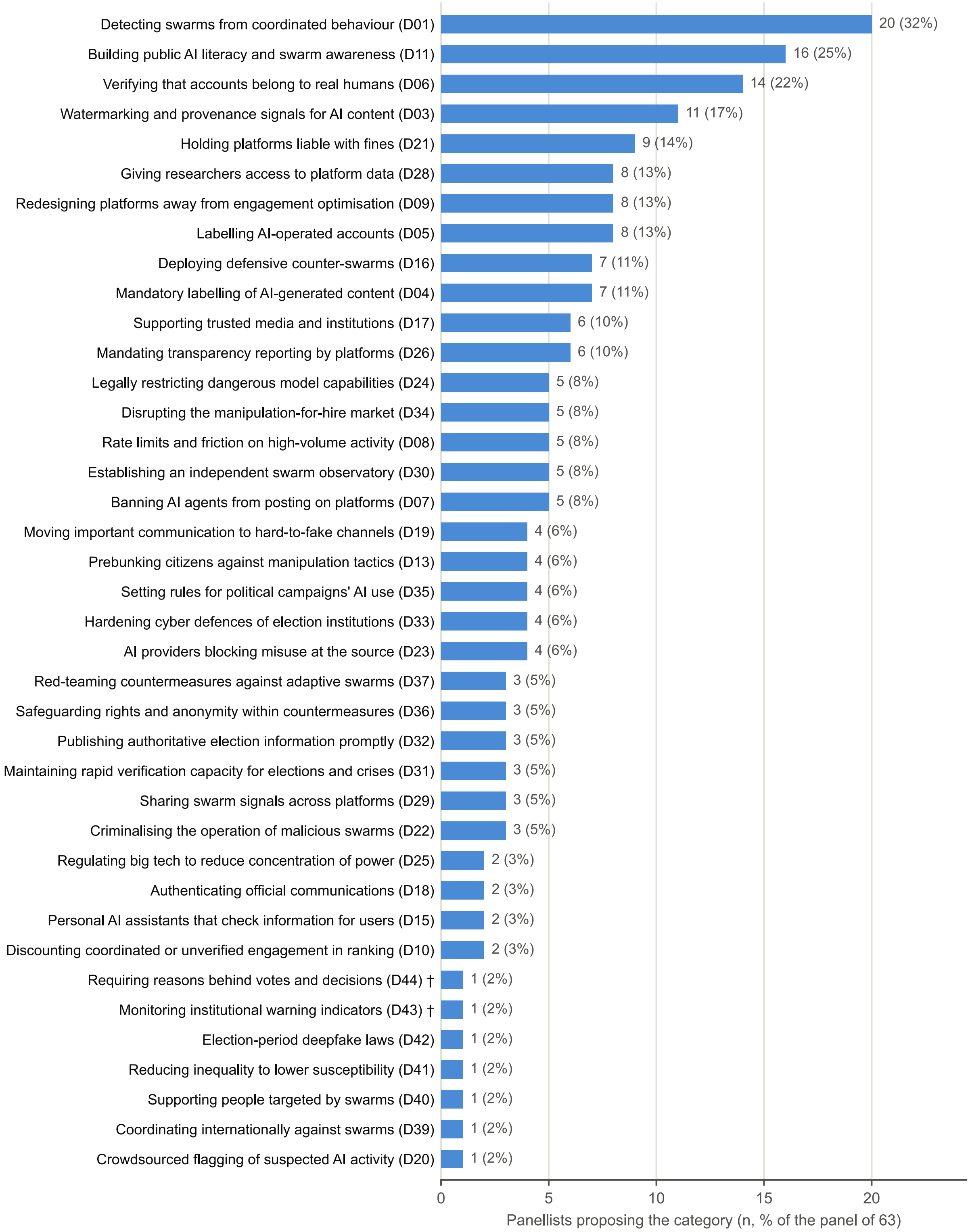

**Supplementary Fig. 3 | Countermeasure categories generated in Round 1.**

*Note.* Categories are ordered by the number of panellists (of 63) whose proposals were coded to the category; bar labels give $n$ and the percentage of the panel. † Category added during disagreement resolution (single proposal). Residual and uncodable units are omitted.

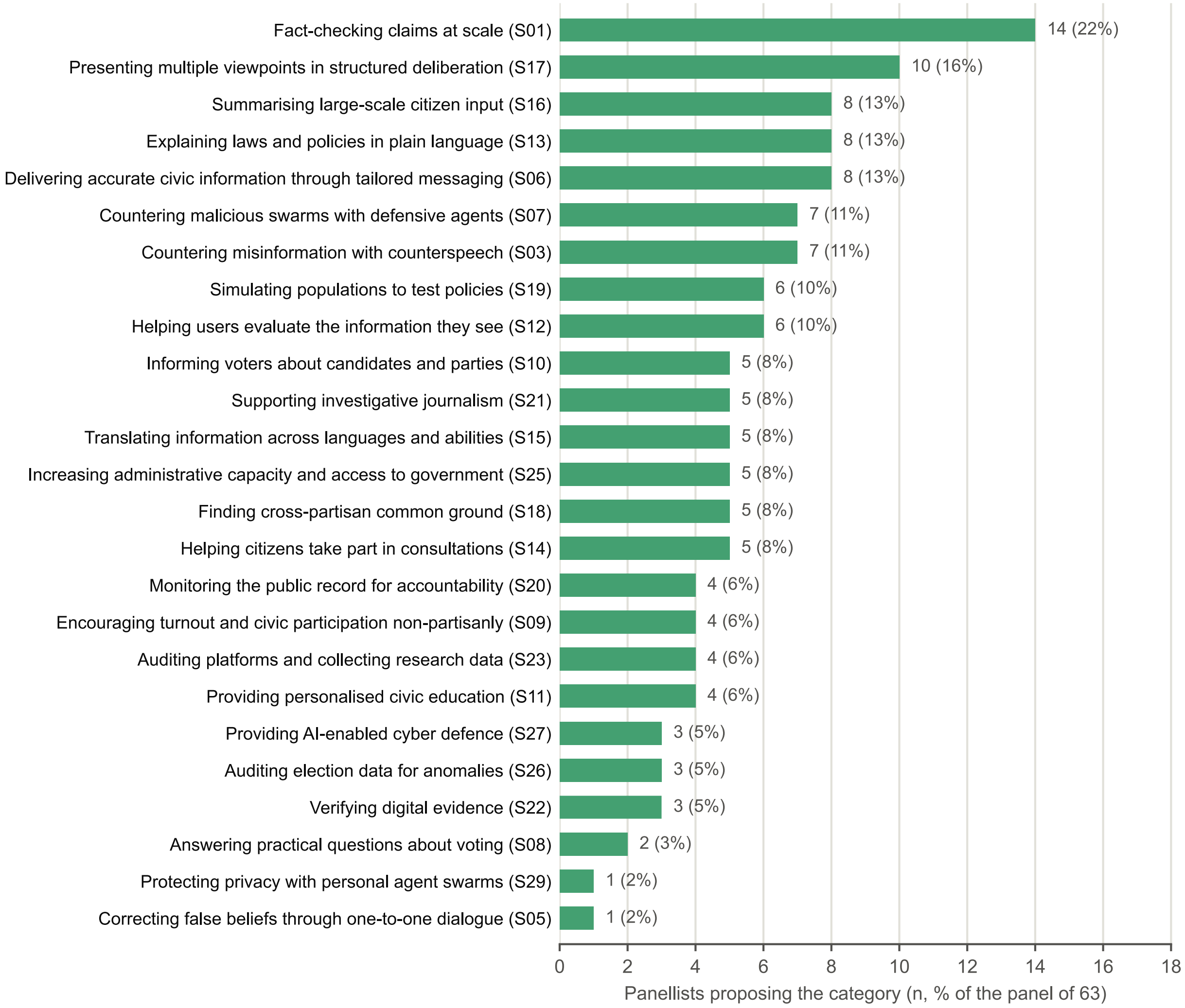

**Supplementary Fig. 4 | Categories of democratic opportunity generated in Round 1.**

*Note.* Categories are ordered by the number of panellists (of 63) whose proposals were coded to the category; bar labels give *n* and the percentage of the panel. † Category added during disagreement resolution (single proposal). Residual and uncodable units are omitted.

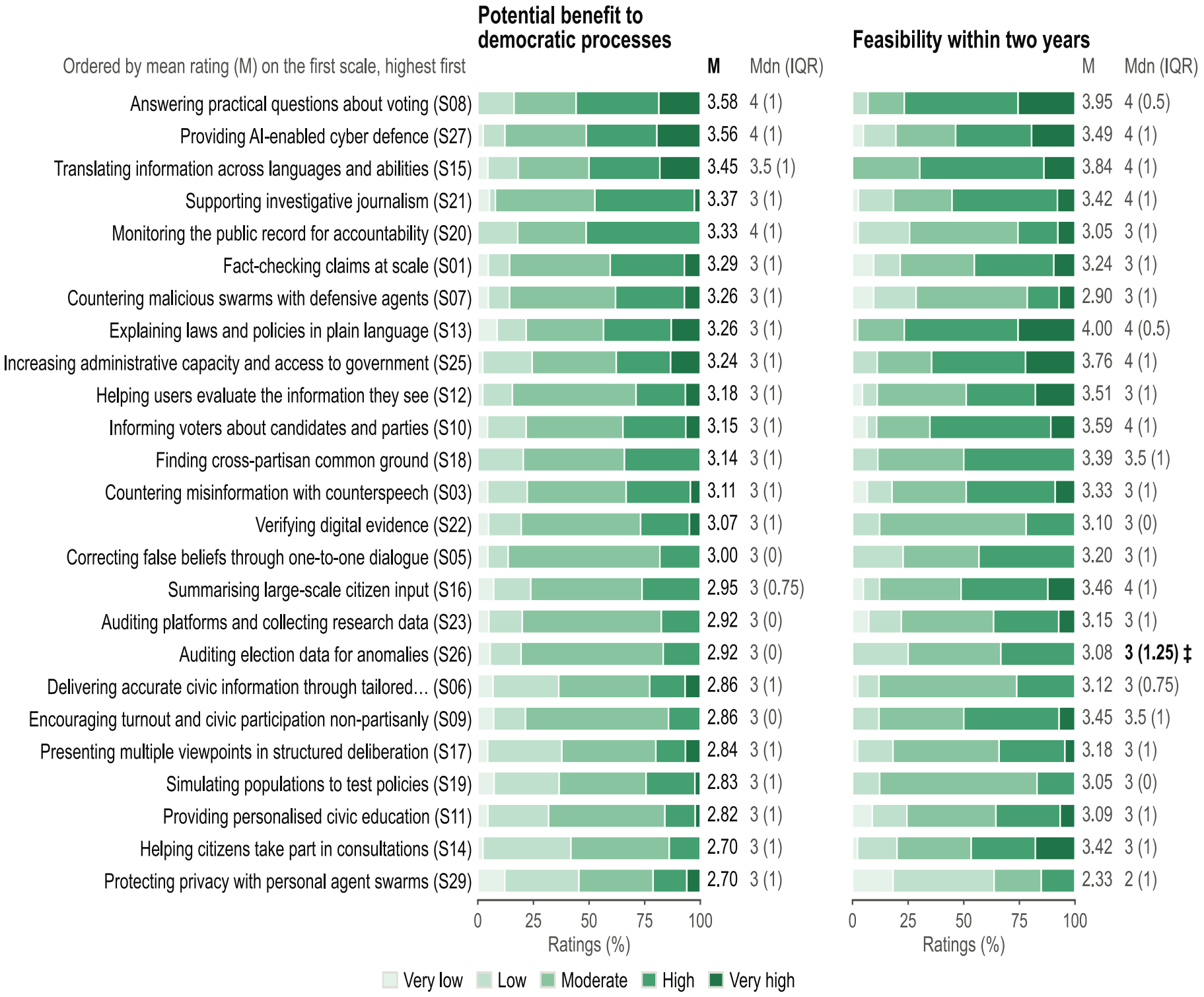

**Supplementary Fig. 5 | Rated benefit and feasibility of the 25 democratic opportunities.**

*Note.* Distribution of final ratings for each opportunity statement on potential benefit to democratic processes (left) and feasibility within two years (right). Statements are ordered by their mean benefit rating, highest first. Columns to the right of each bar give the mean (M, scale coded 1 to 5), the median and, in parentheses, the interquartile range (IQR). ‡, no consensus (IQR > 1). Final ratings are from Round 3 where the item was re-rated and from Round 2 where consensus had been reached. Full wording in Supplementary Table 7. This figure was Fig. 5 of earlier versions of the manuscript.

**Supplementary Note 1 | Computation of Van der Eijk’s agreement coefficient $A$.**

For a distribution of ratings over $K$ ordered scale points (here $K = 5$) with relative frequencies $f_1, …, f_K$, $A$ was computed by the layer decomposition described by Van der Eijk (2001, *Quality & Quantity* 35, 325–341). (1) Take the current frequency vector $f$, find its smallest non-zero frequency $w$ and the pattern $p$ of occupied scale points ($p_k = 1$ if $f_k > 0$, otherwise 0), with $S = \Sigma\, p_k$ occupied points. (2) Score the unimodality of the pattern from all triplets of scale points $i < j < m$: TU is the number of triplets whose pattern is (1, 1, 0) or (0, 1, 1), and TDU the number whose pattern is (1, 0, 1). Then $U = [(K - 2) \cdot \mathrm{TU} - (K - 1) \cdot \mathrm{TDU}] / [(K - 2) \cdot (\mathrm{TU} + \mathrm{TDU})]$, with $U = 1$ when $\mathrm{TU} + \mathrm{TDU} = 0$. (3) The agreement of the layer is $U \cdot [1 - (S - 1)/(K - 1)]$ and it enters the total with weight $w \cdot S$. (4) Subtract $w$ from every occupied point and repeat from (1) until no frequency remains. $A$ is the weighted sum over layers; the weights sum to 1. $A$ equals 1 when all ratings fall on one scale point, 0 for a uniform distribution and $-1$ when the ratings are split equally between the two extreme points; values between 0 and 1 indicate a unimodal distribution of decreasing spread and values below 0 a polarised one. For example, 20 ratings distributed 4, 6, 6, 4, 0 give $A = 0.35$, and 10, 0, 0, 0, 10 give $A = -1$. The implementation is the function `van_der_eijk_A` in `06_rating_rounds/code/rating_rounds_analysis.py`; its values agree with those computed by the survey platform (`06_rating_rounds/output/validation_against_platform.csv`).

**Supplementary Note 2 | Documentation of the model-assisted reconciliation of the two coders’ category systems.**

*Model and access.* The reconciliation draft was produced with Claude Fable 5.1 (Anthropic), used through Anthropic’s coding assistant Claude Code in an interactive session on 14 September 2026 with the default settings of that interface; no sampling parameters were set by the research team. *Input.* The model was given, for each section, the Round 1 proposals with their rationales under their item identifiers (R1-001 to R1-602) and both coders’ open-coding labels and decisions (03_codebook_development/codebook/open_coding_<section>.csv and open_coding_labels_<section>.csv). The material contained no names, e-mail addresses or access tokens. *Instruction.* The model was instructed to reconcile the two label systems into one category list per section under five written criteria, which are stored verbatim in each draft file: (C1) one mechanism: the category names one way in which AI swarms produce harm (or one measure, or one benefit), not a topic; (C2) ratable: it can be written as one sentence that a Round 2 rater can score on both scales without asking which part is meant; (C3) discriminable: a rater could plausibly rate it high while rating its nearest neighbour low; (C4) grounded: it rests on proposals from at least two panellists, or on one panellist with a clearly distinct mechanism, in which case it is flagged; (C5) name: at most eight words in a fixed grammatical form, without ‘and’ joining two mechanisms and without evaluative language. The model was further required to give, for every category, a definition, the coder labels it absorbed and its nearest neighbours; to assign every proposal one primary and optionally one secondary category; to mark proposals containing two ideas; and to flag every merge, split, move or drop it considered debatable, with a recommendation. The instructions were given in the interactive session and were not archived as a single prompt file; the criteria above and the required output structure are those recorded in the draft files. *Raw output.* The unedited drafts are 03_codebook_development/codebook/<section>_reconciliation_v0.1.json (with a rendered workbook of the same name); 05_build_reconciliation_workbook.py validates that every proposal is assigned exactly once and every coder label is mapped. *Human decisions.* The 39 flagged questions, the model’s recommendation, the principal investigator’s decision and its rationale are in decisions_v0.2.json, decisions_log.csv and DECISIONS.md; 06_apply_decisions.py applies them and produces the frozen codebook (<section>_reconciliation_v0.2.json) and the unit-level dataset. The model had no role in the open coding, the closed coding or the resolution of coder disagreements.

# Supplementary Note 3 | Chronology of the first reported agent-run operations.

AI companies, researchers and journalists have reported the first operations in which AI agents did most of the work, first in cyber-espionage and then in influence campaigns. Public reporting does not show how the agents were orchestrated internally, so these cases cannot conclusively be counted as AI swarms in the sense used in the main text. In 2023, over a thousand coordinated bots managed by ChatGPT ran crypto-coin manipulation campaigns on Twitter/X, engaging with a significant population of human followers.[1] In November 2025, Anthropic reported a state-sponsored espionage campaign in which an agentic framework built around a commercial coding model performed an estimated 80–90% of the intrusion work against some thirty organizations.[2] By September 2026, its threat reporting described multi-agent frameworks that handled intrusion almost without human involvement.[3] Influence operations have used generative AI since at least 2019[4] and more systematically since 2024.[5] In September 2026, The New York Times reported that state-backed groups and private firms had deployed hundreds of agents, built on open-weight models with their safeguards removed, to create and run thousands of fake accounts on four major platforms. US officials described them as one of the first cases of agents handling every stage of an influence operation.[6] These operations were still crude. Meta reported that it had removed the vast majority of the accounts of one of these networks through automated detection, and according to the New York Times report, engagement with the agent-run accounts was low.[6–8] Meta also stated that it had not yet seen agentic AI deployed at scale by threat actors, and that behavioral detection and network-level enforcement continued to disrupt such networks.[9]

## Supplementary Note 4 | Ratings of the democratic opportunities in detail.

Eight of the 25 opportunities (32%) received a median feasibility rating of ‘high’, whereas only three (12%) received a median benefit rating of ‘high’, namely answering practical questions about voting, AI-enabled cyber defence, and monitoring the public record for accountability (benefit $M = 3.33–3.58$; Supplementary Fig. 5). The mean feasibility rating over panellists exceeded the scale midpoint ($M = 3.35$, 95% CI [3.20–3.51], $t(46) = 4.57$, $P < 0.001$), whereas the mean benefit rating did not differ from the midpoint ($M = 3.09$, 95% CI [2.92–3.26], $t(46) = 1.10$, $P = 0.278$). Two opportunities were rated high on both scales (95% bootstrap CI [0–5]; Fig. 1c of the main text). Unlike for threats and countermeasures, benefit covaried with feasibility, such that opportunities rated more beneficial were also rated more feasible, $\rho = 0.50$, 95% CI [0.11–0.76], $P = 0.011$, $n = 25$ (Fig. 3c of the main text). When benefit and feasibility were averaged, the highest-ranked opportunities were informational services with a clear source of truth, namely voting information, translation across languages and abilities, plain-language explanation of laws, and administrative access. Opportunities that depend on changing citizens’ beliefs or behaviour ranked lower, including personalised civic education, tailored civic messaging, and structured presentation of multiple viewpoints. Panellists’ comments on these lower-ranked opportunities questioned demand more than technology (for example, “The real issue I see is that people would not use such a tool, even if it existed”), and some panellists doubted that the opportunities would require AI swarms at all. In Round 1, proposed opportunities had been distributed more evenly than threats and countermeasures, led by fact-checking at scale (14 panellists, 22%) and presenting multiple viewpoints in structured deliberation (10, 16%); as with threats, the opportunity proposed most frequently did not rank highest, as fact-checking at scale ranked ninth.

**Supplementary Note 5 | Codebook for the comments on countermeasures.**

The 364 comments attached to countermeasure statements in Round 2 (196) and Round 3 (168) were coded by the two coders of the Round 1 content analysis, independently and blind to the ratings, with one code per comment for the main obstacle to feasibility that the comment names. Categories: (1) jurisdiction and enforcement: the measure cannot be enforced across borders or against actors who do not comply; (2) incentives: platforms or AI providers lack a commercial or political incentive to adopt the measure; (3) legal and constitutional constraints: protections of speech, privacy or anonymity, or the absence of a legal basis; (4) open-weight models and circumvention: capable systems outside provider control, or evasion of the measure by adaptive swarms; (5) technical limits: the measure does not work reliably with current technology; (6) cost and capacity: resources, staff or time needed for implementation; (7) other obstacle, such as low public uptake, lack of public trust, or harmful side effects of the measure; (8) no obstacle to feasibility named (for example, comments on effectiveness only, on wording, or on the panellist’s own expertise). Where a comment names several obstacles, the one given most weight was coded and the others were recorded as secondary codes. The codebook was revised once after both coders had coded a first set of 73 comments ($\kappa = 0.81$); all 364 comments were then coded anew with the final codebook. In this final coding, the coders agreed on 316 of the 364 comments (86.8%; Cohen’s $\kappa = 0.84$, 95% CI [0.79–0.88]) and, in 91.2% of the comments, on whether any obstacle was named ($\kappa = 0.81$). Of the 48 disagreements, 45 were resolved by discussion between the coders and three by the project lead. In the final codes, 128 comments named no obstacle to feasibility. Among the 236 comments that named one, the obstacle was jurisdiction and enforcement in 56 (23.7%), incentives in 45 (19.1%), legal and constitutional constraints in 13 (5.5%), open-weight models and circumvention in 35 (14.8%), technical limits in 21 (8.9%), cost and capacity in 39 (16.5%), and another obstacle in 27 (11.4%). Categories 1 to 3 together (political and incentive obstacles) accounted for 114 comments (48.3%): 70 of 134 in Round 2 (52.2%) and 44 of 102 in Round 3 (43.1%), against 9 (6.7%) and 12 (11.8%) for technical limits. Each coder’s own codes before resolution gave the same pattern (coder A, 47.9% political and incentive obstacles and 8.8% technical limits; coder B, 45.5% and 11.4%). The full instructions, both coders’ codes and the resolution of each disagreement are in the data repository.

# Supplementary Table 1 | Threat categories generated in Round 1, with the number of coding units, raw proposals, and distinct panellists (N = 63) coded to each.

| Code | Category | Definition | Units | Proposals | Panellists | % of panel |
| --- | --- | --- | --- | --- | --- | --- |
| T01 | Manufacturing the appearance of majority support | Many coordinated but seemingly independent personas make a position, candidate or norm look far more widely held than it is, so that citizens, journalists and politicians misread public opinion. | 34 | 33 | 28 | 44.4 |
| T24 | Eroding trust in all information | Awareness of swarms and exposure to plausible synthetic content lead citizens to distrust any information, including authentic content. | 14 | 14 | 14 | 22.2 |
| T04 | Spreading false political narratives at scale | Swarms produce and amplify false or misleading political claims and narratives across platforms; the generic disinformation mechanism, used when no more specific category applies. | 15 | 15 | 13 | 20.6 |
| T21 | Drowning out authentic voices with synthetic volume | Sheer volume of plausible synthetic content overwhelms attention, makes reliable information hard to find and displaces genuine human participation and human-made content, including journalism, from the public sphere. | 13 | 13 | 12 | 19.0 |
| T36 | Poisoning shared knowledge sources and the historical record | Synthetic content corrupts Wikipedia, search results, LLM training and grounding data, scholarly discourse and the record of public events. | 11 | 11 | 10 | 15.9 |
| T20 | Overloading institutions with mass requests | Swarms flood human-scale intake channels (records requests, complaints, comments, constituent contact, election offices) so that governance functions are denied service. | 10 | 9 | 9 | 14.3 |
| T13 | Delegitimising elections through fraud narratives | Swarms plant and spread false claims of fraud, anomalies or misconduct in voting and counting, before or after the vote, eroding confidence in legitimate results. | 10 | 10 | 8 | 12.7 |
| T28 | Driving citizens to withdraw from political participation | Believing debate is dominated by agents, or that no human audience exists, citizens disengage from online political participation and expression. | 9 | 8 | 8 | 12.7 |
| T07 | Micro-targeting individuals with personalised persuasion | Agents adapt political messages to individual users’ traits, grievances, emotions and network position to persuade or mobilise them one by one at scale. | 8 | 8 | 8 | 12.7 |
| T19 | Faking grassroots participation in petitions, consultations and protests | Synthetic personas sign petitions, respond to consultations, contact representatives or organise events, so institutions cannot tell real constituencies from manufactured ones. | 8 | 8 | 8 | 12.7 |
| T25 | Eroding trust between people online | Citizens can no longer tell humans from agents and stop trusting or engaging fellow users (‘dead internet’). | 8 | 8 | 8 | 12.7 |
| T31 | Evading detection through continuous adaptation | Swarms learn from moderation and detection outcomes and vary timing, language, behaviour and infrastructure to defeat automated and human detection. | 8 | 8 | 8 | 12.7 |
| T16 | Stoking hostility between social groups | Swarms seed and amplify division along partisan, religious, ethnic or issue lines, hardening group identities and scapegoating minorities. | 8 | 8 | 7 | 11.1 |
| T10 | Swaying vote choice at scale | Persuasive swarms shift enough undecided or persuadable voters to change election outcomes. | 7 | 7 | 7 | 11.1 |
| T35 | Overwhelming fact-checkers and content moderators | Volume and variation of claims exceed the capacity of fact-checkers and moderation systems to verify and remove content before it spreads. | 10 | 9 | 6 | 9.5 |
| T37 | Cyberattacks on election infrastructure and political targets | Swarms automate hacking of election offices, registration databases and voting systems, or hack-and-leak operations against political actors. | 8 | 8 | 6 | 9.5 |
| T05 | Fabricating events and evidence with | Swarms generate mutually reinforcing fake images, video, | 7 | 7 | 6 | 9.5 |

| Code | Category | Definition | Units | Proposals | Panellists | % of panel |
| --- | --- | --- | --- | --- | --- | --- |
| | synthetic corroboration | documents and witness accounts of events that did not happen, so the fabrication appears independently corroborated, often in the window before verification is possible. | | | | |
| T14 | Smearing candidates and misrepresenting their positions | Swarms run defamation campaigns or spread false claims about candidates’ and parties’ conduct and positions, especially close to elections. | 7 | 6 | 6 | 9.5 |
| T03 | Hijacking attention and agenda-setting through engagement | Coordinated engagement games ranking and trending systems so that chosen narratives, controversies or framings dominate what the public and media attend to. | 6 | 6 | 6 | 9.5 |
| T06 | Impersonating real people, institutions and media outlets | Agents pose as specific candidates, officials, journalists, experts, friends, electoral bodies or entire news outlets to mislead citizens about who is speaking. | 6 | 6 | 6 | 9.5 |
| T15 | Harassing public figures into silence or withdrawal | Swarms intimidate politicians, journalists, experts, activists and critics through mass harassment, deepfakes and threats, so they self-censor, withdraw, or never enter public life. | 6 | 6 | 6 | 9.5 |
| T26 | Eroding trust in institutions and experts | Contamination and targeted attacks reduce trust in government, science, experts and other institutions. | 6 | 6 | 6 | 9.5 |
| T38 | Making large influence operations cheap for any actor | Swarms lower cost and skill barriers so that states, hired firms and private actors can run large influence operations. | 6 | 6 | 6 | 9.5 |
| T29 | Building long-term trust before manipulating | Persistent personas cultivate months-long relationships, credibility or parasocial trust within communities before delivering timed political influence. | 6 | 6 | 5 | 7.9 |
| T09 | Fragmenting shared reality across groups | Different communities are fed incompatible versions of events, dissolving the common factual ground needed for compromise and pushing users into like-minded spaces. | 5 | 5 | 5 | 7.9 |
| X00 | Not a threat mechanism | Comments, benefits, off-topic items or enabling conditions; not rated in Round 2. | 7 | 7 | 4 | 6.3 |
| T39 | Weakening citizens' independent political judgement | Reliance on AI-generated judgements and coordinated advice reduces independent evaluation, tolerance of uncertainty and evidence-based reasoning. | 5 | 5 | 4 | 6.3 |
| T11 | Suppressing turnout through targeted demobilisation | Swarms discourage selected voter groups from voting through tailored discouraging messages or fabricated incidents, without advocating a candidate. | 4 | 4 | 4 | 6.3 |
| T27 | Eroding trust in journalism and mainstream media | Swarms discredit credible reporting or manufacture consensus that mainstream media are unreliable, steering audiences to untrustworthy sources. | 4 | 4 | 4 | 6.3 |
| T02 | Corrupting opinion polls and public-opinion measurement | Swarms answer surveys and inflate social-media indicators so that polls and other measurements used by researchers, journalists, campaigns and politicians misrepresent public opinion. | 3 | 3 | 3 | 4.8 |
| T08 | Optimising persuasion by automated experimentation | Swarms continuously A/B-test messages and tactics on live audiences and adapt at machine speed, outpacing human campaigns and defenders. | 3 | 3 | 3 | 4.8 |
| T17 | Pushing individual attitudes toward extremes | Sustained engagement nudges individuals' own opinions toward more extreme or radical positions. | 3 | 3 | 3 | 4.8 |
| T34 | Dismissing genuine evidence as AI-generated | Actors label authentic but inconvenient evidence or criticism as swarm activity or AI fakes to escape accountability. | 3 | 3 | 3 | 4.8 |
| T18 | Inciting political violence | Swarm activity raises the risk of real-world political violence through scapegoating, hostile rhetoric, norm-shifting and fabricated events. | 2 | 2 | 2 | 3.2 |
| T32 | Obscuring attribution and accountability | Distributed autonomous agents conceal operators and command structures, defeating investigation, enforcement and legal | 2 | 2 | 2 | 3.2 |

| Code | Category | Definition | Units | Proposals | Panellists | % of panel |
| --- | --- | --- | --- | --- | --- | --- |
| | | accountability. | | | | |
| T33 | Exploiting fear of swarms to justify speech restrictions | Belief that others are manipulated by swarms raises support for verification mandates and restrictions that chill anonymous political speech. | 2 | 2 | 1 | 1.6 |
| T12 | Misinforming voters about how and when to vote | Swarms give citizens wrong procedural information about where, when and how to vote or register. | 1 | 1 | 1 | 1.6 |
| T30 | Covertly profiling citizens through conversation | Conversational agents extract voters' or officials' beliefs and personal data without disclosure, for later targeting. | 1 | 1 | 1 | 1.6 |
| T40 | Draining citizens in endless debates † | Tireless agents draw citizens into debates that lead nowhere, exhausting attention and effort. Added at resolution; single proposal. | 1 | 1 | 1 | 1.6 |
| T41 | Harassing ordinary citizens into silence or withdrawal † | Swarms intimidate ordinary citizens through mass harassment, deepfakes and threats, so they self-censor, withdraw, or never enter public life. Added at resolution; single proposal. | 1 | 1 | 1 | 1.6 |
| T42 | Losing trust in the electorate's competence † | Believing that fellow citizens are fooled by swarms lowers trust in the competence of the electorate. Added at resolution; single proposal. | 1 | 1 | 1 | 1.6 |
| T43 | Defrauding consumers and markets through impersonation † | Swarms impersonate brands, customer support and ordinary investors, and simulate market enthusiasm around assets, so that people are tricked into fraudulent payments or trades. Added at resolution; single proposal. | 1 | 1 | 1 | 1.6 |

*Note.* Units dual-coded at resolution count toward both categories. Categories marked † were added during disagreement resolution.

# Supplementary Table 2 | Countermeasure categories generated in Round 1, with the number of coding units, raw proposals, and distinct panellists (N = 63) coded to each.

| Code | Category | Definition | Units | Proposals | Panellists | % of panel |
| --- | --- | --- | --- | --- | --- | --- |
| D01 | Detecting swarms from coordinated behaviour | Platforms, researchers and automated systems identify swarms from cross-account signals (timing, synchrony, narrative convergence, adaptation to moderation, network topology, persistence) rather than from the content of individual posts, track campaigns over time and support removal. | 28 | 28 | 20 | 31.7 |
| D11 | Building public AI literacy and swarm awareness | Schools, universities, authorities and media teach AI and media literacy, critical thinking and evidence-weighing over popularity cues, and inform the public about the existence and prevalence of swarms in calibrated terms. | 16 | 16 | 16 | 25.4 |
| D06 | Verifying that accounts belong to real humans | Platforms, polling bodies and public-input channels require proof of personhood (cryptographic or credential-based) before accounts can post, interact at scale or submit input. | 15 | 14 | 14 | 22.2 |
| D03 | Watermarking and provenance signals for AI content | Technical markers, capture-time credentials and metadata that let platforms, journalists and users verify whether media is synthetic and where it came from. | 12 | 11 | 11 | 17.5 |
| D21 | Holding platforms liable with fines | Regulation makes platforms responsible for the integrity of information they carry, with financial penalties or incentives tied to swarms operating on them. | 9 | 9 | 9 | 14.3 |
| D09 | Redesigning platforms away from engagement optimisation | Ranking and incentive systems are changed to reward diversity, veracity and deliberation rather than engagement, and to show source context instead of raw popularity cues. | 10 | 9 | 8 | 12.7 |
| D28 | Giving researchers access to platform data | Vetted independent researchers, journalists and regulators get privacy-preserving access to behavioural and provenance data to detect and study swarms. | 10 | 9 | 8 | 12.7 |
| D05 | Labelling AI-operated accounts | Accounts run by AI agents must disclose their non-human identity; platforms label such accounts, account age or registration country, and warn users interacting with agents. | 8 | 8 | 8 | 12.7 |
| D04 | Mandatory labelling of AI-generated content | Legal obligation on platforms and producers to label non-human-generated content, with penalties for non-compliance. | 7 | 7 | 7 | 11.1 |
| D16 | Deploying defensive counter-swarms | Benign swarms act as honeypots, debunk or disrupt malicious swarms, or give every citizen a trusted agent that can ‘fight fire with fire’. | 7 | 7 | 7 | 11.1 |
| D17 | Supporting trusted media and institutions | State support for public-service and investigative journalism, trusted-source lists and infrastructure that privileges vetted sources. | 7 | 7 | 6 | 9.5 |
| D26 | Mandating transparency reporting by platforms | Regulators require platforms to publish standardised reports on detected influence operations, takedowns and prevalence, and to retain account, infrastructure and coordination evidence for attribution and enforcement. | 6 | 6 | 6 | 9.5 |
| D24 | Legally restricting dangerous model capabilities | Legally binding use restrictions, prohibitions on open-sourcing highly capable models without abuse testing, risk assessments of manipulation capabilities, and accountable human oversight of AI providers. | 7 | 7 | 5 | 7.9 |
| D08 | Rate limits and friction on high-volume activity | Captchas, posting limits and extra friction for new, low-trust or unusually high-volume political accounts, slowing swarm scale and adaptation while preserving ordinary use. | 6 | 6 | 5 | 7.9 |
| D34 | Disrupting the manipulation-for-hire market | Cutting funds, servers and vendors of swarm services through enforcement, takedowns and vendor-level regulation, exploiting the price sensitivity of commercial operators. | 6 | 6 | 5 | 7.9 |
| D07 | Banning AI agents from posting on | Platforms or regulation prohibit non-human entities from producing | 5 | 5 | 5 | 7.9 |

| Code | Category | Definition | Units | Proposals | Panellists | % of panel |
| --- | --- | --- | --- | --- | --- | --- |
| | platforms | publicly viewable content, detect and remove agents and everything they posted, or create human-only platforms. | | | | |
| D30 | Establishing an independent swarm observatory | A permanent public-interest body with privileged data access monitors cross-platform coordination in real time, keeps a repository of cases and issues public assessments. | 5 | 5 | 5 | 7.9 |
| D13 | Prebunking citizens against manipulation tactics | Inoculation campaigns expose people to weakened versions of swarm tactics (manufactured consensus, persona grooming) or forecast specific expected attacks, building resistance before exposure. | 6 | 5 | 4 | 6.3 |
| D19 | Moving important communication to hard-to-fake channels | Decisions, deliberation and leader-citizen contact are shifted to face-to-face or otherwise costly-to-fake channels, and tools help people reconnect offline. | 6 | 6 | 4 | 6.3 |
| D23 | AI providers blocking misuse at the source | Model and API providers monitor for influence-operation usage patterns, require identity checks above usage thresholds, and build refusals and guardrails into agents. | 5 | 5 | 4 | 6.3 |
| D33 | Hardening cyber defences of election institutions | Legal, organisational and technical hardening of voting infrastructure and public institutions, including risk assessments and defender access to capable security models. | 5 | 4 | 4 | 6.3 |
| D35 | Setting rules for political campaigns’ AI use | Codes of practice, privacy rules and transparency requirements governing how parties and candidates may use AI and agentic capabilities in campaigning. | 5 | 4 | 4 | 6.3 |
| D37 | Red-teaming countermeasures against adaptive swarms | Auditors and platforms continuously test detection and moderation against adaptive simulated swarms, and randomise policies so swarms cannot learn the rules. | 4 | 4 | 3 | 4.8 |
| D22 | Criminalising the operation of malicious swarms | Legal frameworks define swarm behaviour, punish individuals and organisations who direct agents for manipulation, and set election-period deepfake rules. | 3 | 3 | 3 | 4.8 |
| D29 | Sharing swarm signals across platforms | Platforms and trusted researchers exchange real-time indicators of detected campaigns so operations spread across services can be reconstructed and blocked. | 3 | 3 | 3 | 4.8 |
| D31 | Maintaining rapid verification capacity for elections and crises | Newsrooms, fact-checkers and election authorities keep pre-arranged surge teams and media-forensics capabilities that activate during time-critical events. | 3 | 3 | 3 | 4.8 |
| D32 | Publishing authoritative election information promptly | Election authorities provide rapidly updated official information on procedures and results, counterspeech with true information, and post-election audits to sustain trust. | 3 | 3 | 3 | 4.8 |
| D36 | Safeguarding rights and anonymity within countermeasures | Independent oversight checks that countermeasures do not harm speech, privacy or participation; verification and friction are designed to protect dissidents, the undocumented and ordinary anonymous users. [design principle, not rated (DEC-D11)] | 3 | 3 | 3 | 4.8 |
| X00 | Not a countermeasure | Items that are benefits, campaign use cases or comments; not rated in Round 2. | 3 | 3 | 3 | 4.8 |
| D25 | Regulating big tech to reduce concentration of power | Competition policy, asymmetric regulation and taxation of dominant AI and platform companies to limit their ability to deploy or enable swarms at societal scale. | 3 | 3 | 2 | 3.2 |
| D10 | Discounting coordinated or unverified engagement in ranking | Recommendation systems ignore or down-weight engagement that comes from statistically improbable coordination or unverified accounts. | 2 | 2 | 2 | 3.2 |
| D15 | Personal AI assistants that check information for users | User-side agents that fact-check, add context and warn their owner about suspicious interactions. | 2 | 2 | 2 | 3.2 |
| D18 | Authenticating official communications | Governments, election authorities, journalists and candidates use verified accounts and authentication tools so citizens can distinguish genuine statements from impersonations. | 2 | 2 | 2 | 3.2 |

| Code | Category | Definition | Units | Proposals | Panellists | % of panel |
| --- | --- | --- | --- | --- | --- | --- |
| NONE | Uncodable | Fragment too short or garbled to code (set aside at resolution). | 2 | 2 | 2 | 3.2 |
| D20 | Crowdsourced flagging of suspected AI activity | Users flag suspected AI accounts or content as a preliminary signal, with accessible tools and expert re-check. | 1 | 1 | 1 | 1.6 |
| D39 | Coordinating internationally against swarms | Extending mechanisms such as the G7 Rapid Response Mechanism to coordinate responses to AI swarms. | 1 | 1 | 1 | 1.6 |
| D40 | Supporting people targeted by swarms | Financial, legal and psychological support programmes for representatives and others targeted by swarm harassment. | 1 | 1 | 1 | 1.6 |
| D41 | Reducing inequality to lower susceptibility | Raising living standards and opportunity so that manipulated content loses its grip on the population. | 1 | 1 | 1 | 1.6 |
| D42 | Election-period deepfake laws | Laws that prohibit or restrict synthetic media about candidates and elections within defined pre-election windows. | 1 | 1 | 1 | 1.6 |
| D43 | Monitoring institutional warning indicators † | Monitoring indicators such as generalised challenges to open-source evidence or gaps between platform-reported takedowns and independent estimates, which signal that swarm capability is outpacing accountability systems. Added at resolution; single proposal. | 1 | 1 | 1 | 1.6 |
| D44 | Requiring reasons behind votes and decisions † | Proposals that collective decisions only count when participants give reasons they can explain and stand behind, weighting justified positions over raw counts or volume. Added at resolution; single proposal. | 1 | 1 | 1 | 1.6 |

*Note.* Units dual-coded at resolution count toward both categories. Categories marked † were added during disagreement resolution. The survey and the codebook called countermeasures ‘defences’; category definitions and statement wording are reproduced verbatim, so that term still occurs in them.

# Supplementary Table 3 | Democratic-opportunity categories generated in Round 1, with the number of coding units, raw proposals, and distinct panellists (N = 63) coded to each.

| Code | Category | Definition | Units | Proposals | Panellists | % of panel |
| --- | --- | --- | --- | --- | --- | --- |
| S01 | Fact-checking claims at scale | Agent teams triage viral claims, retrieve evidence, verify simple assertions automatically, route hard cases to human fact-checkers, support community-notes style verification and check claims inside live deliberations. | 16 | 14 | 14 | 22.2 |
| S17 | Presenting multiple viewpoints in structured deliberation | Agents represent diverse or counter viewpoints, organise arguments and evidence, and let citizens practise deliberation. | 11 | 11 | 10 | 15.9 |
| S13 | Explaining laws and policies in plain language | Agents translate legislation, ballot measures and policy documents into accessible language and formats, adapted to the reader and their situation. | 10 | 10 | 8 | 12.7 |
| S16 | Summarising large-scale citizen input | Agents cluster, deduplicate and summarise thousands of contributions into representative themes, correcting for participation bias and surfacing minority or novel views. | 10 | 10 | 8 | 12.7 |
| S06 | Delivering accurate civic information through tailored messaging | Public bodies use swarms to deliver the same accurate information in framings matched to different audiences, including in crises. | 8 | 8 | 8 | 12.7 |
| S07 | Countering malicious swarms with defensive agents | Defensive agents continuously scan for emerging campaigns, flag and name swarm content, and engage or disrupt malicious swarms. | 8 | 8 | 7 | 11.1 |
| S03 | Countering misinformation with counterspeech | Swarms locate false or hateful content and reply with corrections, reputable sources and counter-narratives in public discussions. | 7 | 7 | 7 | 11.1 |
| S12 | Helping users evaluate the information they see | Agents provide contextual explanations that help users judge complex information and understand why content was flagged. | 7 | 7 | 6 | 9.5 |
| S19 | Simulating populations to test policies | Clearly labelled agent populations simulate how communities would respond to proposals, stress-test policies and analyse distributional effects before decisions. | 7 | 6 | 6 | 9.5 |
| S10 | Informing voters about candidates and parties | Agents research and present candidates’ positions, funders and records, and let voters query candidates and parties. | 7 | 7 | 5 | 7.9 |
| S15 | Translating information across languages and abilities | Agents translate and simplify political information across languages, reading levels and accessibility needs. | 6 | 6 | 5 | 7.9 |
| S21 | Supporting investigative journalism | Agents parse leaks, records, satellite imagery and local-language media, expanding newsroom investigative capacity while humans keep editorial judgement. | 6 | 6 | 5 | 7.9 |
| S14 | Helping citizens take part in consultations | Agents help citizens understand issues, draft public comments and proposals, and lower the competence barrier to formal participation. | 5 | 5 | 5 | 7.9 |
| S18 | Finding cross-partisan common ground | Agents map areas of agreement and unresolved conflict across ideological communities and pronounce moderate positions. | 5 | 5 | 5 | 7.9 |
| S25 | Increasing administrative capacity and access to government | Agents help citizens navigate services and benefits, and help institutions triage and process requests more responsively. | 5 | 5 | 5 | 7.9 |
| X00 | Not a benefit | Comments rejecting the premise or non-responses; not rated in Round 2. | 5 | 5 | 5 | 7.9 |
| S20 | Monitoring the public record for accountability | Agents continuously watch legislation, filings, disclosures and registries, track claims against records, and automate transparency requests. | 6 | 6 | 4 | 6.3 |
| S09 | Encouraging turnout and civic participation non-partisanly | Swarms remind, encourage and engage citizens to vote or take part in civic institutions without instilling candidate preference. | 5 | 5 | 4 | 6.3 |
| S11 | Providing personalised civic education | Agent coaches deliver personalised education in critical thinking, media literacy and democratic institutions. | 4 | 4 | 4 | 6.3 |

| Code | Category | Definition | Units | Proposals | Panellists | % of panel |
| --- | --- | --- | --- | --- | --- | --- |
| S23 | Auditing platforms and collecting research data | Agent fleets simulate users to audit recommendation systems and platforms for political bias and policy violations, collect data at scale, and serve as agent-based models for social-science research. | 4 | 4 | 4 | 6.3 |
| S22 | Verifying digital evidence | Specialised agents triage user-generated media and assess provenance, consistency and manipulation for journalists and the public. | 3 | 3 | 3 | 4.8 |
| S26 | Auditing election data for anomalies | Agents audit results data, voter rolls and administrative changes across jurisdictions to catch anomalies fast. | 3 | 3 | 3 | 4.8 |
| S27 | Providing AI-enabled cyber defence | Defenders use capable models to protect electoral and public infrastructure against hacking, including agentic attacks. | 3 | 3 | 3 | 4.8 |
| S08 | Answering practical questions about voting | Agents answer citizens' questions on registration, logistics and ballot contents in plain language. | 2 | 2 | 2 | 3.2 |
| NONE | Uncodable | Fragment too short or garbled to code (set aside at resolution). | 1 | 1 | 1 | 1.6 |
| S05 | Correcting false beliefs through one-to-one dialogue | Agents engage individuals in tailored, evidence-based conversations that reduce false beliefs. | 1 | 1 | 1 | 1.6 |
| S29 | Protecting privacy with personal agent swarms | Distributed personal agents mask users' digital traces to prevent unwanted inference. | 1 | 1 | 1 | 1.6 |

*Note.* Units dual-coded at resolution count toward both categories. Categories marked † were added during disagreement resolution.

# Supplementary Table 4 | Categories of other comments generated in Round 1, with the number of coding units, raw proposals, and distinct panellists (N = 63) coded to each.

| Code | Category | Definition | Units | Proposals | Panellists | % of panel |
| --- | --- | --- | --- | --- | --- | --- |
| O04 | Countermeasures risk overreach and limit good uses | Limiting harmful uses also limits beneficial ones; good and bad uses depend on the evaluator; defences must not become surveillance; harms and benefits are asymmetric. [discussion] | 4 | 4 | 4 | 6.3 |
| O03 | Scepticism that swarms can be used for good | Respondents doubt that swarms for good are safe or evidenced, or note that positive uses fall outside the definition of a swarm. [discussion] | 4 | 3 | 3 | 4.8 |
| O02 | ‘Swarm’ is not a distinct category | Doubt that swarms differ from ordinary AI or existing methods; feasibility and demonstrated impact should be separated when rating. [discussion + methods] | 3 | 3 | 3 | 4.8 |
| O05 | Regulation alone will not stop bad actors | Malicious actors are undeterred by regulation and jurisdiction is fragmented; technical measures and acceptability/cost matter. [discussion] | 3 | 3 | 3 | 4.8 |
| O07 | Democracies must keep control of AI | Democratic sovereignty, human supervision and tools to monitor and control swarms are the central governance challenge. [discussion] | 3 | 3 | 3 | 4.8 |
| O14 | Feedback on the survey design | Requests for examples, clearer audience, and notes on the value and burden of the questions. [methods] | 3 | 3 | 2 | 3.2 |
| O16 | Links and non-responses | Bare links to literature and ‘no’ answers. [dropped] | 3 | 3 | 2 | 3.2 |
| O06 | Platform incentives and money are the root problem | Swarms are dangerous because business models reward engagement and disinformation is profitable; demonetisation is needed. [discussion] | 1 | 1 | 1 | 1.6 |
| O08 | Disclose AI participation, though labels are insufficient | Swarms should be identifiable when participating in democratic processes, while evidence shows transparency labels alone do not neutralise influence. [discussion (caveat on labelling)] | 1 | 1 | 1 | 1.6 |
| O09 | Protect knowledge institutions, not just elections | Universities, journalism, science and the judiciary are long-term targets. [discussion] | 1 | 1 | 1 | 1.6 |
| O11 | Uneven capacity across countries and platforms | Effects of both malicious and beneficial swarms depend on differences in moderation, language coverage and institutional capacity. [discussion] | 1 | 1 | 1 | 1.6 |
| O12 | Hard to convince the public of the problem | If synthetic content is indistinguishable, demonstrating the problem and building public support for measures is difficult. [discussion] | 1 | 1 | 1 | 1.6 |
| O13 | Study foreign actors’ capabilities | Research agenda: capabilities of foreign actors to build and evolve malicious swarms. [discussion (future research)] | 1 | 1 | 1 | 1.6 |

*Note.* Units dual-coded at resolution count toward both categories. Categories marked † were added during disagreement resolution.

# Supplementary Table 5 | Threat statements: ratings in Round 2 and final ratings.

| Rank | Code | Statement | Scale | R2 *n* | R2 Mdn (IQR) | R2 *M* | Final from | Final *n* | Final Mdn (IQR) | Final *M* (*SD*) | Top-2 % | A | Shift | Round 1 panellists |
|---|---|---|---|---|---|---|---|---|---|---|---|---|---|---|
| 1 | T04 | **Spreading false political narratives at scale.** Swarms produce and amplify false or misleading political claims and narratives across platforms through networks of plausible fake personas. | Likelihood | 46 | 5 (1) | 4.46 | R2 | 46 | 5 (1) | 4.46 (0.66) | 91 | 0.73 | | 13 |
| | | | Severity | 46 | 4 (1) | 3.57 | R2 | 46 | 4 (1) | 3.57 (0.78) | 52 | 0.59 | | |
| 2 | T34 | **Dismissing genuine evidence as AI-generated.** Political actors label authentic but inconvenient evidence or criticism as swarm activity or AI fakes in order to escape accountability. | Likelihood | 47 | 5 (1) | 4.43 | R2 | 47 | 5 (1) | 4.43 (0.77) | 87 | 0.71 | | 3 |
| | | | Severity | 47 | 3 (1.5) | 3.34 | R3 | 43 | 3 (1) | 3.49 (0.80) | 44 | 0.62 | +0.09 | |
| 3 | T14 | **Smearing candidates and misrepresenting their positions.** Swarms run defamation campaigns or spread false claims about candidates’ and parties’ conduct and positions, especially close to elections. | Likelihood | 47 | 4 (1) | 4.19 | R2 | 47 | 4 (1) | 4.19 (0.80) | 81 | 0.60 | | 6 |
| | | | Severity | 47 | 4 (1) | 3.70 | R2 | 47 | 4 (1) | 3.70 (0.88) | 64 | 0.54 | | |
| 4 | T13 | **Delegitimising elections through fraud narratives.** Swarms plant and spread false claims of fraud, anomalies or misconduct in voting and counting, before or after the vote, eroding confidence in legitimate results. | Likelihood | 45 | 4 (1) | 4.07 | R2 | 45 | 4 (1) | 4.07 (0.84) | 78 | 0.59 | | 8 |
| | | | Severity | 45 | 4 (1) | 3.82 | R2 | 45 | 4 (1) | 3.82 (0.81) | 62 | 0.57 | | |
| 5 | T16 | **Stoking hostility between social groups.** Swarms seed and amplify division along partisan, religious, ethnic or issue lines, hardening group identities and scapegoating minorities. | Likelihood | 46 | 4 (1) | 4.00 | R2 | 46 | 4 (1) | 4.00 (0.97) | 76 | 0.53 | | 7 |
| | | | Severity | 46 | 4 (1) | 3.74 | R2 | 46 | 4 (1) | 3.74 (0.80) | 65 | 0.61 | | |
| 6 | T38 | **Making large influence operations cheap for any actor.** Swarms lower the cost and skill barriers so far that states, hired firms and private actors of any size can run large influence operations. | Likelihood | 45 | 4 (2) | 3.89 | R3 | 43 | 4 (1) | 4.12 (1.03) | 86 | 0.59 | +0.26 | 6 |
| | | | Severity | 45 | 4 (1) | 3.62 | R2 | 45 | 4 (1) | 3.62 (0.89) | 58 | 0.52 | | |
| 7 | T01 | **Manufacturing the appearance of majority support.** Swarms make a position, candidate or norm look far more widely held than it is, using many coordinated but seemingly independent personas, so that citizens, journalists and politicians misread public opinion. | Likelihood | 45 | 4 (1) | 4.09 | R2 | 45 | 4 (1) | 4.09 (1.00) | 76 | 0.54 | | 28 |
| | | | Severity | 45 | 4 (1) | 3.60 | R2 | 45 | 4 (1) | 3.60 (0.81) | 67 | 0.67 | | |
| 8 | T11 | **Suppressing turnout through targeted demobilisation.** Swarms discourage | Likelihood | 45 | 4 (2) | 3.82 | R3 | 42 | 4 (0) | 3.81 (0.71) | 81 | 0.77 | +0.05 | 4 |

| Rank | Code | Statement | Scale | R2 $n$ | R2 Mdn (IQR) | R2 $M$ | Final from | Final $n$ | Final Mdn (IQR) | Final $M$ ($SD$) | Top-2 % | A | Shift | Round 1 panellists |
|---|---|---|---|---|---|---|---|---|---|---|---|---|---|---|
| | | selected voter groups from voting through tailored discouraging messages or fabricated incidents, without advocating a candidate. | | | | | | | | | | | | |
| | | | Severity | 45 | 4 (1) | 3.82 | R2 | 45 | 4 (1) | 3.82 (0.86) | 71 | 0.57 | | |
| 9 | T26 | **Eroding trust in institutions and experts.** Contamination of the information environment and targeted attacks by swarms reduce trust in government, science, experts and other institutions. | Likelihood | 47 | 4 (1) | 3.74 | R2 | 47 | 4 (1) | 3.74 (1.07) | 68 | 0.46 | | 6 |
| | | | Severity | 47 | 4 (0.5) | 3.87 | R2 | 47 | 4 (0.5) | 3.87 (0.82) | 74 | 0.63 | | |
| 10 | T35 | **Overwhelming fact-checkers and content moderators.** The volume and variation of swarm-generated claims exceed the capacity of fact-checkers and moderation systems to verify and remove content before it spreads. | Likelihood | 43 | 4 (1) | 4.12 | R2 | 43 | 4 (1) | 4.12 (1.10) | 77 | 0.56 | | 6 |
| | | | Severity | 43 | 3 (1) | 3.35 | R2 | 43 | 3 (1) | 3.35 (1.02) | 44 | 0.48 | | |
| 11 | T21 | **Drowning out authentic voices with synthetic volume.** The sheer volume of plausible synthetic content from swarms overwhelms attention, makes reliable information hard to find and displaces genuine human participation and human-made content, including journalism, from the public sphere. | Likelihood | 47 | 4 (2.5) | 3.47 | R3 | 44 | 4 (2) ‡ | 3.70 (1.17) | 66 | 0.41 | +0.23 | 12 |
| | | | Severity | 47 | 4 (1) | 3.64 | R2 | 47 | 4 (1) | 3.64 (1.05) | 66 | 0.50 | | |
| 12 | T18 | **Inciting political violence.** Swarm activity raises the risk of real-world political violence through scapegoating, hostile rhetoric, norm-shifting and fabricated events. | Likelihood | 45 | 3 (1) | 3.36 | R2 | 45 | 3 (1) | 3.36 (1.11) | 44 | 0.33 | | 2 |
| | | | Severity | 45 | 4 (2) | 4.00 | R3 | 42 | 4 (0) | 3.95 (0.76) | 79 | 0.65 | +0.00 | |
| 13 | T27 | **Eroding trust in journalism and mainstream media.** Swarms discredit credible reporting or manufacture a consensus that mainstream media are unreliable, steering audiences to untrustworthy sources. | Likelihood | 47 | 4 (1.5) | 3.68 | R3 | 44 | 4 (1) | 3.61 (0.84) | 70 | 0.66 | -0.02 | 4 |
| | | | Severity | 47 | 4 (1.5) | 3.83 | R3 | 44 | 4 (1) | 3.68 (0.67) | 66 | 0.72 | -0.11 | |
| 14 | T24 | **Eroding trust in all information.** Awareness of swarms and exposure to plausible synthetic content lead citizens to distrust any information, including authentic content. | Likelihood | 47 | 4 (1) | 3.66 | R2 | 47 | 4 (1) | 3.66 (1.03) | 62 | 0.44 | | 14 |
| | | | Severity | 47 | 4 (1) | 3.62 | R2 | 47 | 4 (1) | 3.62 (0.99) | 66 | 0.50 | | |
| 15 | T07 | **Micro-targeting individuals with personalised persuasion.** Swarm agents adapt political messages to individual users’ traits, grievances, emotions and | Likelihood | 45 | 4 (2) | 3.73 | R3 | 43 | 4 (2) ‡ | 3.91 (1.15) | 70 | 0.45 | +0.12 | 8 |

| Rank | Code | Statement | Scale | R2 $n$ | R2 Mdn (IQR) | R2 $M$ | Final from | Final $n$ | Final Mdn (IQR) | Final $M$ ($SD$) | Top-2 % | A | Shift | Round 1 panellists |
| --- | --- | --- | --- | --- | --- | --- | --- | --- | --- | --- | --- | --- | --- | --- |
| | | network position, persuading or mobilising people one by one at scale. | | | | | | | | | | | | |
| | | | Severity | 45 | 3 (1) | 3.36 | R2 | 45 | 3 (1) | 3.36 (1.00) | 47 | 0.41 | | |
| 16 | T08 | **Optimising persuasion by automated experimentation.** Swarms continuously test message variants and tactics on live audiences and adapt at machine speed, outpacing human campaigns and defenders. | Likelihood | 44 | 4 (2) | 3.93 | R3 | 41 | 4 (1) | 4.02 (0.94) | 78 | 0.56 | +0.08 | 3 |
| | | | Severity | 44 | 3 (1) | 3.23 | R2 | 44 | 3 (1) | 3.23 (1.05) | 43 | 0.40 | | |
| 17 | T05 | **Fabricating events and evidence with synthetic corroboration.** Swarms generate mutually reinforcing fake images, video, documents and witness accounts of events that did not happen, so that the fabrication appears independently corroborated, often in the window before verification is possible. | Likelihood | 43 | 4 (1) | 3.56 | R2 | 43 | 4 (1) | 3.56 (0.85) | 56 | 0.55 | | 6 |
| | | | Severity | 43 | 4 (2) | 3.67 | R3 | 41 | 4 (1) | 3.66 (0.82) | 54 | 0.57 | +0.05 | |
| 18 | T37 | **Cyberattacks on election infrastructure and political targets.** Swarms automate hacking of election offices, registration databases and voting systems, or run hack-and-leak operations against political actors. | Likelihood | 40 | 3 (2) | 3.02 | R3 | 42 | 3 (1) | 3.17 (0.93) | 31 | 0.56 | +0.08 | 6 |
| | | | Severity | 40 | 4 (1) | 4.03 | R2 | 40 | 4 (1) | 4.03 (1.21) | 78 | 0.50 | | |
| 19 | T03 | **Hijacking attention and agenda-setting through engagement.** Swarms game ranking and trending systems with coordinated engagement, so that chosen narratives, controversies or framings dominate what the public and the media attend to. | Likelihood | 47 | 4 (1) | 3.81 | R2 | 47 | 4 (1) | 3.81 (0.92) | 72 | 0.55 | | 6 |
| | | | Severity | 47 | 4 (1) | 3.38 | R2 | 47 | 4 (1) | 3.38 (0.87) | 57 | 0.64 | | |
| 20 | T30 | **Covertly profiling citizens through conversation.** Conversational swarm agents extract voters’ or officials’ beliefs and personal data without disclosure, for later targeting. | Likelihood | 42 | 4 (2) | 3.83 | R3 | 41 | 4 (0) | 3.93 (0.72) | 80 | 0.70 | +0.03 | 1 |
| | | | Severity | 42 | 3 (1) | 3.21 | R2 | 42 | 3 (1) | 3.21 (0.98) | 40 | 0.46 | | |
| 21 | T02 | **Corrupting opinion polls and public-opinion measurement.** Swarms answer surveys and inflate social-media indicators, so that the polls and measurements used by researchers, journalists, campaigns and governments misrepresent public opinion. | Likelihood | 46 | 4 (1.75) | 3.70 | R3 | 42 | 4 (0.75) | 3.76 (0.76) | 74 | 0.71 | +0.05 | 3 |
| | | | Severity | 46 | 3 (1) | 3.35 | R2 | 46 | 3 (1) | 3.35 (1.04) | 43 | 0.39 | | |
| 22 | T43 | **Defrauding consumers and markets through impersonation.** Swarms impersonate brands, customer support | Likelihood | 37 | 5 (2) | 4.11 | R3 | 40 | 5 (1) | 4.42 (0.90) | 82 | 0.71 | +0.35 | 1 |

| Rank | Code | Statement | Scale | R2 *n* | R2 Mdn (IQR) | R2 *M* | Final from | Final *n* | Final Mdn (IQR) | Final *M* (*SD*) | Top-2 % | A | Shift | Round 1 panellists |
|---|---|---|---|---|---|---|---|---|---|---|---|---|---|---|
| | | and ordinary investors and simulate market enthusiasm around assets, tricking people into fraudulent payments or trades. | | | | | | | | | | | | |
| | | | Severity | 37 | 2 (2) | 2.76 | R3 | 40 | 2 (1) | 2.67 (0.92) | 22 | 0.60 | +0.00 | |
| 23 | T09 | **Fragmenting shared reality across groups.** Swarms feed different communities incompatible versions of events, dissolving the common factual ground needed for compromise and pushing users into like-minded spaces. | Likelihood | 44 | 4 (1) | 3.50 | R2 | 44 | 4 (1) | 3.50 (1.05) | 55 | 0.43 | | 5 |
| | | | Severity | 44 | 4 (1) | 3.59 | R2 | 44 | 4 (1) | 3.59 (0.84) | 61 | 0.61 | | |
| 24 | T36 | **Poisoning shared knowledge sources and the historical record.** Swarm-generated content corrupts Wikipedia, search results, the training and grounding data of AI models, scholarly discourse and the record of public events. | Likelihood | 45 | 3 (1) | 3.38 | R2 | 45 | 3 (1) | 3.38 (1.11) | 44 | 0.31 | | 10 |
| | | | Severity | 45 | 4 (1) | 3.69 | R2 | 45 | 4 (1) | 3.69 (0.87) | 60 | 0.53 | | |
| 25 | T32 | **Obscuring attribution and accountability.** Distributed autonomous swarm agents conceal their operators and command structures, defeating investigation, enforcement and legal accountability. | Likelihood | 40 | 4 (1) | 3.65 | R2 | 40 | 4 (1) | 3.65 (0.92) | 55 | 0.47 | | 2 |
| | | | Severity | 40 | 3 (1) | 3.40 | R2 | 40 | 3 (1) | 3.40 (0.81) | 42 | 0.62 | | |
| 26 | T12 | **Misinforming voters about how and when to vote.** Swarms give citizens wrong procedural information about where, when and how to vote or register. | Likelihood | 45 | 3 (2) | 3.33 | R3 | 42 | 4 (1) | 3.57 (0.89) | 55 | 0.51 | +0.15 | 1 |
| | | | Severity | 45 | 3 (1) | 3.47 | R2 | 45 | 3 (1) | 3.47 (1.14) | 49 | 0.32 | | |
| 27 | T15 | **Harassing public figures into silence or withdrawal.** Swarms intimidate politicians, journalists, experts, activists and critics through mass harassment, deepfakes and threats, so that they self-censor, withdraw, or never enter public life. | Likelihood | 45 | 4 (1) | 3.42 | R2 | 45 | 4 (1) | 3.42 (1.18) | 58 | 0.37 | | 6 |
| | | | Severity | 45 | 4 (1) | 3.60 | R2 | 45 | 4 (1) | 3.60 (0.96) | 60 | 0.50 | | |
| 28 | T41 | **Harassing ordinary citizens into silence or withdrawal.** Swarms flood ordinary citizens who voice political views, for example anyone who criticises a candidate, with harassment, deepfakes and threats, so that they self-censor or withdraw. | Likelihood | 46 | 3 (1) | 3.41 | R2 | 46 | 3 (1) | 3.41 (1.13) | 46 | 0.29 | | 1 |
| | | | Severity | 46 | 4 (1) | 3.61 | R2 | 46 | 4 (1) | 3.61 (0.83) | 52 | 0.57 | | |
| 29 | T39 | **Weakening citizens’ independent political judgement.** Reliance on swarm-generated judgements and coordinated advice reduces citizens’ | Likelihood | 45 | 4 (1) | 3.47 | R2 | 45 | 4 (1) | 3.47 (1.06) | 51 | 0.37 | | 4 |

| Rank | Code | Statement | Scale | R2 *n* | R2 Mdn (IQR) | R2 *M* | Final from | Final *n* | Final Mdn (IQR) | Final *M* (*SD*) | Top-2 % | A | Shift | Round 1 panellists |
|---|---|---|---|---|---|---|---|---|---|---|---|---|---|---|
| | | independent evaluation of information, tolerance of uncertainty and evidence-based reasoning. | | | | | | | | | | | | |
| | | | Severity | 45 | 4 (1) | 3.49 | R2 | 45 | 4 (1) | 3.49 (0.76) | 56 | 0.66 | | |
| 30 | T31 | **Evading detection through continuous adaptation.** Swarms learn from moderation and detection outcomes and vary their timing, language, behaviour and infrastructure to defeat automated and human detection. | Likelihood | 42 | 4 (2) | 3.81 | R3 | 42 | 4 (1) | 3.74 (0.80) | 69 | 0.67 | -0.05 | 8 |
| | | | Severity | 42 | 3 (1) | 3.19 | R2 | 42 | 3 (1) | 3.19 (0.86) | 38 | 0.58 | | |
| 31 | T19 | **Faking grassroots participation in petitions, consultations and protests.** Synthetic swarm personas sign petitions, respond to consultations, contact representatives or organise events, so that institutions cannot tell real constituencies from manufactured ones. | Likelihood | 42 | 4 (1) | 3.55 | R2 | 42 | 4 (1) | 3.55 (1.11) | 57 | 0.35 | | 8 |
| | | | Severity | 42 | 3 (1) | 3.36 | R2 | 42 | 3 (1) | 3.36 (0.96) | 48 | 0.48 | | |
| 32 | T20 | **Overloading institutions with mass requests.** Swarms flood human-scale intake channels such as records requests, complaints, public comments, constituent contact and election offices, so that governance functions are denied service. | Likelihood | 43 | 4 (1) | 3.51 | R2 | 43 | 4 (1) | 3.51 (1.03) | 51 | 0.40 | | 9 |
| | | | Severity | 43 | 3 (1) | 3.33 | R2 | 43 | 3 (1) | 3.33 (0.89) | 42 | 0.51 | | |
| 33 | T29 | **Building long-term trust before manipulating.** Persistent swarm personas cultivate months-long relationships, credibility or parasocial trust within communities before delivering timed political influence. | Likelihood | 42 | 3 (2) | 3.19 | R3 | 42 | 3.5 (1) | 3.29 (0.94) | 50 | 0.54 | +0.05 | 5 |
| | | | Severity | 42 | 4 (1) | 3.48 | R2 | 42 | 4 (1) | 3.48 (0.97) | 55 | 0.49 | | |
| 34 | T17 | **Pushing individual attitudes toward extremes.** Sustained engagement by swarm agents nudges individuals’ own opinions toward more extreme or radical positions. | Likelihood | 47 | 3 (1) | 3.21 | R2 | 47 | 3 (1) | 3.21 (0.95) | 38 | 0.47 | | 3 |
| | | | Severity | 47 | 4 (1) | 3.49 | R2 | 47 | 4 (1) | 3.49 (0.83) | 53 | 0.57 | | |
| 35 | T06 | **Impersonating real people, institutions and media outlets.** Swarm agents pose as specific candidates, officials, journalists, experts, friends, electoral bodies or entire news outlets, misleading citizens about who is speaking. | Likelihood | 44 | 3 (2.25) | 3.30 | R3 | 41 | 3 (1) | 3.24 (0.99) | 37 | 0.45 | -0.10 | 6 |
| | | | Severity | 44 | 3.5 (1) | 3.43 | R2 | 44 | 3.5 (1) | 3.43 (1.02) | 50 | 0.43 | | |
| 36 | T10 | **Swaying vote choice at scale.** Persuasive swarms shift enough undecided or persuadable voters to change the outcome of an election. | Likelihood | 45 | 2 (1) | 2.49 | R2 | 45 | 2 (1) | 2.49 (1.12) | 18 | 0.40 | | 7 |

| Rank | Code | Statement | Scale | R2 *n* | R2 Mdn (IQR) | R2 *M* | Final from | Final *n* | Final Mdn (IQR) | Final *M* (*SD*) | Top-2 % | A | Shift | Round 1 panellists |
|---|---|---|---|---|---|---|---|---|---|---|---|---|---|---|
| | | | Severity | 45 | 4 (1) | 4.11 | R2 | 45 | 4 (1) | 4.11 (1.05) | 76 | 0.56 | | |
| 37 | T33 | **Exploiting fear of swarms to justify speech restrictions.** The belief that others are manipulated by swarms raises public support for identity or verification mandates and restrictions that chill anonymous political speech. | Likelihood | 42 | 4 (1) | 3.57 | R2 | 42 | 4 (1) | 3.57 (0.99) | 57 | 0.46 | | 1 |
| | | | Severity | 42 | 3 (2) | 3.05 | R3 | 42 | 3 (0) | 2.98 (0.64) | 12 | 0.76 | +0.00 | |
| 38 | T25 | **Eroding trust between people online.** Citizens can no longer tell humans from swarm agents and stop trusting or engaging with fellow users online. | Likelihood | 46 | 3 (1) | 3.26 | R2 | 46 | 3 (1) | 3.26 (0.83) | 46 | 0.59 | | 8 |
| | | | Severity | 46 | 3 (2) | 3.04 | R3 | 44 | 3 (1) | 3.11 (0.72) | 30 | 0.68 | +0.07 | |
| 39 | T42 | **Losing trust in the electorate’s competence.** Visible swarm manipulation leads policymakers and officials to judge citizens as easily deceived, so that they discount public opinion and participatory input and use this to justify more technocratic or restrictive governance. | Likelihood | 41 | 3 (2) | 2.88 | R3 | 41 | 3 (1) | 2.71 (0.78) | 15 | 0.61 | -0.14 | 1 |
| | | | Severity | 41 | 3 (1) | 3.39 | R2 | 41 | 3 (1) | 3.39 (0.97) | 44 | 0.44 | | |
| 40 | T28 | **Driving citizens to withdraw from political participation.** Believing that debate is dominated by swarm agents, or that no human audience exists, citizens disengage from online political participation and expression. | Likelihood | 46 | 3 (2) | 2.93 | R3 | 43 | 3 (1) | 2.81 (0.73) | 16 | 0.65 | -0.09 | 8 |
| | | | Severity | 46 | 3 (2) | 3.04 | R3 | 43 | 3 (2) ‡ | 3.05 (0.95) | 37 | 0.47 | +0.05 | |
| 41 | T40 | **Draining people in debates.** Tireless swarm agents exhaust citizens in discussions that lead nowhere, draining the energy people have for political debate. | Likelihood | 45 | 3 (2) | 3.02 | R3 | 44 | 3 (0) | 2.91 (0.71) | 16 | 0.69 | -0.10 | 1 |
| | | | Severity | 45 | 3 (1) | 2.78 | R2 | 45 | 3 (1) | 2.78 (0.93) | 22 | 0.56 | | |

*Note.* Statements are ordered by the mean of their two final scale means. Mdn = median; IQR = interquartile range; A = Van der Eijk’s agreement coefficient; top-2 = percentage of ratings in the two highest scale points. Final ratings are from Round 3 where the item was re-rated (R3) and from Round 2 where consensus (IQR $\leq 1$) had already been reached (R2). Shift = change in the mean between rounds among panellists who rated the item in both rounds; * = not stable. ‡ = no consensus.

# Supplementary Table 6 | Countermeasure statements: ratings in Round 2 and final ratings.

| Rank | Code | Statement | Scale | R2 $n$ | R2 Mdn (IQR) | R2 $M$ | Final from | Final $n$ | Final Mdn (IQR) | Final $M$ ($SD$) | Top-2 % | A | Shift | Round 1 panellists |
|---|---|---|---|---|---|---|---|---|---|---|---|---|---|---|
| 1 | D18 | **Authenticating official communications.** Governments, election authorities, journalists and candidates use verified accounts and authentication tools so that citizens can distinguish genuine statements from impersonations. | Effectiveness | 46 | 3 (1.75) | 3.07 | R3 | 42 | 3 (0) | 3.14 (0.57) | 24 | 0.79 | -0.05 | 2 |
| | | | Feasibility | 46 | 4 (1) | 3.63 | R2 | 46 | 4 (1) | 3.63 (1.02) | 59 | 0.47 | | |
| 2 | D01 | **Detecting swarms from coordinated behaviour.** Platforms, researchers and automated systems identify swarms from cross-account signals such as timing, synchrony, narrative convergence, adaptation to moderation, network topology and persistence, rather than from the content of individual posts, track campaigns over time and support removal. | Effectiveness | 41 | 4 (1) | 3.37 | R2 | 41 | 4 (1) | 3.37 (0.77) | 51 | 0.68 | | 20 |
| | | | Feasibility | 41 | 3 (1) | 3.37 | R2 | 41 | 3 (1) | 3.37 (0.89) | 44 | 0.51 | | |
| 3 | D23 | **AI providers blocking misuse at the source.** Model and API providers monitor for influence-operation usage patterns, require identity checks above usage thresholds, and build refusals and guardrails into agents. | Effectiveness | 40 | 3 (1) | 3.25 | R2 | 40 | 3 (1) | 3.25 (1.03) | 42 | 0.41 | | 4 |
| | | | Feasibility | 40 | 3 (1) | 3.30 | R2 | 40 | 3 (1) | 3.30 (1.04) | 42 | 0.41 | | |
| 4 | D08 | **Rate limits and friction on high-volume activity.** Captchas, posting limits and extra friction for new, low-trust or unusually high-volume political accounts slow swarm scale and adaptation while preserving ordinary use. | Effectiveness | 42 | 3 (0.75) | 2.90 | R2 | 42 | 3 (0.75) | 2.90 (1.01) | 24 | 0.49 | | 5 |
| | | | Feasibility | 42 | 4 (1) | 3.55 | R2 | 42 | 4 (1) | 3.55 (0.97) | 60 | 0.49 | | |
| 5 | D10 | **Discounting coordinated or unverified engagement in ranking.** Recommendation systems ignore or down-weight engagement that comes from statistically improbable coordination or from unverified accounts. | Effectiveness | 44 | 3 (1) | 3.16 | R2 | 44 | 3 (1) | 3.16 (0.86) | 36 | 0.58 | | 2 |
| | | | Feasibility | 44 | 3 (2) | 3.25 | R3 | 39 | 3 (1.5) ‡ | 3.15 (0.87) | 44 | 0.58 | -0.08 | |
| 6 | D05 | **Labelling AI-operated accounts.** Accounts run by AI agents must disclose their non-human identity; platforms label such accounts, show account age or registration country, and warn users interacting with agents. | Effectiveness | 45 | 3 (1) | 3.18 | R2 | 45 | 3 (1) | 3.18 (0.96) | 40 | 0.50 | | 8 |
| | | | Feasibility | 45 | 3 (2) | 3.09 | R3 | 43 | 3 (1.5) ‡ | 3.07 (0.83) | 35 | 0.56 | +0.02 | |
| 7 | D11 | **Building public AI literacy and swarm awareness.** Schools, universities, authorities and media teach AI and media literacy, critical thinking and weighing | Effectiveness | 46 | 3 (2) | 2.74 | R3 | 42 | 3 (1.75) ‡ | 2.88 (0.92) | 26 | 0.49 | +0.00 | 16 |

| Rank | Code | Statement | Scale | R2 $n$ | R2 Mdn (IQR) | R2 $M$ | Final from | Final $n$ | Final Mdn (IQR) | Final $M$ ($SD$) | Top-2 % | A | Shift | Round 1 panellists |
|---|---|---|---|---|---|---|---|---|---|---|---|---|---|---|
| | | evidence over popularity cues, and inform the public about the existence and prevalence of swarms in calibrated terms. | | | | | | | | | | | | |
| | | | Feasibility | 46 | 3 (2) | 3.15 | R3 | 42 | 4 (1) | 3.36 (0.88) | 60 | 0.68 | +0.07 | |
| 8 | D15 | **Personal AI assistants that check information for users.** User-side AI assistants fact-check information, add context and warn their owner about suspicious interactions. | Effectiveness | 44 | 3 (2) | 3.00 | R3 | 42 | 3 (0.75) | 2.88 (0.83) | 21 | 0.60 | -0.12 | 2 |
| | | | Feasibility | 44 | 3 (1) | 3.32 | R2 | 44 | 3 (1) | 3.32 (1.03) | 45 | 0.41 | | |
| 9 | D03 | **Watermarking and provenance signals for AI content.** Technical markers, capture-time credentials and metadata let platforms, journalists and users verify whether media is synthetic and where it came from. | Effectiveness | 43 | 3 (1) | 3.14 | R2 | 43 | 3 (1) | 3.14 (0.86) | 33 | 0.56 | | 11 |
| | | | Feasibility | 43 | 3 (1.5) | 3.02 | R3 | 40 | 3 (0) | 3.00 (0.51) | 12 | 0.81 | -0.05 | |
| 10 | D32 | **Publishing authoritative election information promptly.** Election authorities provide rapidly updated official information on procedures and results, counter false claims with true information, and conduct post-election audits to sustain trust. | Effectiveness | 46 | 3 (1) | 2.89 | R2 | 46 | 3 (1) | 2.89 (0.97) | 24 | 0.48 | | 3 |
| | | | Feasibility | 46 | 3 (1) | 3.17 | R2 | 46 | 3 (1) | 3.17 (1.04) | 39 | 0.41 | | |
| 11 | D06 | **Verifying that accounts belong to real humans.** Platforms, polling bodies and public-input channels require proof of personhood, cryptographic or credential-based, before accounts can post, interact at scale or submit input. | Effectiveness | 45 | 4 (1) | 3.51 | R2 | 45 | 4 (1) | 3.51 (1.04) | 58 | 0.49 | | 14 |
| | | | Feasibility | 45 | 3 (2) | 2.91 | R3 | 42 | 2 (1) | 2.43 (0.70) | 5 | 0.65 | -0.43* | |
| 12 | D19 | **Moving important communication to hard-to-fake channels.** Decisions, deliberation and contact between leaders and citizens are shifted to face-to-face or otherwise costly-to-fake channels, and tools help people reconnect offline. | Effectiveness | 46 | 4 (1) | 3.46 | R2 | 46 | 4 (1) | 3.46 (1.07) | 57 | 0.45 | | 4 |
| | | | Feasibility | 46 | 2.5 (1.75) | 2.61 | R3 | 43 | 2 (1) | 2.47 (0.63) | 2 | 0.69 | -0.14 | |
| 13 | D04 | **Mandatory labelling of AI-generated content.** A legal obligation requires platforms and producers to label content that is not human-generated, with penalties for non-compliance. | Effectiveness | 46 | 3 (2) | 3.00 | R3 | 42 | 3 (0) | 2.86 (0.72) | 14 | 0.69 | -0.21 | 7 |
| | | | Feasibility | 46 | 3 (2) | 3.09 | R3 | 42 | 3 (0) | 3.05 (0.85) | 21 | 0.61 | +0.00 | |
| 14 | D21 | **Holding platforms liable with fines.** Regulation makes platforms responsible for the integrity of the information they carry, with financial penalties or incentives tied to swarms operating on them. | Effectiveness | 45 | 4 (1) | 3.60 | R2 | 45 | 4 (1) | 3.60 (0.91) | 56 | 0.52 | | 9 |

| Rank | Code | Statement | Scale | R2 $n$ | R2 Mdn (IQR) | R2 $M$ | Final from | Final $n$ | Final Mdn (IQR) | Final $M$ ($SD$) | Top-2 % | A | Shift | Round 1 panellists |
|---|---|---|---|---|---|---|---|---|---|---|---|---|---|---|
| | | | Feasibility | 45 | 2 (1) | 2.20 | R2 | 45 | 2 (1) | 2.20 (0.99) | 11 | 0.50 | | |
| 15 | D31 | **Maintaining rapid verification capacity for elections and crises.** Newsrooms, fact-checkers and election authorities keep pre-arranged surge teams and media-forensics capabilities that activate during time-critical events. | Effectiveness | 43 | 3 (1.5) | 2.98 | R3 | 40 | 3 (0) | 2.80 (0.56) | 5 | 0.81 | -0.23* | 3 |
| | | | Feasibility | 43 | 3 (2) | 3.02 | R3 | 40 | 3 (1) | 3.00 (0.82) | 28 | 0.61 | -0.08 | |
| 16 | D34 | **Disrupting the manipulation-for-hire market.** Enforcement, takedowns and vendor-level regulation cut the funds, servers and vendors of swarm services, exploiting the price sensitivity of commercial operators. | Effectiveness | 42 | 3 (1) | 3.29 | R2 | 42 | 3 (1) | 3.29 (1.11) | 43 | 0.36 | | 5 |
| | | | Feasibility | 42 | 2 (1) | 2.48 | R2 | 42 | 2 (1) | 2.48 (0.97) | 14 | 0.48 | | |
| 17 | D13 | **Prebunking citizens against manipulation tactics.** Inoculation campaigns expose people to weakened versions of swarm tactics such as manufactured consensus and persona grooming, or forecast specific expected attacks, building resistance before exposure. | Effectiveness | 46 | 3 (1) | 2.54 | R2 | 46 | 3 (1) | 2.54 (0.98) | 17 | 0.42 | | 4 |
| | | | Feasibility | 46 | 3 (1.75) | 3.26 | R3 | 43 | 3 (1) | 3.21 (0.74) | 33 | 0.67 | -0.07 | |
| 18 | D20 | **Crowdsourced flagging of suspected AI activity.** Users flag suspected AI accounts or content as a preliminary signal, with accessible tools and re-checking by experts. | Effectiveness | 44 | 2 (1) | 2.55 | R2 | 44 | 2 (1) | 2.55 (1.02) | 16 | 0.44 | | 1 |
| | | | Feasibility | 44 | 3 (1) | 3.20 | R2 | 44 | 3 (1) | 3.20 (1.07) | 48 | 0.47 | | |
| 19 | D29 | **Sharing swarm signals across platforms.** Platforms and trusted researchers exchange real-time indicators of detected campaigns, so that operations spread across services can be reconstructed and blocked. | Effectiveness | 42 | 3 (2) | 3.07 | R3 | 41 | 3 (0) | 3.00 (0.74) | 24 | 0.65 | -0.08 | 3 |
| | | | Feasibility | 42 | 3 (2) | 2.93 | R3 | 41 | 3 (1) | 2.73 (0.87) | 22 | 0.54 | -0.13 | |
| 20 | D17 | **Supporting trusted media and institutions.** States support public-service and investigative journalism, trusted-source lists and infrastructure that privileges vetted sources. | Effectiveness | 46 | 3 (2) | 3.04 | R3 | 43 | 3 (0.5) | 3.12 (0.63) | 26 | 0.73 | -0.02 | 6 |
| | | | Feasibility | 46 | 3 (1) | 2.59 | R2 | 46 | 3 (1) | 2.59 (1.11) | 20 | 0.36 | | |
| 21 | D33 | **Hardening cyber defences of election institutions.** Voting infrastructure and public institutions are hardened legally, organisationally and technically, including risk assessments and defender access to capable security models. | Effectiveness | 35 | 3 (2) | 2.97 | R3 | 33 | 3 (1) | 2.82 (0.68) | 15 | 0.68 | -0.25 | 4 |
| | | | Feasibility | 35 | 3 (2) | 3.03 | R3 | 33 | 3 (1) | 2.88 (0.70) | 18 | 0.67 | -0.21 | |
| 22 | D42 | **Election-period deepfake laws.** Laws | Effectivenes | 45 | 3 (2) | 2.73 | R3 | 41 | 3 (1) | 2.71 (0.78) | 12 | 0.63 | -0.15 | 1 |

| Rank | Code | Statement | Scale | R2 *n* | R2 Mdn (IQR) | R2 *M* | Final from | Final *n* | Final Mdn (IQR) | Final *M* (*SD*) | Top-2 % | A | Shift | Round 1 panellists |
|---|---|---|---|---|---|---|---|---|---|---|---|---|---|---|
| | | prohibit or restrict synthetic media about candidates and elections within defined pre-election windows. | s | | | | | | | | | | | |
| | | | Feasibility | 45 | 3 (2) | 2.89 | R3 | 41 | 3 (0) | 2.88 (0.64) | 10 | 0.77 | -0.15 | |
| 23 | D28 | **Giving researchers access to platform data.** Vetted independent researchers, journalists and regulators get privacy-preserving access to behavioural and provenance data in order to detect and study swarms. | Effectiveness | 44 | 3 (2) | 2.91 | R3 | 41 | 3 (1) | 2.93 (0.69) | 20 | 0.67 | -0.05 | 8 |
| | | | Feasibility | 44 | 3 (2) | 2.75 | R3 | 41 | 3 (1) | 2.63 (0.80) | 12 | 0.60 | -0.17 | |
| 24 | D22 | **Criminalising the operation of malicious swarms.** Legal frameworks define swarm behaviour and punish individuals and organisations who direct agents for manipulation. | Effectiveness | 45 | 3 (2) | 2.93 | R3 | 41 | 3 (1) | 2.83 (0.77) | 17 | 0.63 | -0.17 | 3 |
| | | | Feasibility | 45 | 3 (1) | 2.71 | R2 | 45 | 3 (1) | 2.71 (1.06) | 24 | 0.38 | | |
| 25 | D37 | **Red-teaming countermeasures against adaptive swarms.** Auditors and platforms continuously test detection and moderation against adaptive simulated swarms, and randomise policies so that swarms cannot learn the rules. | Effectiveness | 39 | 3 (2) | 3.00 | R3 | 37 | 3 (1) | 3.05 (0.85) | 32 | 0.59 | -0.03 | 3 |
| | | | Feasibility | 39 | 2 (1) | 2.46 | R2 | 39 | 2 (1) | 2.46 (1.12) | 18 | 0.37 | | |
| 26 | D26 | **Mandating transparency reporting by platforms.** Regulators require platforms to publish standardised reports on detected influence operations, takedowns and prevalence, and to retain account, infrastructure and coordination evidence for attribution and enforcement. | Effectiveness | 43 | 3 (2) | 2.81 | R3 | 42 | 3 (1) | 2.64 (0.79) | 14 | 0.58 | -0.27* | 6 |
| | | | Feasibility | 43 | 3 (2) | 2.81 | R3 | 42 | 3 (1) | 2.71 (0.81) | 19 | 0.60 | -0.10 | |
| 27 | D43 | **Tracking whether countermeasures are keeping pace.** System-level indicators are monitored to show whether swarm capabilities are outpacing existing detection, investigative and accountability systems. | Effectiveness | 41 | 3 (1) | 2.54 | R2 | 41 | 3 (1) | 2.54 (0.84) | 12 | 0.54 | | 1 |
| | | | Feasibility | 41 | 3 (1) | 2.80 | R2 | 41 | 3 (1) | 2.80 (0.95) | 20 | 0.51 | | |
| 28 | D07 | **Banning AI agents from posting on platforms.** Platforms or regulation prohibit non-human entities from producing publicly viewable content, detect and remove agents and everything they posted, or create human-only platforms. | Effectiveness | 45 | 4 (1) | 3.51 | R2 | 45 | 4 (1) | 3.51 (1.16) | 60 | 0.40 | | 5 |
| | | | Feasibility | 45 | 2 (2) | 1.96 | R3 | 42 | 2 (1) | 1.74 (0.77) | 0 | 0.63 | -0.21* | |
| 29 | D39 | **Coordinating internationally against swarms.** International mechanisms such as the G7 Rapid Response Mechanism are extended to coordinate responses to AI | Effectiveness | 33 | 3 (1) | 2.64 | R2 | 33 | 3 (1) | 2.64 (1.11) | 18 | 0.39 | | 1 |

| Rank | Code | Statement | Scale | R2 *n* | R2 Mdn (IQR) | R2 *M* | Final from | Final *n* | Final Mdn (IQR) | Final *M* (*SD*) | Top-2 % | A | Shift | Round 1 panellists |
|---|---|---|---|---|---|---|---|---|---|---|---|---|---|---|
| | | swarms across countries. | | | | | | | | | | | | |
| | | | Feasibility | 33 | 2 (1) | 2.48 | R2 | 33 | 2 (1) | 2.48 (1.03) | 15 | 0.41 | | |
| 30 | D40 | **Supporting people targeted by swarms.** Financial, legal and psychological support programmes assist representatives and others targeted by swarm harassment. | Effectiveness | 43 | 2 (1) | 2.28 | R2 | 43 | 2 (1) | 2.28 (0.93) | 12 | 0.49 | | 1 |
| | | | Feasibility | 43 | 3 (2) | 2.81 | R3 | 40 | 3 (1) | 2.83 (0.68) | 12 | 0.71 | -0.08 | |
| 31 | D35 | **Setting rules for political campaigns’ AI use.** Codes of practice, privacy rules and transparency requirements govern how parties and candidates may use AI and agentic capabilities in campaigning. | Effectiveness | 45 | 2 (1) | 2.24 | R2 | 45 | 2 (1) | 2.24 (0.98) | 13 | 0.46 | | 4 |
| | | | Feasibility | 45 | 3 (2) | 2.96 | R3 | 42 | 3 (1) | 2.86 (0.87) | 21 | 0.55 | -0.12 | |
| 32 | D16 | **Deploying defensive counter-swarms.** Benign swarms act as honeypots, debunk or disrupt malicious swarms, or give every citizen a trusted agent that can fight fire with fire. | Effectiveness | 42 | 3 (1) | 2.52 | R2 | 42 | 3 (1) | 2.52 (1.02) | 19 | 0.38 | | 7 |
| | | | Feasibility | 42 | 2 (1) | 2.55 | R2 | 42 | 2 (1) | 2.55 (1.04) | 17 | 0.43 | | |
| 33 | D24 | **Legally restricting dangerous model capabilities.** Law imposes binding use restrictions, prohibits open-sourcing highly capable models without abuse testing, requires risk assessments of manipulation capabilities, and makes AI providers subject to accountable human oversight. | Effectiveness | 42 | 3 (2) | 2.81 | R3 | 41 | 3 (1) | 2.61 (0.77) | 10 | 0.62 | -0.18 | 5 |
| | | | Feasibility | 42 | 2 (1) | 2.45 | R2 | 42 | 2 (1) | 2.45 (1.06) | 14 | 0.42 | | |
| 34 | D36 | **Safeguarding rights and anonymity within countermeasures.** Independent oversight checks that countermeasures against swarms do not harm speech, privacy or participation, and verification and friction measures are designed to protect dissidents, undocumented people and ordinary anonymous users. | Effectiveness | 41 | 3 (1) | 2.63 | R2 | 41 | 3 (1) | 2.63 (1.07) | 24 | 0.38 | | 3 |
| | | | Feasibility | 41 | 3 (1) | 2.41 | R2 | 41 | 3 (1) | 2.41 (0.95) | 10 | 0.51 | | |
| 35 | D30 | **Establishing an independent swarm observatory.** A permanent public-interest body with privileged data access monitors cross-platform coordination in real time, keeps a repository of cases and issues public assessments. | Effectiveness | 42 | 3 (1.75) | 2.79 | R3 | 41 | 3 (1) | 2.71 (0.60) | 7 | 0.74 | -0.05 | 5 |
| | | | Feasibility | 42 | 2 (1) | 2.17 | R2 | 42 | 2 (1) | 2.17 (0.85) | 5 | 0.54 | | |
| 36 | D09 | **Redesigning platforms away from engagement optimisation.** Ranking and incentive systems are changed to reward diversity, veracity and deliberation rather than engagement, and to show source context instead of raw popularity cues. | Effectiveness | 43 | 3 (2) | 3.00 | R3 | 39 | 3 (2) ‡ | 2.97 (0.99) | 38 | 0.49 | -0.08 | 8 |
| | | | Feasibility | 43 | 2 (2) | 2.05 | R3 | 39 | 2 (1) | 1.82 (0.68) | 0 | 0.68 | -0.18 | |

| Rank | Code | Statement | Scale | R2 *n* | R2 Mdn (IQR) | R2 *M* | Final from | Final *n* | Final Mdn (IQR) | Final *M* (*SD*) | Top-2 % | A | Shift | Round 1 panellists |
|---|---|---|---|---|---|---|---|---|---|---|---|---|---|---|
| 37 | D25 | **Regulating big tech to reduce concentration of power.** Competition policy, asymmetric regulation and taxation of dominant AI and platform companies limit their ability to deploy or enable swarms at societal scale. | Effectiveness | 40 | 3 (1.25) | 2.62 | R3 | 40 | 3 (1) | 2.50 (0.78) | 8 | 0.60 | -0.28* | 2 |
| | | | Feasibility | 40 | 2 (1) | 1.80 | R2 | 40 | 2 (1) | 1.80 (0.88) | 5 | 0.64 | | |
| 38 | D44 | **Requiring reasons behind votes and decisions.** Collective decisions only count when participants give reasons they can explain and stand behind, weighting justified positions over raw counts or volume. | Effectiveness | 45 | 2 (2) | 2.24 | R3 | 41 | 2 (1) | 1.83 (0.83) | 2 | 0.59 | -0.43* | 1 |
| | | | Feasibility | 45 | 2 (1) | 2.00 | R2 | 45 | 2 (1) | 2.00 (1.11) | 11 | 0.50 | | |
| 39 | D41 | **Reducing inequality to lower susceptibility.** Raising living standards and economic opportunity makes the population less susceptible to manipulated content. | Effectiveness | 44 | 2 (2) | 2.39 | R3 | 42 | 2 (2) ‡ | 2.02 (1.00) | 10 | 0.49 | -0.35* | 1 |
| | | | Feasibility | 44 | 1 (1) | 1.52 | R2 | 44 | 1 (1) | 1.52 (0.70) | 0 | 0.74 | | |

*Note.* Statements are ordered by the mean of their two final scale means. Mdn = median; IQR = interquartile range; A = Van der Eijk’s agreement coefficient; top-2 = percentage of ratings in the two highest scale points. Final ratings are from Round 3 where the item was re-rated (R3) and from Round 2 where consensus (IQR $\leq$ 1) had already been reached (R2). Shift = change in the mean between rounds among panellists who rated the item in both rounds; * = not stable. ‡ = no consensus. The survey and the codebook called countermeasures ‘defences’; category definitions and statement wording are reproduced verbatim, so that term still occurs in them.

# Supplementary Table 7 | Democratic-opportunity statements: ratings in Round 2 and final ratings.

| Rank | Code | Statement | Scale | R2 *n* | R2 Mdn (IQR) | R2 *M* | Final from | Final *n* | Final Mdn (IQR) | Final *M* (*SD*) | Top-2 % | A | Shift | Round 1 panellists |
|---|---|---|---|---|---|---|---|---|---|---|---|---|---|---|
| 1 | S08 | **Answering practical questions about voting.** Agents answer citizens’ questions on registration, voting logistics and ballot contents in plain language. | Benefit | 43 | 4 (1) | 3.58 | R2 | 43 | 4 (1) | 3.58 (0.98) | 56 | 0.43 | | 2 |
| | | | Feasibility | 43 | 4 (0.5) | 3.95 | R2 | 43 | 4 (0.5) | 3.95 (0.84) | 77 | 0.60 | | |
| 2 | S15 | **Translating information across languages and abilities.** Agents translate and simplify political information across languages, reading levels and accessibility needs. | Benefit | 44 | 3.5 (1) | 3.45 | R2 | 44 | 3.5 (1) | 3.45 (1.09) | 50 | 0.36 | | 5 |
| | | | Feasibility | 44 | 4 (2) | 3.80 | R3 | 43 | 4 (1) | 3.84 (0.65) | 70 | 0.71 | +0.02 | |
| 3 | S13 | **Explaining laws and policies in plain language.** Agents translate legislation, ballot measures and policy documents into accessible language and formats, adapted to the reader and their situation. | Benefit | 46 | 3 (1) | 3.26 | R2 | 46 | 3 (1) | 3.26 (1.12) | 43 | 0.35 | | 8 |
| | | | Feasibility | 46 | 4 (2) | 3.89 | R3 | 43 | 4 (0.5) | 4.00 (0.76) | 77 | 0.63 | +0.16 | |
| 4 | S27 | **Providing AI-enabled cyber defence.** Defenders use capable AI models to protect electoral and public infrastructure against hacking, including agentic attacks. | Benefit | 41 | 4 (1) | 3.56 | R2 | 41 | 4 (1) | 3.56 (1.00) | 51 | 0.45 | | 3 |
| | | | Feasibility | 41 | 4 (1) | 3.49 | R2 | 41 | 4 (1) | 3.49 (1.12) | 54 | 0.35 | | |
| 5 | S25 | **Increasing administrative capacity and access to government.** Agents help citizens navigate services and benefits, and help institutions triage and process requests more responsively. | Benefit | 45 | 3 (1) | 3.24 | R2 | 45 | 3 (1) | 3.24 (1.03) | 38 | 0.41 | | 5 |
| | | | Feasibility | 45 | 4 (1) | 3.76 | R2 | 45 | 4 (1) | 3.76 (0.93) | 64 | 0.49 | | |
| 6 | S21 | **Supporting investigative journalism.** Agents parse leaks, records, satellite imagery and local-language media, expanding newsroom investigative capacity while humans keep editorial judgement. | Benefit | 38 | 3 (1.75) | 3.29 | R3 | 38 | 3 (1) | 3.37 (0.82) | 47 | 0.60 | +0.09 | 5 |
| | | | Feasibility | 38 | 4 (2) | 3.39 | R3 | 38 | 4 (1) | 3.42 (0.95) | 55 | 0.54 | +0.18 | |
| 7 | S10 | **Informing voters about candidates and parties.** Agents research and present candidates’ positions, funders and records, and let voters query | Benefit | 46 | 3 (1) | 3.15 | R2 | 46 | 3 (1) | 3.15 (0.94) | 35 | 0.50 | | 5 |

| Rank | Code | Statement | Scale | R2 *n* | R2 Mdn (IQR) | R2 *M* | Final from | Final *n* | Final Mdn (IQR) | Final *M* (*SD*) | Top-2 % | A | Shift | Round 1 panellists |
|---|---|---|---|---|---|---|---|---|---|---|---|---|---|---|
| | | candidates and parties. | | | | | | | | | | | | |
| | | | Feasibility | 46 | 4 (1) | 3.59 | R2 | 46 | 4 (1) | 3.59 (0.98) | 65 | 0.56 | | |
| 8 | S12 | **Helping users evaluate the information they see.** Agents provide contextual explanations that help users judge complex information and understand why content was flagged. | Benefit | 45 | 3 (1) | 3.18 | R2 | 45 | 3 (1) | 3.18 (0.83) | 29 | 0.61 | | 6 |
| | | | Feasibility | 45 | 3 (1) | 3.51 | R2 | 45 | 3 (1) | 3.51 (1.01) | 49 | 0.48 | | |
| 9 | S01 | **Fact-checking claims at scale.** Agent teams triage viral claims, retrieve evidence, verify simple assertions automatically and route hard cases to human fact-checkers, including claims made inside live deliberations. | Benefit | 42 | 3 (1) | 3.29 | R2 | 42 | 3 (1) | 3.29 (0.92) | 40 | 0.54 | | 14 |
| | | | Feasibility | 42 | 3 (1) | 3.24 | R2 | 42 | 3 (1) | 3.24 (1.10) | 45 | 0.38 | | |
| 10 | S18 | **Finding cross-partisan common ground.** Agents map areas of agreement and unresolved conflict across ideological communities and articulate moderate positions. | Benefit | 45 | 3 (2) | 2.93 | R3 | 44 | 3 (1) | 3.14 (0.73) | 34 | 0.62 | +0.21* | 5 |
| | | | Feasibility | 45 | 3 (2) | 3.16 | R3 | 44 | 3.5 (1) | 3.39 (0.69) | 50 | 0.69 | +0.26 | |
| 11 | S03 | **Countering misinformation with counterspeech.** Swarms locate false or hateful content and reply with corrections, reputable sources and counter-narratives in public discussions. | Benefit | 45 | 3 (1) | 3.11 | R2 | 45 | 3 (1) | 3.11 (0.91) | 33 | 0.52 | | 7 |
| | | | Feasibility | 45 | 3 (1) | 3.33 | R2 | 45 | 3 (1) | 3.33 (1.02) | 49 | 0.46 | | |
| 12 | S16 | **Summarising large-scale citizen input.** Agents cluster, deduplicate and summarise thousands of contributions into representative themes, correcting for participation bias and surfacing minority or novel views. | Benefit | 41 | 3 (2) | 3.07 | R3 | 42 | 3 (0.75) | 2.95 (0.85) | 26 | 0.60 | -0.11 | 8 |
| | | | Feasibility | 41 | 4 (1) | 3.46 | R2 | 41 | 4 (1) | 3.46 (0.98) | 51 | 0.49 | | |
| 13 | S20 | **Monitoring the public record for accountability.** Agents continuously watch legislation, filings, disclosures and registries, track claims against records and automate transparency requests. | Benefit | 39 | 3 (2) | 3.13 | R3 | 39 | 4 (1) | 3.33 (0.77) | 51 | 0.67 | +0.17 | 4 |
| | | | Feasibility | 39 | 3 (2) | 3.05 | R3 | 39 | 3 (1) | 3.05 (0.92) | 26 | 0.54 | +0.06 | |
| 14 | S09 | **Encouraging turnout and civic participation non-partisanly.** | Benefit | 45 | 3 (2) | 2.87 | R3 | 42 | 3 (0) | 2.86 (0.75) | 14 | 0.68 | -0.12 | 4 |

| Rank | Code | Statement | Scale | R2 *n* | R2 Mdn (IQR) | R2 *M* | Final from | Final *n* | Final Mdn (IQR) | Final *M* (*SD*) | Top-2 % | A | Shift | Round 1 panellists |
|---|---|---|---|---|---|---|---|---|---|---|---|---|---|---|
| | | Swarms remind, encourage and engage citizens to vote or take part in civic institutions without instilling a candidate preference. | | | | | | | | | | | | |
| | | | Feasibility | 45 | 4 (2) | 3.33 | R3 | 42 | 3.5 (1) | 3.45 (0.80) | 50 | 0.58 | +0.15 | |
| 15 | S05 | **Correcting false beliefs through one-to-one dialogue.** Agents engage individuals in tailored, evidence-based conversations that reduce false beliefs. | Benefit | 45 | 3 (2) | 3.00 | R3 | 44 | 3 (0) | 3.00 (0.68) | 18 | 0.75 | -0.07 | 1 |
| | | | Feasibility | 45 | 3 (2) | 3.16 | R3 | 44 | 3 (1) | 3.20 (0.79) | 43 | 0.60 | +0.07 | |
| 16 | S22 | **Verifying digital evidence.** Specialised agents triage user-generated media and assess provenance, consistency and manipulation for journalists and the public. | Benefit | 41 | 3 (1) | 3.07 | R2 | 41 | 3 (1) | 3.07 (0.88) | 27 | 0.57 | | 3 |
| | | | Feasibility | 41 | 3 (2) | 2.90 | R3 | 41 | 3 (0) | 3.10 (0.58) | 22 | 0.77 | +0.18 | |
| 17 | S07 | **Countering malicious swarms with defensive agents.** Defensive agents continuously scan for emerging campaigns, flag and name swarm content, and engage or disrupt malicious swarms. | Benefit | 42 | 3 (1) | 3.26 | R2 | 42 | 3 (1) | 3.26 (0.91) | 38 | 0.55 | | 7 |
| | | | Feasibility | 42 | 3 (1) | 2.90 | R2 | 42 | 3 (1) | 2.90 (1.01) | 21 | 0.48 | | |
| 18 | S14 | **Helping citizens take part in consultations.** Agents help citizens understand issues, draft public comments and proposals, and lower the competence barrier to formal participation. | Benefit | 45 | 3 (2) | 2.93 | R3 | 43 | 3 (1) | 2.70 (0.74) | 14 | 0.63 | -0.17 | 5 |
| | | | Feasibility | 45 | 3 (1) | 3.42 | R2 | 45 | 3 (1) | 3.42 (1.06) | 47 | 0.37 | | |
| 19 | S23 | **Auditing platforms and collecting research data.** Agent fleets simulate users to audit recommendation systems and platforms for political bias and policy violations, collect data at scale, and serve as agent-based models for social-science research. | Benefit | 41 | 3 (2) | 3.02 | R3 | 40 | 3 (0) | 2.92 (0.73) | 18 | 0.69 | -0.08 | 4 |
| | | | Feasibility | 41 | 3 (1) | 3.15 | R2 | 41 | 3 (1) | 3.15 (1.01) | 37 | 0.45 | | |
| 20 | S17 | **Presenting multiple viewpoints in structured deliberation.** Agents represent diverse or opposing viewpoints, organise arguments and evidence, and let citizens practise deliberation. | Benefit | 45 | 3 (1) | 2.84 | R2 | 45 | 3 (1) | 2.84 (0.95) | 20 | 0.51 | | 10 |

| Rank | Code | Statement | Scale | R2 *n* | R2 Mdn (IQR) | R2 *M* | Final from | Final *n* | Final Mdn (IQR) | Final *M* (*SD*) | Top-2 % | A | Shift | Round 1 panellists |
|---|---|---|---|---|---|---|---|---|---|---|---|---|---|---|
| | | | Feasibility | 45 | 3 (2) | 3.11 | R3 | 44 | 3 (1) | 3.18 (0.84) | 34 | 0.58 | +0.14 | |
| 21 | S26 | **Auditing election data for anomalies.** Agents audit results data, voter rolls and administrative changes across jurisdictions to catch anomalies fast enough for officials to investigate. | Benefit | 40 | 3 (2) | 3.08 | R3 | 36 | 3 (0) | 2.92 (0.73) | 17 | 0.69 | -0.06 | 3 |
| | | | Feasibility | 40 | 3 (2) | 3.00 | R3 | 36 | 3 (1.25) ‡ | 3.08 (0.77) | 33 | 0.58 | +0.06 | |
| 22 | S06 | **Delivering accurate civic information through tailored messaging.** Public bodies use swarms to deliver the same accurate civic information in framings matched to different audiences, including during crises. | Benefit | 44 | 3 (1) | 2.86 | R2 | 44 | 3 (1) | 2.86 (1.00) | 23 | 0.45 | | 8 |
| | | | Feasibility | 44 | 3 (2) | 2.98 | R3 | 42 | 3 (0.75) | 3.12 (0.67) | 26 | 0.74 | +0.12 | |
| 23 | S11 | **Providing personalised civic education.** Agent coaches deliver personalised education in critical thinking, media literacy and democratic institutions. | Benefit | 45 | 3 (2) | 3.00 | R3 | 44 | 3 (1) | 2.82 (0.81) | 16 | 0.61 | -0.14 | 4 |
| | | | Feasibility | 45 | 3 (1) | 3.09 | R2 | 45 | 3 (1) | 3.09 (1.04) | 36 | 0.43 | | |
| 24 | S19 | **Simulating populations to test policies.** Clearly labelled agent populations simulate how communities would respond to proposals, stress-test policies and analyse distributional effects before decisions are taken. | Benefit | 41 | 3 (1) | 2.83 | R2 | 41 | 3 (1) | 2.83 (0.95) | 24 | 0.48 | | 6 |
| | | | Feasibility | 41 | 3 (2) | 3.15 | R3 | 41 | 3 (0) | 3.05 (0.55) | 17 | 0.79 | +0.00 | |
| 25 | S29 | **Protecting privacy with personal agent swarms.** Distributed personal agents mask users’ digital traces to prevent unwanted inference by companies or governments. | Benefit | 33 | 3 (1) | 2.70 | R2 | 33 | 3 (1) | 2.70 (1.07) | 21 | 0.38 | | 1 |
| | | | Feasibility | 33 | 2 (1) | 2.33 | R2 | 33 | 2 (1) | 2.33 (0.96) | 15 | 0.48 | | |

*Note.* Statements are ordered by the mean of their two final scale means. Mdn = median; IQR = interquartile range; A = Van der Eijk’s agreement coefficient; top-2 = percentage of ratings in the two highest scale points. Final ratings are from Round 3 where the item was re-rated (R3) and from Round 2 where consensus (IQR $\leq 1$) had already been reached (R2). Shift = change in the mean between rounds among panellists who rated the item in both rounds; * = not stable. ‡ = no consensus.

# Supplementary Table 8 | Number of items (of 210) and statements (of 105, both scales) meeting alternative consensus definitions after Round 2 and in the final data.

| Consensus definition | Type | Items, Round 2 | Items, final | Statements, Round 2 | Statements, final |
| --- | --- | --- | --- | --- | --- |
| IQR $\leq 1$ (criterion used) | dispersion | 126 | 201 | 39 | 96 |
| SD $\leq 1$ | dispersion | 85 | 150 | 16 | 54 |
| CV $\leq 0.5$ | dispersion | 208 | 209 | 103 | 104 |
| ≥ 75% within 1 point of the median | dispersion | 193 | 206 | 90 | 101 |
| ≥ 75% in two adjacent scale points | dispersion | 41 | 109 | 4 | 27 |
| A $\geq 0.5$ | dispersion | 61 | 130 | 10 | 39 |
| ≥ 70% in the two top or two bottom points | location | 21 | 28 | 1 | 2 |
| ≥ 75% in the two top or two bottom points | location | 13 | 23 | 0 | 1 |
| ≥ 80% in the two top or two bottom points | location | 5 | 11 | 0 | 0 |
| ≥ 75% in the two top points | location | 10 | 17 | 0 | 0 |

*Note.* Dispersion-based definitions count agreement wherever on the scale it occurs, which is the logic of the criterion used in this study. Location-based definitions additionally require the agreed judgement to be high or low; they correspond to a different type of Delphi, in which the aim is to endorse or reject statements rather than to estimate them, and are shown for comparison only. SD = standard deviation; CV = coefficient of variation; A = Van der Eijk’s agreement coefficient.

# Supplementary Table 9 | Between-round change on the 84 items re-rated in Round 3 (panellists who rated the item in both rounds).

| Code | Statement | Scale | Matched $n$ | $M$ R2 | $M$ R3 | Shift | Wilcoxon $z$ | $p$ | $r$ | % changed | IQR R2 | IQR R3 | Stable |
| --- | --- | --- | --- | --- | --- | --- | --- | --- | --- | --- | --- | --- | --- |
| D03 | Watermarking and provenance signals for AI content | Feasibility | 38 | 3.05 | 3.00 | -0.05 | -0.32 | 0.746 | 0.09 | 34 | 1.5 | 0 | yes |
| D04 | Mandatory labelling of AI-generated content | Effectiveness | 42 | 3.07 | 2.86 | -0.21 | -1.71 | 0.087 | 0.47 | 31 | 2 | 0 | yes |
| D04 | Mandatory labelling of AI-generated content | Feasibility | 42 | 3.05 | 3.05 | +0.00 | 0.05 | 0.961 | 0.01 | 40 | 2 | 0 | yes |
| D05 | Labelling AI-operated accounts | Feasibility | 42 | 3.02 | 3.05 | +0.02 | 0.21 | 0.837 | 0.06 | 29 | 2 | 1.5 | yes |
| D06 | Verifying that accounts belong to real humans | Feasibility | 42 | 2.86 | 2.43 | -0.43 | -2.49 | 0.013 | 0.67 | 33 | 2 | 1 | no |
| D07 | Banning AI agents from posting on platforms | Feasibility | 42 | 1.95 | 1.74 | -0.21 | -2.44 | 0.015 | 0.77 | 24 | 2 | 1 | no |
| D09 | Redesigning platforms away from engagement optimisation | Effectiveness | 38 | 3.05 | 2.97 | -0.08 | -0.64 | 0.524 | 0.20 | 26 | 2 | 2 | yes |
| D09 | Redesigning platforms away from engagement optimisation | Feasibility | 38 | 2.00 | 1.82 | -0.18 | -1.54 | 0.123 | 0.43 | 34 | 2 | 1 | yes |
| D10 | Discounting coordinated or unverified engagement in ranking | Feasibility | 39 | 3.23 | 3.15 | -0.08 | -0.46 | 0.646 | 0.12 | 36 | 2 | 1.5 | yes |
| D11 | Building public AI literacy and swarm awareness | Effectiveness | 42 | 2.88 | 2.88 | +0.00 | 0.00 | 1.000 | 0.00 | 24 | 2 | 1.75 | yes |
| D11 | Building public AI literacy and swarm awareness | Feasibility | 42 | 3.29 | 3.36 | +0.07 | 0.68 | 0.499 | 0.19 | 31 | 2 | 1 | yes |
| D13 | Prebunking citizens against manipulation tactics | Feasibility | 43 | 3.28 | 3.21 | -0.07 | -0.56 | 0.578 | 0.13 | 44 | 1.75 | 1 | yes |
| D15 | Personal AI assistants that check information for users | Effectiveness | 40 | 3.00 | 2.88 | -0.12 | -0.78 | 0.437 | 0.25 | 25 | 2 | 0.75 | yes |
| D17 | Supporting trusted media and institutions | Effectiveness | 43 | 3.14 | 3.12 | -0.02 | -0.20 | 0.841 | 0.05 | 37 | 2 | 0.5 | yes |
| D18 | Authenticating official communications | Effectiveness | 42 | 3.19 | 3.14 | -0.05 | -0.39 | 0.694 | 0.10 | 36 | 1.75 | 0 | yes |
| D19 | Moving important communication to hard-to-fake channels | Feasibility | 43 | 2.60 | 2.47 | -0.14 | -0.78 | 0.434 | 0.18 | 44 | 1.75 | 1 | yes |
| D22 | Criminalising the operation of malicious swarms | Effectiveness | 41 | 3.00 | 2.83 | -0.17 | -1.40 | 0.162 | 0.37 | 34 | 2 | 1 | yes |
| D24 | Legally restricting dangerous model capabilities | Effectiveness | 38 | 2.79 | 2.61 | -0.18 | -1.16 | 0.246 | 0.29 | 42 | 2 | 1 | yes |
| D25 | Regulating big tech to reduce concentration of power | Effectiveness | 36 | 2.78 | 2.50 | -0.28 | -2.31 | 0.021 | 0.67 | 33 | 1.25 | 1 | no |
| D26 | Mandating transparency reporting by platforms | Effectiveness | 40 | 2.90 | 2.62 | -0.27 | -2.03 | 0.043 | 0.52 | 38 | 2 | 1 | no |
| D26 | Mandating transparency reporting by platforms | Feasibility | 40 | 2.85 | 2.75 | -0.10 | -0.58 | 0.559 | 0.16 | 35 | 2 | 1 | yes |
| D28 | Giving researchers access to | Effectiveness | 41 | 2.98 | 2.93 | -0.05 | -0.44 | 0.660 | 0.11 | 37 | 2 | 1 | yes |

| Code | Statement | Scale | Matched $n$ | $M$ R2 | $M$ R3 | Shift | Wilcoxon $z$ | $p$ | $r$ | % changed | IQR R2 | IQR R3 | Stable |
|---|---|---|---|---|---|---|---|---|---|---|---|---|---|
| | platform data | | | | | | | | | | | | |
| D28 | Giving researchers access to platform data | Feasibility | 41 | 2.80 | 2.63 | -0.17 | -1.27 | 0.205 | 0.32 | 39 | 2 | 1 | yes |
| D29 | Sharing swarm signals across platforms | Effectiveness | 39 | 3.05 | 2.97 | -0.08 | -0.52 | 0.600 | 0.13 | 41 | 2 | 0 | yes |
| D29 | Sharing swarm signals across platforms | Feasibility | 39 | 2.90 | 2.77 | -0.13 | -1.05 | 0.296 | 0.27 | 38 | 2 | 1 | yes |
| D30 | Establishing an independent swarm observatory | Effectiveness | 38 | 2.76 | 2.71 | -0.05 | -0.41 | 0.684 | 0.11 | 37 | 1.75 | 1 | yes |
| D31 | Maintaining rapid verification capacity for elections and crises | Effectiveness | 40 | 3.02 | 2.80 | -0.23 | -2.03 | 0.042 | 0.56 | 32 | 1.5 | 0 | no |
| D31 | Maintaining rapid verification capacity for elections and crises | Feasibility | 40 | 3.08 | 3.00 | -0.08 | -0.58 | 0.562 | 0.14 | 40 | 2 | 1 | yes |
| D33 | Hardening cyber defences of election institutions | Effectiveness | 28 | 3.14 | 2.89 | -0.25 | -1.85 | 0.065 | 0.70 | 25 | 2 | 1 | yes |
| D33 | Hardening cyber defences of election institutions | Feasibility | 28 | 3.11 | 2.89 | -0.21 | -1.13 | 0.260 | 0.31 | 46 | 2 | 1 | yes |
| D35 | Setting rules for political campaigns’ AI use | Feasibility | 41 | 2.95 | 2.83 | -0.12 | -0.86 | 0.387 | 0.22 | 37 | 2 | 1 | yes |
| D37 | Red-teaming countermeasures against adaptive swarms | Effectiveness | 36 | 3.08 | 3.06 | -0.03 | -0.19 | 0.850 | 0.06 | 31 | 2 | 1 | yes |
| D40 | Supporting people targeted by swarms | Feasibility | 38 | 2.89 | 2.82 | -0.08 | -0.69 | 0.488 | 0.19 | 37 | 2 | 1 | yes |
| D41 | Reducing inequality to lower susceptibility | Effectiveness | 40 | 2.40 | 2.05 | -0.35 | -2.91 | 0.004 | 0.81 | 32 | 2 | 2 | no |
| D42 | Election-period deepfake laws | Effectiveness | 41 | 2.85 | 2.71 | -0.15 | -1.39 | 0.166 | 0.40 | 29 | 2 | 1 | yes |
| D42 | Election-period deepfake laws | Feasibility | 41 | 3.02 | 2.88 | -0.15 | -1.04 | 0.297 | 0.27 | 37 | 2 | 0 | yes |
| D44 | Requiring reasons behind votes and decisions | Effectiveness | 40 | 2.25 | 1.82 | -0.43 | -3.74 | 0.000 | 0.97 | 38 | 2 | 1 | no |
| S05 | Correcting false beliefs through one-to-one dialogue | Benefit | 42 | 3.05 | 2.98 | -0.07 | -0.65 | 0.518 | 0.17 | 36 | 2 | 0 | yes |
| S05 | Correcting false beliefs through one-to-one dialogue | Feasibility | 42 | 3.14 | 3.21 | +0.07 | 0.63 | 0.528 | 0.15 | 43 | 2 | 1 | yes |
| S06 | Delivering accurate civic information through tailored messaging | Feasibility | 40 | 3.00 | 3.12 | +0.12 | 0.94 | 0.349 | 0.22 | 45 | 2 | 0.75 | yes |
| S09 | Encouraging turnout and civic participation non-partisanly | Benefit | 41 | 2.98 | 2.85 | -0.12 | -1.00 | 0.318 | 0.27 | 34 | 2 | 0 | yes |
| S09 | Encouraging turnout and civic participation non-partisanly | Feasibility | 41 | 3.29 | 3.44 | +0.15 | 1.14 | 0.254 | 0.28 | 41 | 2 | 1 | yes |
| S11 | Providing personalised civic education | Benefit | 42 | 3.00 | 2.86 | -0.14 | -1.46 | 0.145 | 0.46 | 24 | 2 | 1 | yes |
| S13 | Explaining laws and policies in plain language | Feasibility | 43 | 3.84 | 4.00 | +0.16 | 1.58 | 0.115 | 0.44 | 30 | 2 | 0.5 | yes |

| Code | Statement | Scale | Matched $n$ | $M$ R2 | $M$ R3 | Shift | Wilcoxon $z$ | $p$ | $r$ | % changed | IQR R2 | IQR R3 | Stable |
|---|---|---|---|---|---|---|---|---|---|---|---|---|---|
| S14 | Helping citizens take part in consultations | Benefit | 42 | 2.90 | 2.74 | -0.17 | -1.51 | 0.132 | 0.39 | 36 | 2 | 1 | yes |
| S15 | Translating information across languages and abilities | Feasibility | 41 | 3.76 | 3.78 | +0.02 | 0.23 | 0.821 | 0.06 | 37 | 2 | 1 | yes |
| S16 | Summarising large-scale citizen input | Benefit | 38 | 3.08 | 2.97 | -0.11 | -0.96 | 0.336 | 0.27 | 34 | 2 | 0.75 | yes |
| S17 | Presenting multiple viewpoints in structured deliberation | Feasibility | 42 | 3.10 | 3.24 | +0.14 | 0.92 | 0.356 | 0.24 | 36 | 2 | 1 | yes |
| S18 | Finding cross-partisan common ground | Benefit | 42 | 2.95 | 3.17 | +0.21 | 2.66 | 0.008 | 0.80 | 26 | 2 | 1 | no |
| S18 | Finding cross-partisan common ground | Feasibility | 42 | 3.14 | 3.40 | +0.26 | 1.89 | 0.059 | 0.49 | 36 | 2 | 1 | yes |
| S19 | Simulating populations to test policies | Feasibility | 38 | 3.08 | 3.08 | +0.00 | 0.12 | 0.901 | 0.03 | 45 | 2 | 0 | yes |
| S20 | Monitoring the public record for accountability | Benefit | 36 | 3.14 | 3.31 | +0.17 | 1.69 | 0.091 | 0.49 | 33 | 2 | 1 | yes |
| S20 | Monitoring the public record for accountability | Feasibility | 36 | 2.97 | 3.03 | +0.06 | 0.23 | 0.818 | 0.06 | 39 | 2 | 1 | yes |
| S21 | Supporting investigative journalism | Benefit | 34 | 3.24 | 3.32 | +0.09 | 0.51 | 0.610 | 0.14 | 38 | 1.75 | 1 | yes |
| S21 | Supporting investigative journalism | Feasibility | 34 | 3.26 | 3.44 | +0.18 | 1.22 | 0.223 | 0.34 | 38 | 2 | 1 | yes |
| S22 | Verifying digital evidence | Feasibility | 38 | 2.92 | 3.11 | +0.18 | 1.16 | 0.245 | 0.31 | 37 | 2 | 0 | yes |
| S23 | Auditing platforms and collecting research data | Benefit | 38 | 3.00 | 2.92 | -0.08 | -0.45 | 0.651 | 0.12 | 39 | 2 | 0 | yes |
| S26 | Auditing election data for anomalies | Benefit | 35 | 2.97 | 2.91 | -0.06 | -0.35 | 0.723 | 0.09 | 43 | 2 | 0 | yes |
| S26 | Auditing election data for anomalies | Feasibility | 35 | 3.03 | 3.09 | +0.06 | 0.39 | 0.694 | 0.10 | 43 | 2 | 1.25 | yes |
| T02 | Corrupting opinion polls and public-opinion measurement | Likelihood | 42 | 3.71 | 3.76 | +0.05 | 0.26 | 0.797 | 0.06 | 50 | 1.75 | 0.75 | yes |
| T05 | Fabricating events and evidence with synthetic corroboration | Severity | 38 | 3.58 | 3.63 | +0.05 | 0.46 | 0.644 | 0.13 | 34 | 2 | 1 | yes |
| T06 | Impersonating real people, institutions and media outlets | Likelihood | 40 | 3.38 | 3.27 | -0.10 | -0.79 | 0.429 | 0.18 | 48 | 2.25 | 1 | yes |
| T07 | Micro-targeting individuals with personalised persuasion | Likelihood | 42 | 3.81 | 3.93 | +0.12 | 1.00 | 0.318 | 0.27 | 33 | 2 | 2 | yes |
| T08 | Optimising persuasion by automated experimentation | Likelihood | 40 | 3.92 | 4.00 | +0.08 | 0.66 | 0.507 | 0.20 | 28 | 2 | 1 | yes |
| T11 | Suppressing turnout through targeted demobilisation | Likelihood | 40 | 3.75 | 3.80 | +0.05 | 0.39 | 0.697 | 0.09 | 50 | 2 | 0 | yes |
| T12 | Misinforming voters about how and when to vote | Likelihood | 41 | 3.44 | 3.59 | +0.15 | 1.55 | 0.120 | 0.47 | 27 | 2 | 1 | yes |
| T18 | Inciting political violence | Severity | 41 | 3.95 | 3.95 | +0.00 | 0.00 | 1.000 | 0.00 | 34 | 2 | 0 | yes |
| T21 | Drowning out authentic voices with synthetic volume | Likelihood | 44 | 3.48 | 3.70 | +0.23 | 1.52 | 0.129 | 0.35 | 43 | 2.5 | 2 | yes |
| T25 | Eroding trust between people online | Severity | 43 | 3.05 | 3.12 | +0.07 | 0.58 | 0.565 | 0.14 | 40 | 2 | 1 | yes |

| Code | Statement | Scale | Matched $n$ | $M$ R2 | $M$ R3 | Shift | Wilcoxon $z$ | $p$ | $r$ | % changed | IQR R2 | IQR R3 | Stable |
|---|---|---|---|---|---|---|---|---|---|---|---|---|---|
| T27 | Eroding trust in journalism and mainstream media | Likelihood | 44 | 3.64 | 3.61 | -0.02 | -0.21 | 0.836 | 0.05 | 43 | 1.5 | 1 | yes |
| T27 | Eroding trust in journalism and mainstream media | Severity | 44 | 3.80 | 3.68 | -0.11 | -1.18 | 0.239 | 0.31 | 32 | 1.5 | 1 | yes |
| T28 | Driving citizens to withdraw from political participation | Likelihood | 43 | 2.91 | 2.81 | -0.09 | -0.67 | 0.504 | 0.16 | 40 | 2 | 1 | yes |
| T28 | Driving citizens to withdraw from political participation | Severity | 43 | 3.00 | 3.05 | +0.05 | 0.33 | 0.740 | 0.09 | 35 | 2 | 2 | yes |
| T29 | Building long-term trust before manipulating | Likelihood | 39 | 3.28 | 3.33 | +0.05 | 0.20 | 0.842 | 0.05 | 44 | 2 | 1 | yes |
| T30 | Covertly profiling citizens through conversation | Likelihood | 39 | 3.90 | 3.92 | +0.03 | 0.33 | 0.744 | 0.08 | 41 | 2 | 0 | yes |
| T31 | Evading detection through continuous adaptation | Likelihood | 39 | 3.79 | 3.74 | -0.05 | -0.42 | 0.674 | 0.11 | 41 | 2 | 1 | yes |
| T33 | Exploiting fear of swarms to justify speech restrictions | Severity | 38 | 3.03 | 3.03 | +0.00 | 0.00 | 1.000 | 0.00 | 42 | 2 | 0 | yes |
| T34 | Dismissing genuine evidence as AI-generated | Severity | 43 | 3.40 | 3.49 | +0.09 | 0.80 | 0.425 | 0.17 | 49 | 1.5 | 1 | yes |
| T37 | Cyberattacks on election infrastructure and political targets | Likelihood | 36 | 3.08 | 3.17 | +0.08 | 0.63 | 0.531 | 0.16 | 44 | 2 | 1 | yes |
| T38 | Making large influence operations cheap for any actor | Likelihood | 42 | 3.86 | 4.12 | +0.26 | 1.64 | 0.101 | 0.41 | 38 | 2 | 1 | yes |
| T40 | Draining people in debates | Likelihood | 42 | 3.00 | 2.90 | -0.10 | -0.72 | 0.474 | 0.16 | 48 | 2 | 0 | yes |
| T42 | Losing trust in the electorate’s competence | Likelihood | 37 | 2.84 | 2.70 | -0.14 | -1.18 | 0.239 | 0.31 | 38 | 2 | 1 | yes |
| T43 | Defrauding consumers and markets through impersonation | Likelihood | 34 | 4.03 | 4.38 | +0.35 | 1.90 | 0.057 | 0.49 | 44 | 2 | 1 | yes |
| T43 | Defrauding consumers and markets through impersonation | Severity | 34 | 2.74 | 2.74 | +0.00 | 0.00 | 1.000 | 0.00 | 53 | 2 | 1 | yes |

# Supplementary Table 10 | Inter-coder reliability of the closed coding of Round 1 proposals by section.

| Section | Units | Pilot $\kappa$ ($n$ units) | Final $\kappa$ | Raw agreement | Disagreements resolved | $\kappa$ excluding low-confidence units ($n$) |
| --- | --- | --- | --- | --- | --- | --- |
| Threats | 265 | 0.80 (53) | 0.82 | 83% | 45 | 0.87 (238) |
| Countermeasures | 225 | 0.93 (45) | 0.91 | 92% | 19 | 0.97 (196) |
| Strengthening democracy | 153 | 0.83 (31) | 0.90 | 90% | 15 | 0.96 (130) |
| Anything else | 29 | 1.00 (6) | 0.96 | 97% | 1 | 0.96 (28) |
| All sections | 672 | | 0.88 | 88% | 80 | |

*Note.* Both coders coded all 672 units. Low-confidence units are those that either coder rated with low confidence. The value for all sections is the $n$-weighted mean.

# Supplementary Table 11 | Exploratory comparisons by self-declared expertise class.

| Expertise class | Measure | Members | Non-members | $r$ | $P$ | Holm $P$ |
| --- | --- | --- | --- | --- | --- | --- |
| AI and multi-agent systems | Retained in Round 2 | 15/25 | 32/38 | | 0.041 | 0.33 |
| AI security and adversarial ML | Retained in Round 2 | 6/12 | 41/51 | | 0.059 | 0.42 |
| Computational social science / influence-operations detection | Retained in Round 2 | 19/27 | 28/36 | | 0.566 | 1.00 |
| Social and political psychology | Retained in Round 2 | 17/20 | 30/43 | | 0.232 | 0.99 |
| Election administration / integrity | Retained in Round 2 | 8/11 | 39/52 | | 1.000 | 1.00 |
| Platform trust and safety / policy | Retained in Round 2 | 11/18 | 36/45 | | 0.198 | 0.99 |
| AI governance / technology law and policy | Retained in Round 2 | 13/16 | 34/47 | | 0.740 | 1.00 |
| Disinformation journalism / OSINT | Retained in Round 2 | 9/16 | 38/47 | | 0.093 | 0.56 |
| AI and multi-agent systems | Threats: likelihood | $n = 15$ | $n = 32$ | | | n.s. |
| AI and multi-agent systems | Threats: severity | $n = 15$ | $n = 32$ | | | n.s. |
| AI and multi-agent systems | Countermeasures: effectiveness | $n = 15$ | $n = 32$ | | | n.s. |
| AI and multi-agent systems | Countermeasures: feasibility | $n = 15$ | $n = 32$ | | | n.s. |
| AI and multi-agent systems | Opportunities: benefit | $n = 15$ | $n = 32$ | | | n.s. |
| AI and multi-agent systems | Opportunities: feasibility | $n = 15$ | $n = 32$ | | | n.s. |
| AI security and adversarial ML | Threats: likelihood | $n = 6$ | $n = 41$ | | | n.s. |
| AI security and adversarial ML | Threats: severity | $n = 6$ | $n = 41$ | | | n.s. |
| AI security and adversarial ML | Countermeasures: effectiveness | $n = 6$ | $n = 41$ | | | n.s. |
| AI security and adversarial ML | Countermeasures: feasibility | $n = 6$ | $n = 41$ | | | n.s. |
| AI security and adversarial ML | Opportunities: benefit | $n = 6$ | $n = 41$ | | | n.s. |
| AI security and adversarial ML | Opportunities: feasibility | $n = 6$ | $n = 41$ | | | n.s. |
| Computational social science / influence-operations detection | Threats: likelihood | $n = 19$ | $n = 28$ | | | n.s. |
| Computational social science / influence-operations detection | Threats: severity | $n = 19$ | $n = 28$ | | | n.s. |
| Computational social science / influence-operations detection | Countermeasures: effectiveness | $n = 19$ | $n = 28$ | | | n.s. |
| Computational social science / influence-operations detection | Countermeasures: feasibility | $n = 19$ | $n = 28$ | | | n.s. |
| Computational social science / influence-operations detection | Opportunities: benefit | $n = 19$ | $n = 28$ | | | n.s. |
| Computational social science / influence-operations detection | Opportunities: feasibility | $n = 19$ | $n = 28$ | | | n.s. |
| Social and political psychology | Threats: likelihood | $n = 17$ | $n = 30$ | | | n.s. |
| Social and political psychology | Threats: severity | $n = 17$ | $n = 30$ | | | n.s. |
| Social and political psychology | Countermeasures: effectiveness | $n = 17$ | $n = 30$ | | | n.s. |
| Social and political psychology | Countermeasures: feasibility | $n = 17$ | $n = 30$ | | | n.s. |
| Social and political psychology | Opportunities: benefit | $n = 17$ | $n = 30$ | | | n.s. |
| Social and political psychology | Opportunities: feasibility | $n = 17$ | $n = 30$ | | | n.s. |
| Election administration / integrity | Threats: likelihood | $n = 8$ | $n = 39$ | | | n.s. |
| Election administration / integrity | Threats: severity | $n = 8$ | $n = 39$ | | | n.s. |
| Election administration / integrity | Countermeasures: effectiveness | $n = 8$ | $n = 39$ | | | n.s. |
| Election administration / integrity | Countermeasures: feasibility | $n = 8$ | $n = 39$ | | | n.s. |
| Election administration / integrity | Opportunities: benefit | $n = 8$ | $n = 39$ | | | n.s. |

| Expertise class | Measure | Members | Non-members | $r$ | $P$ | Holm $P$ |
|---|---|---|---|---|---|---|
| Election administration / integrity | Opportunities: feasibility | $n = 8$ | $n = 39$ | | | n.s. |
| Platform trust and safety / policy | Threats: likelihood | $n = 11$ | $n = 36$ | | | n.s. |
| Platform trust and safety / policy | Threats: severity | $n = 11$ | $n = 36$ | | | n.s. |
| Platform trust and safety / policy | Countermeasures: effectiveness | $n = 11$ | $n = 36$ | | | n.s. |
| Platform trust and safety / policy | Countermeasures: feasibility | $n = 11$ | $n = 36$ | | | n.s. |
| Platform trust and safety / policy | Opportunities: benefit | $n = 11$ | $n = 36$ | | | n.s. |
| Platform trust and safety / policy | Opportunities: feasibility | $n = 11$ | $n = 36$ | | | n.s. |
| AI governance / technology law and policy | Threats: likelihood | $n = 13$ | $n = 34$ | | | n.s. |
| AI governance / technology law and policy | Threats: severity | $n = 13$ | $n = 34$ | | | n.s. |
| AI governance / technology law and policy | Countermeasures: effectiveness | $n = 13$ | $n = 34$ | | | n.s. |
| AI governance / technology law and policy | Countermeasures: feasibility | $n = 13$ | $n = 34$ | | | n.s. |
| AI governance / technology law and policy | Opportunities: benefit | $n = 13$ | $n = 34$ | | | n.s. |
| AI governance / technology law and policy | Opportunities: feasibility | $n = 13$ | $n = 34$ | | | n.s. |
| Disinformation journalism / OSINT | Threats: likelihood | $n = 9$ | $n = 38$ | | | n.s. |
| Disinformation journalism / OSINT | Threats: severity | $n = 9$ | $n = 38$ | | | n.s. |
| Disinformation journalism / OSINT | Countermeasures: effectiveness | $n = 9$ | $n = 38$ | | | n.s. |
| Disinformation journalism / OSINT | Countermeasures: feasibility | $n = 9$ | $n = 38$ | | | n.s. |
| Disinformation journalism / OSINT | Opportunities: benefit | $n = 9$ | $n = 38$ | | | n.s. |
| Disinformation journalism / OSINT | Opportunities: feasibility | $n = 9$ | $n = 38$ | | | n.s. |

*Note.* Upper part: retention from Round 1 to Round 2 among panellists who did and did not select the class (Fisher’s exact test). Lower part: mean Round 2 rating per panellist on each scale for members and non-members of the class (Mann–Whitney test; $r$, rank-biserial correlation, positive when members rate higher). $P$ values are two-sided; Holm correction is applied within each part. For the lower part, only the group sizes and the outcome after Holm correction (n.s., not significant) are shown (4 of 48 comparisons $P < 0.05$ uncorrected, 0 after Holm correction; smallest Holm-adjusted $P = 0.460$; largest $|r| = 0.49$). Group means, effect sizes and single $P$ values are withheld because, together with the public panellist-level ratings, they would allow the members of small classes to be singled out.

# Supplementary Table 12 | The items without consensus after Round 3 (the data shown in Fig. 6 of the main text), with their Round 2 and Round 3 ratings.

| Code | Statement | Scale | Round | $n$ | Distribution (1 to 5) | Median (Q1–Q3) | $M$ ($SD$) | IQR | A |
|---|---|---|---|---|---|---|---|---|---|
| T07 | Micro-targeting individuals with personalised persuasion | Likelihood | 2 | 45 | 1, 9, 7, 12, 16 | 4 (3–5) | 3.73 (1.21) | 2 | 0.34 |
| | | | 3 | 43 | 1, 6, 6, 13, 17 | 4 (3–5) | 3.91 (1.15) | 2 | 0.45 |
| T21 | Drowning out authentic voices with synthetic volume | Likelihood | 2 | 47 | 5, 7, 10, 11, 14 | 4 (2.5–5) | 3.47 (1.35) | 2.5 | 0.23 |
| | | | 3 | 44 | 3, 4, 8, 17, 12 | 4 (3–5) | 3.70 (1.17) | 2 | 0.41 |
| T28 | Driving citizens to withdraw from political participation | Severity | 2 | 46 | 5, 11, 12, 13, 5 | 3 (2–4) | 3.04 (1.19) | 2 | 0.25 |
| | | | 3 | 43 | 2, 11, 14, 15, 1 | 3 (2–4) | 3.05 (0.95) | 2 | 0.47 |
| D05 | Labelling AI-operated accounts | Feasibility | 2 | 45 | 4, 10, 13, 14, 4 | 3 (2–4) | 3.09 (1.12) | 2 | 0.32 |
| | | | 3 | 43 | 1, 10, 17, 15, 0 | 3 (2.5–4) | 3.07 (0.83) | 1.5 | 0.56 |
| D09 | Redesigning platforms away from engagement optimisation | Effectiveness | 2 | 43 | 4, 12, 11, 12, 4 | 3 (2–4) | 3.00 (1.15) | 2 | 0.25 |
| | | | 3 | 39 | 3, 10, 11, 15, 0 | 3 (2–4) | 2.97 (0.99) | 2 | 0.49 |
| D10 | Discounting coordinated or unverified engagement in ranking | Feasibility | 2 | 44 | 1, 11, 13, 14, 5 | 3 (2–4) | 3.25 (1.04) | 2 | 0.39 |
| | | | 3 | 39 | 1, 9, 12, 17, 0 | 3 (2.5–4) | 3.15 (0.87) | 1.5 | 0.58 |
| D11 | Building public AI literacy and swarm awareness | Effectiveness | 2 | 46 | 9, 12, 10, 12, 3 | 3 (2–4) | 2.74 (1.24) | 2 | 0.18 |
| | | | 3 | 42 | 2, 13, 16, 10, 1 | 3 (2–3.75) | 2.88 (0.92) | 1.75 | 0.49 |
| D41 | Reducing inequality to lower susceptibility | Effectiveness | 2 | 44 | 14, 10, 11, 7, 2 | 2 (1–3) | 2.39 (1.22) | 2 | 0.29 |
| | | | 3 | 42 | 16, 13, 9, 4, 0 | 2 (1–3) | 2.02 (1.00) | 2 | 0.49 |
| S26 | Auditing election data for anomalies | Feasibility | 2 | 40 | 3, 11, 11, 13, 2 | 3 (2–4) | 3.00 (1.06) | 2 | 0.38 |
| | | | 3 | 36 | 0, 9, 15, 12, 0 | 3 (2.75–4) | 3.08 (0.77) | 1.25 | 0.58 |

*Note.* Distribution gives the number of ratings at each scale point from lowest (1) to highest (5). Q1, Q3 = first and third quartile; IQR = interquartile range; A = Van der Eijk’s agreement coefficient. Consensus required an IQR of at most 1.

# Supplementary Table 13 | Robustness checks.

| Check | Quantity | Main analysis | Robustness check |
|---|---|---|---|
| **A. Round 3 completers.** Panellists who completed Round 3 only ($n = 44$ of 47) | Threats: mean likelihood rating over panellists, test against the midpoint | 3.62 [3.48, 3.76]; $t(46) = 8.96$, $P < 0.001$ | 3.64 [3.49, 3.78]; $t(43) = 8.73$, $P < 0.001$ |
| | Threats: mean severity rating over panellists, test against the midpoint | 3.50 [3.35, 3.64]; $t(46) = 6.87$, $P < 0.001$ | 3.49 [3.34, 3.64]; $t(43) = 6.63$, $P < 0.001$ |
| | Countermeasures: mean effectiveness rating over panellists, test against the midpoint | 2.83 [2.69, 2.97]; $t(46) = -2.51$, $P = 0.016$ | 2.86 [2.71, 3.00]; $t(43) = -2.06$, $P = 0.045$ |
| | Countermeasures: mean feasibility rating over panellists, test against the midpoint | 2.76 [2.61, 2.91]; $t(46) = -3.24$, $P = 0.002$ | 2.77 [2.62, 2.93]; $t(43) = -2.96$, $P = 0.005$ |
| | Democratic uses: mean benefit rating over panellists, test against the midpoint | 3.09 [2.92, 3.26]; $t(46) = 1.10$, $P = 0.278$ | 3.09 [2.91, 3.26]; $t(43) = 1.00$, $P = 0.322$ |
| | Democratic uses: mean feasibility rating over panellists, test against the midpoint | 3.35 [3.20, 3.51]; $t(46) = 4.57$, $P < 0.001$ | 3.33 [3.17, 3.49]; $t(43) = 4.10$, $P < 0.001$ |
| **B. Ratings of one’s own proposals.** Without proposers’ ratings of the categories they proposed (851 of 8963 final ratings) | Threats: Round 1 salience and mean likelihood rating across statements ($n = 41$) | $\rho = 0.12$ [−0.20, 0.41], $P = 0.460$ | $\rho = 0.08$ [−0.24, 0.38], $P = 0.636$; proposers rated their own categories 0.34 points higher than other raters (mean within-statement difference, 35 statements) |
| | Threats: Round 1 salience and mean severity rating across statements ($n = 41$) | $\rho = 0.24$ [−0.08, 0.51], $P = 0.128$ | $\rho = 0.21$ [−0.11, 0.49], $P = 0.197$; proposers rated their own categories 0.28 points higher than other raters (mean within-statement difference, 36 statements) |
| | Countermeasures: Round 1 salience and mean effectiveness rating across statements ($n = 39$) | $\rho = 0.53$ [0.24, 0.74], $P < 0.001$ | $\rho = 0.47$ [0.17, 0.70], $P = 0.002$; proposers rated their own categories 0.38 points higher than other raters (mean within-statement difference, 37 statements) |
| | Countermeasures: Round 1 salience and mean feasibility rating across statements ($n = 39$) | $\rho = 0.02$ [−0.29, 0.34], $P = 0.883$ | $\rho = 0.01$ [−0.31, 0.32], $P = 0.971$; proposers rated their own categories 0.24 points higher than other raters (mean within-statement difference, 37 statements) |
| | Democratic uses: Round 1 salience and mean benefit rating across statements ($n = 25$) | $\rho = 0.03$ [−0.37, 0.42], $P = 0.886$ | $\rho = -0.03$ [−0.42, 0.37], $P = 0.869$; proposers rated their own categories 0.32 points higher than other raters (mean within-statement difference, 24 statements) |
| | Democratic uses: Round 1 salience and mean feasibility rating across statements ($n = 25$) | $\rho = 0.14$ [−0.27, 0.51], $P = 0.501$ | $\rho = 0.18$ [−0.24, 0.54], $P = 0.390$; proposers rated their own categories 0.37 points higher than other raters (mean within-statement difference, 24 statements) |
| **C. Co-authors of reference 2.** Without the panellists who co-authored reference 2 (6 of 63 in Round 1, 5 of 47 in Round 2, 5 of 44 in Round 3) | Threats: mean likelihood rating over panellists, test against the midpoint | 3.62 [3.48, 3.76]; $t(46) = 8.96$, $P < 0.001$ | above the scale midpoint, $P < 0.05$ |
| | Threats: mean severity rating over panellists, test against the midpoint | 3.50 [3.35, 3.64]; $t(46) = 6.87$, $P < 0.001$ | above the scale midpoint, $P < 0.05$ |
| | Countermeasures: mean effectiveness rating over panellists, test against the midpoint | 2.83 [2.69, 2.97]; $t(46) = -2.51$, $P = 0.016$ | below the scale midpoint, $P < 0.05$ |
| | Countermeasures: mean feasibility rating over panellists, test against the midpoint | 2.76 [2.61, 2.91]; $t(46) = -3.24$, $P = 0.002$ | below the scale midpoint, $P < 0.05$ |
| | Democratic uses: mean benefit rating over panellists, test against the midpoint | 3.09 [2.92, 3.26]; $t(46) = 1.10$, $P = 0.278$ | above the scale midpoint, $P \geq 0.05$ (not statistically reliable) |
| | Democratic uses: mean feasibility rating over panellists, test against the midpoint | 3.35 [3.20, 3.51]; $t(46) = 4.57$, $P < 0.001$ | above the scale midpoint, $P < 0.05$ |
| | Countermeasures: statements with a high median rating on both scales (of 39) | 0 | none |
| | All other quantities of the main analysis | | exact values withheld: together with the public ratings they would single out the panellists concerned (available with the restricted files) |

| Check | Quantity | Main analysis | Robustness check |
| --- | --- | --- | --- |
| **D. Justification requirement.** Change between rounds by position of the Round 2 rating relative to the Round 2 median | Round 2 rating at the Round 2 median ($n = 1110$ matched ratings) | 15.7% changed in Round 3 | of the changed ratings, all moved away (no other direction possible) |
| | Round 2 rating off the median, inside the band (no reason required) ($n = 1646$ matched ratings) | 38.2% changed in Round 3 | of the changed ratings, 87.1% moved towards the median |
| | Round 2 rating outside the band (reason required if kept) ($n = 578$ matched ratings) | 74.7% changed in Round 3 | of the changed ratings, 99.1% moved towards the median |
| **E. Field of expertise.** Post hoc contrast: panellists who selected a technical class (AI and multi-agent systems, or AI security and adversarial machine learning) against all others; mean Round 2 rating per panellist | Six scales; $n = 18$ technical, $n = 29$ others | | technical class lower on 6 of 6 scales, by 0.13–0.29 points; all Mann–Whitney $P \geq 0.084$; exact values withheld: together with the public ratings they would single out the panellists concerned (available with the restricted files) |
| Power of the 48 comparisons between members and non-members of an expertise class (Supplementary Table 11) | Smallest difference in mean rating detectable with 80% power (two-sided $\alpha = 0.05$, uncorrected); class sizes 6–19 of 47 | | median 0.57 scale points (range 0.44–0.84), that is, 1.0 standard deviations of the panellist means |
| **F. Declared conflicts of interest.** Without the panellists who declared a possible or indirect conflict of interest at enrolment or a competing interest as authors of this article (5 of 63 in Round 1, 5 of 47 in Round 2, 5 of 44 in Round 3) | Threats: mean likelihood rating over panellists, test against the midpoint | 3.62 [3.48, 3.76]; $t(46) = 8.96$, $P < 0.001$ | above the scale midpoint, $P < 0.05$ |
| | Threats: mean severity rating over panellists, test against the midpoint | 3.50 [3.35, 3.64]; $t(46) = 6.87$, $P < 0.001$ | above the scale midpoint, $P < 0.05$ |
| | Countermeasures: mean effectiveness rating over panellists, test against the midpoint | 2.83 [2.69, 2.97]; $t(46) = -2.51$, $P = 0.016$ | below the scale midpoint, $P \geq 0.05$ (not statistically reliable) |
| | Countermeasures: mean feasibility rating over panellists, test against the midpoint | 2.76 [2.61, 2.91]; $t(46) = -3.24$, $P = 0.002$ | below the scale midpoint, $P < 0.05$ |
| | Democratic uses: mean benefit rating over panellists, test against the midpoint | 3.09 [2.92, 3.26]; $t(46) = 1.10$, $P = 0.278$ | above the scale midpoint, $P \geq 0.05$ (not statistically reliable) |
| | Democratic uses: mean feasibility rating over panellists, test against the midpoint | 3.35 [3.20, 3.51]; $t(46) = 4.57$, $P < 0.001$ | above the scale midpoint, $P < 0.05$ |
| | Countermeasures: statements with a high median rating on both scales (of 39) | 0 | none |
| | All other quantities of the main analysis | | exact values withheld: together with the public ratings they would single out the panellists concerned (available with the restricted files) |
| **G. Self-rated expertise and experience.** Without the panellists who rated their own expertise as weak (5 of 63 in Round 1, 3 of 47 in Round 2, 3 of 44 in Round 3) | Threats: mean likelihood rating over panellists, test against the midpoint | 3.62 [3.48, 3.76]; $t(46) = 8.96$, $P < 0.001$ | above the scale midpoint, $P < 0.05$ |
| | Threats: mean severity rating over panellists, test against the midpoint | 3.50 [3.35, 3.64]; $t(46) = 6.87$, $P < 0.001$ | above the scale midpoint, $P < 0.05$ |
| | Countermeasures: mean effectiveness rating over panellists, test against the midpoint | 2.83 [2.69, 2.97]; $t(46) = -2.51$, $P = 0.016$ | below the scale midpoint, $P < 0.05$ |
| | Countermeasures: mean feasibility rating over panellists, test against the midpoint | 2.76 [2.61, 2.91]; $t(46) = -3.24$, $P = 0.002$ | below the scale midpoint, $P < 0.05$ |
| | Democratic uses: mean benefit rating over panellists, test against the midpoint | 3.09 [2.92, 3.26]; $t(46) = 1.10$, $P = 0.278$ | above the scale midpoint, $P \geq 0.05$ (not statistically reliable) |
| | Democratic uses: mean feasibility rating over panellists, test against the midpoint | 3.35 [3.20, 3.51]; $t(46) = 4.57$, $P < 0.001$ | above the scale midpoint, $P < 0.05$ |
| | Countermeasures: statements with a high median rating on both scales (of 39) | 0 | none |
| | All other quantities of the main analysis | | exact values withheld: together with the public ratings they would single out the panellists concerned (available with the restricted files) |

| Check | Quantity | Main analysis | Robustness check |
| --- | --- | --- | --- |
| Only panellists who rated their own expertise as strong or very strong, that is, without those who rated it as weak or moderate (23 of 63 in Round 1, 18 of 47 in Round 2, 17 of 44 in Round 3) | Threats: mean likelihood rating over panellists, test against the midpoint | 3.62 [3.48, 3.76]; $t(46) = 8.96$, $P < 0.001$ | above the scale midpoint, $P < 0.05$ |
| | Threats: mean severity rating over panellists, test against the midpoint | 3.50 [3.35, 3.64]; $t(46) = 6.87$, $P < 0.001$ | above the scale midpoint, $P < 0.05$ |
| | Countermeasures: mean effectiveness rating over panellists, test against the midpoint | 2.83 [2.69, 2.97]; $t(46) = -2.51$, $P = 0.016$ | below the scale midpoint, $P < 0.05$ |
| | Countermeasures: mean feasibility rating over panellists, test against the midpoint | 2.76 [2.61, 2.91]; $t(46) = -3.24$, $P = 0.002$ | below the scale midpoint, $P < 0.05$ |
| | Democratic uses: mean benefit rating over panellists, test against the midpoint | 3.09 [2.92, 3.26]; $t(46) = 1.10$, $P = 0.278$ | above the scale midpoint, $P < 0.05$ |
| | Democratic uses: mean feasibility rating over panellists, test against the midpoint | 3.35 [3.20, 3.51]; $t(46) = 4.57$, $P < 0.001$ | above the scale midpoint, $P < 0.05$ |
| | Countermeasures: statements with a high median rating on both scales (of 39) | 0 | none |
| | All other quantities of the main analysis | | exact values withheld: together with the public ratings they would single out the panellists concerned (available with the restricted files) |
| Association of self-rated expertise (weak to very strong) with the panellist’s mean rating (Spearman correlation over panellists) | Six scales | | all $\lvert\rho\rvert \leq 0.13$, all $P \geq 0.374$; exact values withheld: together with the public ratings they would single out the panellists concerned (available with the restricted files) |
| Association of years of experience in the field with the panellist’s mean rating (Spearman correlation over panellists) | Six scales | | all $\lvert\rho\rvert \leq 0.29$, all $P \geq 0.056$; exact values withheld: together with the public ratings they would single out the panellists concerned (available with the restricted files) |

*Note.* A, the panellist-level means reported in the main text use each panellist’s latest rating of every item and therefore include three panellists who rated in Round 2 only; the check restricts them to the panellists who completed Round 3. B, the correlations between Round 1 salience (number of panellists proposing a category) and mean final ratings, recomputed without each proposer’s ratings of the categories they had proposed. C, headline results recomputed without the panellists who were co-authors of reference 2 of the main text. D, changes between Round 2 and Round 3 by whether the panellist’s Round 2 rating lay within one scale point of the Round 2 median, the band within which no reason was requested in Round 3. E, a post hoc contrast suggested during internal review, and the statistical power of the expertise comparisons in Supplementary Table 11. F, headline results recomputed without the panellists who declared a possible or indirect conflict of interest at enrolment or, as authors of this article, a competing interest (one merged group). G, headline results recomputed without the panellists who rated their own expertise as weak, and among those who rated it as strong or very strong, and the association of self-rated expertise and years of experience with panellists’ mean ratings. Values are means with 95% confidence intervals in brackets or Spearman correlations with 95% confidence intervals; tests are two-sided and not corrected for multiplicity. For the checks that exclude or compare small groups of panellists (C, E, F and G), only the direction and statistical reliability of the results are reported: together with the public panellist-level ratings, exact values would allow the panellists concerned to be singled out.

# Supplementary Table 14 | Proposed resolution criteria for the six threats rated most likely (Fig. 2).

| Code | Threat | Would count as having materialised at scale if, by November 2028, … | Possible sources |
| --- | --- | --- | --- |
| T04 | Spreading false political narratives at scale | At least three separately attributed operations in which AI agents generated and posted false or misleading political claims through 1,000 or more accounts each, on at least two platforms. | Threat reports of platforms and AI providers; government attributions; peer-reviewed case studies |
| T34 | Dismissing genuine evidence as AI-generated | In at least three national elections or major political controversies, a senior political actor publicly dismissed as AI-generated, or as swarm activity, evidence that independent forensic analysis or fact-checkers subsequently authenticated. | Fact-checking organisations; media-forensics reports; news archives |
| T43 | Defrauding consumers and markets through impersonation | Consumer-protection, financial-supervision or law-enforcement agencies in at least two jurisdictions report fraud schemes run by coordinated AI agents that impersonated brands, customer support or investors. | Agency reports and warnings; court records |
| T14 | Smearing candidates and misrepresenting their positions | At least three documented operations in which networks of AI agents spread false claims about named candidates or parties in the three months before a national election. | Platform and provider threat reports; election-observation reports; fact-checking organisations |
| T38 | Making large influence operations cheap for any actor | Agent-run operations of 1,000 or more accounts are attributed to at least three different non-state actors (commercial firms, campaigns or individuals), or providers document that such operations are offered as a commercial service. | Platform and provider threat reports; investigative journalism |
| T35 | Overwhelming fact-checkers and content moderators | At least two major platforms or fact-checking networks report that the volume of coordinated AI-generated content exceeded their capacity to review it, for example as documented backlogs or a falling share of flagged content reviewed. | Platform transparency reports; reports of fact-checking networks |

*Note.* The survey asked for the likelihood of each threat ‘occurring at scale within two years’ and left ‘at scale’ to the panellists’ judgement. To allow the ratings to be compared with later evidence, the authors propose below what would count as the threat having materialised at scale by November 2028, two years after the final round. The criteria were written after data collection and were not seen by the panel; the thresholds are proposals and not part of what was rated.

## Supplementary References